\pdfoutput=1
\documentclass[aps,prl,reprint,superscriptaddress,amsmath,amssymb,longbibliography]{revtex4-2}

\usepackage{graphicx}
\usepackage{bm}
\usepackage{amsthm}
\usepackage{mathrsfs}
\usepackage{xcolor}
\usepackage{booktabs}
\usepackage{tikz}
\usetikzlibrary{arrows.meta,patterns,calc,decorations.pathreplacing,fit,positioning,shapes.arrows}
\usepackage[colorlinks=true,linkcolor=blue,citecolor=blue,urlcolor=blue]{hyperref}

\newcommand{\tr}{{\rm tr}}
\newcommand{\norm}[1]{\left\| #1 \right\|}
\newcommand{\nnorm}[1]{\| #1 \|}
\newcommand{\Lam}{\Lambda}
\newcommand{\cI}{\mathcal{I}}
\newcommand{\orderof}[1]{\mathcal{O}\left( #1 \right)}
\newcommand{\rhob}{\rho_{\beta}}
\newcommand{\bd}{\min(|\partial A|,|\partial C|)}
\newcommand{\co}{\mathrm{c}}

\newcommand{\Jb}{g_{\partial}}
\newcommand{\cV}{\mathcal{V}}
\newcommand{\tV}{\widetilde{V}}
\newcommand{\hG}{\widehat{G}}

\newcommand{\br}[1]{\left( #1 \right)}
\newcommand{\brr}[1]{\left[ #1 \right]}
\newcommand{\brrr}[1]{\left\{ #1 \right\}}

\newtheorem{theorem}{Theorem}
\newtheorem{claim}{Claim}
\newtheorem{Stheorem}{Theorem}

\newtheorem{lemma}[Stheorem]{Lemma}
\newtheorem{prop}[Stheorem]{Proposition}
\newtheorem{corol}[Stheorem]{Corollary}
\theoremstyle{definition}
\newtheorem{definition}[Stheorem]{Definition}
\theoremstyle{remark}
\newtheorem*{remark}{Remark}
\theoremstyle{plain}
\newcounter{eqsave}

\definecolor{colA}{RGB}{214,96,77}
\definecolor{colB}{RGB}{253,219,199}
\definecolor{colC}{RGB}{146,197,222}
\definecolor{colD}{RGB}{33,102,172}
\definecolor{kwblue}{RGB}{68,114,196}
\definecolor{kwlight}{RGB}{222,235,247}
\definecolor{kwred}{RGB}{192,40,40}
\definecolor{kworange}{RGB}{240,165,30}

\begin{document}
\makeatletter\let\SMorigaddcontentsline\addcontentsline\def\addcontentsline#1#2#3{}\makeatother
\title{Quantum Thermal States Are Globally Markov at Any Temperature}

\author{Hideaki Nishikawa}
\email{hideaki.nishikawa@riken.jp}
\affiliation{Analytical Quantum Complexity RIKEN Hakubi Research Team, RIKEN Center for Quantum Computing (RQC), Wako, Saitama 351-0198, Japan}
\author{Tomotaka Kuwahara}
\email{tomotaka.kuwahara@riken.jp}
\affiliation{Analytical Quantum Complexity RIKEN Hakubi Research Team, RIKEN Center for Quantum Computing (RQC), Wako, Saitama 351-0198, Japan}
\affiliation{RIKEN Pioneering Research Institute (PRI), Wako, Saitama 351-0198, Japan}

\begin{abstract}
We prove that the quantum Gibbs state of any short-range interacting spin system is an approximate quantum Markov network at every positive temperature. For an arbitrary partition of the entire system into $A$, $B$, and $C$, the conditional mutual information between $A$ and $C$ conditioned on $B$ is at most $\orderof{\beta\bd}\, e^{-R/\xi_\beta}$, where $R$ is the distance between $A$ and $C$, $|\partial A|$ and $|\partial C|$ are the sizes of their boundaries, and the Markov length is $\xi_\beta=\orderof{\beta}$. The bound holds on arbitrary interaction graphs, hence in all dimensions and for regions $A$ and $C$ of arbitrary size, without any assumption on the spectral gap, mixing, or decay of correlations. It establishes the global Markov property, the strongest form of the quantum Markov conjecture, and implies the exponential clustering of the squashed entanglement between arbitrary subsystems. Physically, the classical Markov property reflects the factorization of the Boltzmann weight across $B$. We show that its quantum counterpart is the factorization of the real-time evolution over the thermal time $\beta$, which noncommutativity can violate only through signals that cross $B$ and are hence suppressed by the Lieb-Robinson bound. We formulate this factorization as an exact decomposition of the time-evolution operator into ordered products, which strengthens the Haah-Hastings-Kothari-Low decomposition.
\end{abstract}

\maketitle

\emph{Introduction.---}A central goal of quantum many-body physics is to identify structures of quantum states that hold universally, irrespective of the details of the system~\cite{Eisert2010,Cirac2021}. Thermal equilibrium states, i.e., quantum Gibbs states, constitute one of the most important classes~\cite{Alhambra2023}, and a fundamental question is which quantum properties they possess independently of the temperature. Such properties play a key role in characterizing the complexity of quantum many-body systems~\cite{Hastings2006,Molnar2015,Kuwahara2021area,BLMT2024}. Bipartite correlation functions are not suited to this purpose; although they cluster in one dimension~\cite{Araki1969,PerezGarcia2023,BluhmCapel2022,KimuraKuwahara2025} and at high temperatures~\cite{ParkYoo1995,Ueltschi2004,Kliesch2014,FrohlichUeltschi2015,HMS2020,BluhmCapel2025strong}, their correlation length diverges at thermal critical points. On the other hand, the area law for the mutual information~\cite{Wolf2008,Bernigau2015,Kuwahara2021area,Scalet2021,Lemm2023,Kim2025thermal} and the clustering of bipartite entanglement~\cite{KuwaharaSaito2022} hold at arbitrary temperatures; see also Ref.~\cite{Sherman2016} for the entanglement negativity.

Among such universal structures, the Markov property plays a special role. For classical probability distributions, the Hammersley-Clifford theorem~\cite{HammersleyClifford} establishes the equivalence between the Gibbs distributions of short-range Hamiltonians and the Markov networks, in which the conditional mutual information (CMI) $\cI(A:C|B)$ vanishes whenever $B$ separates $A$ from $C$. This equivalence holds at any temperature, even at criticality. In quantum systems, Gibbs states of commuting Hamiltonians are exact Markov networks, and the converse holds for positive states on graphs without triangles~\cite{LeiferPoulin2008,BrownPoulin2012}. For noncommuting Hamiltonians, the two directions of this long-sought correspondence~\cite{KatoBrandao2019,Sutter2018} can hold only approximately. The direction from Markov networks to Gibbs states has been established in one dimension~\cite{KatoBrandao2019,ChenKatoBrandao2020}, and the opposite direction has been formulated as the quantum Markov conjecture~\cite{KatoBrandao2019,KKB2020,Kuwahara2025}, which states that, for every partition of the entire system into $A$, $B$, and $C$, the CMI of a quantum Gibbs state decays rapidly with the distance between $A$ and $C$. Note that $A$, $B$, and $C$ cover the entire system; the conjecture does not concern the reduced states of subsystems (see Setup).

The conjecture is important for two reasons. The first concerns the construction of a global state from local ones. A small CMI guarantees a recovery map that reconstructs $\rho_{ABC}$ from $\rho_{AB}$ by acting only on $B$~\cite{Petz1986,Hayden2004,FawziRenner2015,Brandao2015recon,Wilde2015,SutterFawziRenner2016,Junge2018}. Hence, a Markov network can be assembled from local pieces by local operations, which is the basis of quantum Gibbs sampling~\cite{KastoryanoBrandao2016,BrandaoKastoryano2019,CKBG2023,ChenRouze2025} and Hamiltonian learning~\cite{Anshu2021,HaahKothariTang2024,Bakshi2024learning,ChenAnshuNguyen2025}. The second concerns the locality of quantum correlations. The CMI gives an upper bound on the squashed entanglement~\cite{ChristandlWinter2004} between $A$ and $C$, which is a faithful entanglement measure~\cite{BCY2011}. The conjecture thus asks whether the entanglement between any two subsystems, including macroscopic ones, decays exponentially with their distance at all temperatures, which has been proved only for small subsystems or in one dimension~\cite{KuwaharaSaito2022,Kuwahara2025}. Beyond the conjecture, the decay of the CMI for tripartitions of subsystems, whose reduced states are no longer Gibbs states, is closely related to the triviality of topological order in mixed states~\cite{KitaevPreskill2006,LevinWen2006,Kim2012,LuHsiehGrover2020,SangHsieh2025,Lee2024,ZhangGopalakrishnan2024,YangShiLee2025,KimYangLee2026}.

Depending on the sizes of the subsystems, the Markov property is classified into three levels~\cite{Lauritzen1996,Kuwahara2025}: the pairwise [$|A|,|C|=\orderof{1}$], local [$\min(|A|,|C|)=\orderof{1}$], and global (macroscopic $A$ and $C$) Markov properties. In one dimension, the first result gave a subexponential decay with a correlation length of $e^{\orderof{\beta}}$~\cite{KatoBrandao2019}, which was improved to the exponential decay with a correlation length polynomial in $\beta$, i.e., to the global Markov property~\cite{Kuwahara2025}; see also Refs.~\cite{SvetlichnyyKennedy2022,Gondolf2024} for related one-dimensional results. In higher dimensions, the same analysis yielded only the pairwise Markov property~\cite{Kuwahara2025}, and the local Markov property was proved subsequently~\cite{ChenRouze2025,Yang2026}; a strong form of the latter was related to the decay of correlations~\cite{Chen2026strong}. At high temperatures, the global Markov property is now well understood~\cite{BLMT2025dobrushin,KatoKuwahara2025}; although the original cluster expansion was flawed~\cite{KKB2020}, convergent expansions have recently been constructed, which also cover the tripartitions of subsystems~\cite{KimYangLee2026}. At arbitrary temperatures, the global Markov property has been derived only under additional assumptions, such as the uniform clustering of correlations~\cite{KatoKuwahara2025} or the rapid mixing of a frustration-free Lindbladian that fixes the state~\cite{RosaRuiz2026}, and the best unconditional bound in general dimensions~\cite{Yang2026} carries a prefactor exponential in the boundary size of $A$, which implies the local but not the global Markov property. Hence, beyond one dimension, an unconditional proof exists only for restricted two-dimensional cuts~\cite{QBP2D}, and whether the conjecture holds in general has remained unsettled~\cite{KatoKuwahara2025}. In particular, it has not been known whether macroscopic regions can sustain conditional correlations, or even entanglement, that no buffer of finite width can screen.

This difficulty is reflected in the limitations of the existing techniques. Cluster expansions~\cite{KKB2020,KimYangLee2026} are inherently restricted to high temperatures. The explicit construction of recovery maps~\cite{ChenRouze2025,KatoKuwahara2025,BLMT2025dobrushin}, e.g., by the quantum belief propagation~\cite{HastingsQBP2007}, and the quasilocality of the entanglement Hamiltonian~\cite{Kuwahara2025} have been controlled only for small subsystems, under additional assumptions, or in two dimensions~\cite{QBP2D}. A promising alternative is the spectral method, in which the imaginary-time structure of the Gibbs state, whose locality is hard to control beyond one dimension~\cite{Araki1969,Bouch2015,PerezGarcia2023}, is converted into real-time dynamics by the Fourier transform, so that the Lieb-Robinson bound~\cite{LiebRobinson1972,BHV2006,NachtergaeleSims2006,HastingsKoma2006,ChenLucasYin2023} becomes available. Such Fourier-transform techniques have long been the standard bridge from the Lieb-Robinson bound to static properties, as in the exponential clustering in gapped ground states~\cite{Hastings2004LSM,Hastings2004locality,HastingsKoma2006,NachtergaeleSims2006}, the quasiadiabatic continuation~\cite{HastingsWen2005,Osborne2007,BMNS2012}, and the decay of correlations in Fermi systems at nonzero temperature~\cite{Hastings2004Fermi}. They were brought to Gibbs states at arbitrary temperatures for the clustering of bipartite entanglement~\cite{KuwaharaSaito2022} and, recently, for the local Markov property~\cite{Yang2026}.

\begin{figure}[t]
\centering
\begin{tikzpicture}[scale=0.97, font=\small]
  \fill[colC!55] (0,0) rectangle (8.2,3.9);
  \draw[colD, line width=0.6pt] (0,0) rectangle (8.2,3.9);
  \fill[colB] [rounded corners=16pt] (1.25,0.5) rectangle (6.15,3.4);
  \draw[colA!70!black, line width=0.4pt] [rounded corners=16pt] (1.25,0.5) rectangle (6.15,3.4);
  \fill[colA!85] [rounded corners=9pt] (2.3,1.25) rectangle (5.1,2.65);
  \draw[colA!60!black, line width=0.5pt] [rounded corners=9pt] (2.3,1.25) rectangle (5.1,2.65);
  \foreach \x in {0.35,0.85,...,8.0}
    \foreach \y in {0.2,0.7,...,3.8}
      \fill[black!55] (\x,\y) circle (0.022);
  \node[white] at (3.7,1.95) {\large $A$};
  \node at (1.75,3.0) {\large $B$};
  \node[colD!80!black] at (0.55,3.45) {\large $C$};
  \draw[{Latex[length=1.6mm]}-{Latex[length=1.6mm]}, line width=0.6pt] (5.1,1.95) -- (6.15,1.95);
  \node[above] at (5.63,1.93) {$R$};
  \draw[-{Latex[length=1.5mm]}, line width=0.4pt] (3.1,0.82) -- (3.1,1.22);
  \node[below] at (3.1,0.9) {\footnotesize $\partial A$};
  \node[anchor=west, align=left, fill=white, fill opacity=0.88, text opacity=1, rounded corners=2pt, inner sep=3pt] at (6.28,1.5)
     {\footnotesize $\cI_{\rhob}(A\!:\!C|B)$\\[1pt] \footnotesize $\lesssim \beta g|\partial A|\,e^{-R/\xi_\beta}$\\[2pt] \footnotesize $\xi_\beta=\orderof{\beta}$};
\end{tikzpicture}
\caption{Global Markov property of quantum Gibbs states. The total system $\Lam$ is partitioned into $A$, $B$, and $C$, where the buffer $B$ separates $A$ from $C$ by a distance $R$. Both $A$ and $C$ may be macroscopically large. For classical or commuting Hamiltonians, $\cI_{\rhob}(A:C|B)=0$ as soon as $R$ exceeds the interaction length~\cite{HammersleyClifford,LeiferPoulin2008,BrownPoulin2012}. For arbitrary short-range Hamiltonians, the CMI decays exponentially with $R$ at every temperature (Theorem~\ref{thm:main}), with a prefactor proportional to $\bd$ and a Markov length $\xi_\beta$ linear in $\beta$.}
\label{fig:setup}
\end{figure}
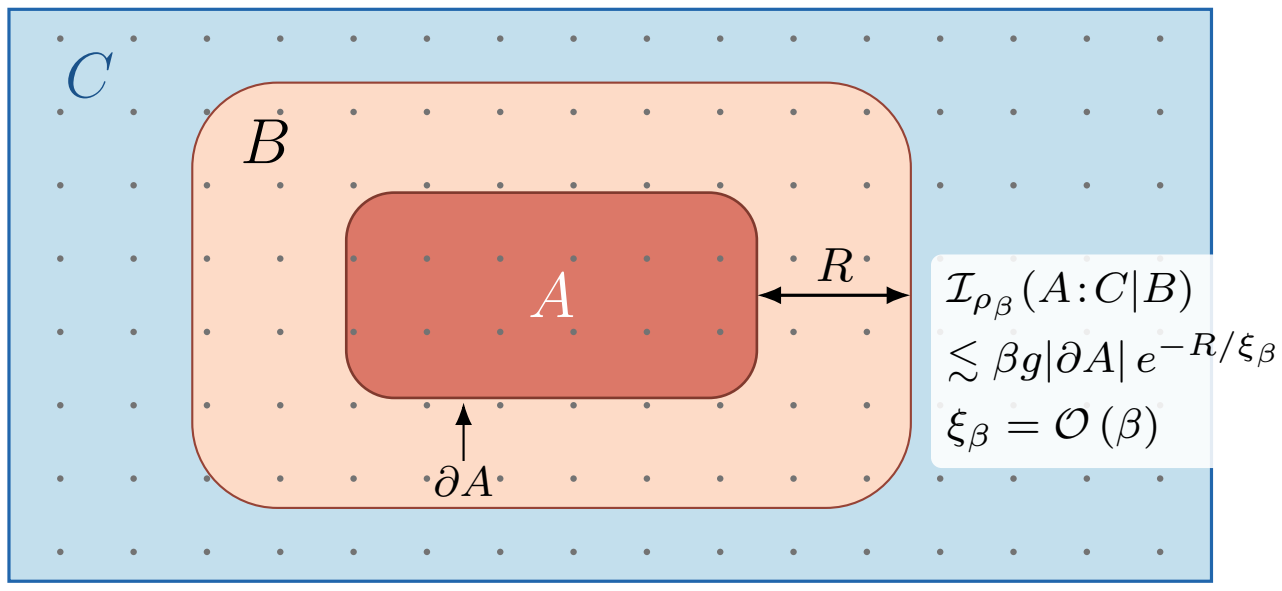

In this Letter, we prove the global Markov property for arbitrary short-range Hamiltonians at every temperature and in every dimension (Fig.~\ref{fig:setup}). For a classical Hamiltonian, the Boltzmann weight factorizes into a function on $AB$ and one on $BC$, and the CMI vanishes identically, even at criticality. Noncommutativity destroys this factorization, but we show that its quantum counterpart is the factorization of the real-time evolution over the thermal time $\beta$, which can fail only through signals crossing the buffer and is thus protected by the Lieb-Robinson bound. The difficulty is that the Fourier transform connecting the imaginary and real times yields, besides the physical time evolution, the time evolutions generated by the entanglement Hamiltonians of the reduced states, whose locality is not under control for large subsystems beyond one dimension~\cite{Kuwahara2025}. We show that they can be eliminated, without any control of their locality, by the consistency of the marginals once the physical time evolution is decomposed exactly into ordered products of operators on $AB$ and on $BC$ [Eq.~\eqref{eq:SHD} below], so that the CMI is controlled by the global dynamics alone. We call this the strong Haah-Hastings-Kothari-Low (HHKL) decomposition, since it strengthens the HHKL decomposition~\cite{HHKL2021}, and bound its factorization norm, i.e., the minimal total norm of the products, by a reduction to particle transport~\cite{SHOE2011}. The Markov length is then the Lieb-Robinson distance within the thermal time and grows only linearly with $\beta$. As a physical consequence, the squashed entanglement between arbitrary subsystems decays exponentially at all temperatures.

\emph{Setup.---}We consider a quantum spin system on a finite set of sites $\Lam$, where each site has a Hilbert space of dimension at most $d$. The Hamiltonian is $k$-local:
\begin{align}
H=\sum_{Z\subseteq \Lam:\,|Z|\le k} h_Z,\qquad \max_{i\in\Lam}\sum_{Z:\,Z\ni i}\norm{h_Z}\le g, \label{eq:Ham}
\end{align}
where each interaction term $h_Z=h_Z^\dagger$ acts on the subset $Z$, $\norm{\cdot}$ is the operator norm, and $g$ bounds the one-site energy. No lattice structure is assumed, and the geometry is encoded in the interaction graph on $\Lam$, in which two sites are adjacent if they are contained in a common $Z$ with $h_Z\neq0$. We denote by $d_{X,Y}$ the graph distance between subsets $X$ and $Y$, and by $\partial X\subseteq X$ the boundary of $X$, i.e., the set of sites in $X$ that are adjacent to the complement of $X$. On a $D$-dimensional lattice with interaction range $r$, $d_{X,Y}$ is at least the lattice distance divided by $r$. We consider the Gibbs state at inverse temperature $\beta$,
\begin{align}
\rhob:=e^{-\beta H}/Z_\beta,\qquad Z_\beta:=\tr(e^{-\beta H}).
\end{align}
For a tripartition $\Lam=A\sqcup B\sqcup C$ and a state $\rho$, the CMI is
\begin{align}
\cI_\rho(A:C|B):=\ &S(\rho_{AB})+S(\rho_{BC}) \notag\\ &-S(\rho_{ABC})-S(\rho_{B}), \label{eq:CMI}
\end{align}
where $\rho_L$ is the reduced density matrix on $L$ and $S(\rho_L):=-\tr(\rho_L\log\rho_L)$ is the von Neumann entropy. Throughout, we denote the distance between $A$ and $C$ by $R:=d_{A,C}$. We emphasize that $A$, $B$, and $C$ cover the entire system. If $ABC\subsetneq\Lam$, the CMI of the reduced state need not decay at low temperatures even for commuting Hamiltonians~\cite{Castelnovo2008,Hastings2011}.

\emph{Main result.---}We prove the exponential decay of the CMI at arbitrary temperatures:

\begin{theorem} \label{thm:main}
Let $H$ be an arbitrary Hamiltonian of the form~\eqref{eq:Ham}. Then, for every $\beta>0$ and every tripartition $\Lam=A\sqcup B\sqcup C$, the Gibbs state $\rhob$ satisfies
\begin{align}
\cI_{\rhob}(A:C|B)\le 2K\beta g\,\bd\,e^{-R/\xi_\beta}, \label{eq:main}
\end{align}
where $\xi_\beta:=12K(1+\beta g)/\pi$ and $K:=2kd^k$.
\end{theorem}

We note two key points. First, the bound depends on the subsystems only through the sizes of their boundaries, and it is independent of the system size. Hence, the CMI is exponentially small as soon as $R\gtrsim\xi_\beta\log(\beta g|\partial A|)$, i.e., for a buffer whose width is only logarithmic in the size of the region. Thus, the global Markov property holds for quantum Gibbs states at arbitrary temperatures on arbitrary graphs, in particular in all spatial dimensions. No assumption is imposed on the spectral gap, the mixing time of thermalizing dynamics, or the decay of bipartite correlations; the bound holds uniformly across thermal phase transitions.

Second, the Markov length $\xi_\beta$ grows only linearly with $\beta$, as the distance traveled at the Lieb-Robinson velocity within the thermal time; the same scaling appears in conformal field theory~\cite{CalabreseCardy2004,CalabreseCardy2009}. In contrast, the bipartite correlation length diverges at critical points and can grow as $e^{\orderof{\beta}}$ even in one dimension~\cite{Araki1969,KimuraKuwahara2025}. In one dimension, the previous bound~\cite{Kuwahara2025} has the same length scale $\orderof{\beta}$ but carries the prefactor $e^{\orderof{\beta\log(\beta R)}}$, so that its decay sets in only at $R\gtrsim\beta^2\log\beta$.

\emph{Implications.---}Theorem~\ref{thm:main} constrains how correlations are organized in thermal equilibrium.

\emph{Localization of correlations.} Owing to the chain rule $\cI_\rho(A:C|B)=\cI_\rho(A:BC)-\cI_\rho(A:B)$, Theorem~\ref{thm:main} shows how fast the thermal area law $\cI_{\rhob}(A:BC)\le2\beta g|\partial A|$~\cite{Wolf2008} saturates: the correlations between $A$ and its complement are carried, up to an exponentially small remainder, by the sites within the distance $\orderof{\xi_\beta}$ from $A$. For classical Hamiltonians, a shell of a single interaction range suffices even at criticality, where all long-range correlations between $A$ and the rest are mediated by the shell; Theorem~\ref{thm:main} extends this picture to quantum Gibbs states. Such a strengthened area law was discussed above a threshold temperature in Ref.~\cite{KKB2020}.

\emph{Absence of long-range entanglement.} For two subsystems $A$ and $C$ separated by a distance $R$, the global Gibbs state is an extension of $\rho_{\beta,AC}$, and hence the squashed entanglement~\cite{ChristandlWinter2004} satisfies $E_{\rm sq}(\rho_{\beta,AC})\le\frac12\cI_{\rhob}(A:C|B)$ with $B=\Lam\setminus(AC)$. Because the squashed entanglement is a faithful measure~\cite{BCY2011,LiWinter2014}, Theorem~\ref{thm:main} excludes long-range bipartite entanglement, including bound entanglement, between macroscopic subsystems at any nonzero temperature, which extends Ref.~\cite{KuwaharaSaito2022} from small to arbitrary subsystems.

\emph{Local recovery.} By the Fawzi-Renner theorem~\cite{FawziRenner2015,Junge2018}, there exists a quantum channel $\tau_{B\to AB}$ acting on the buffer such that
\begin{align}
\norm{\tau_{B\to AB}(\rho_{\beta,BC})-\rhob}_1^2\le 4\,\cI_{\rhob}(A:C|B), \label{eq:recovery}
\end{align}
where $\norm{\cdot}_1$ is the trace norm. Thus, an erasure of the region $A$ can be corrected up to an error $\epsilon$ within its neighborhood of radius $\orderof{\beta\log(\beta|\partial A|/\epsilon)}$, which extends the local Markov property~\cite{ChenRouze2025,Yang2026} to macroscopic regions. Applying such maps layer by layer prepares $\rhob$ on a $D$-dimensional lattice of $n$ sites to the same accuracy by a circuit of size $e^{\mathcal{O}(\beta n^{1-1/D}\log(\beta n/\epsilon))}$ without any assumption; this is subexponential for $D\ge2$, though far from practical.

\emph{Techniques.---}We outline the proof (see End Matter and Ref.~\cite{SM}\nocite{Hirschman1952,SBT2017,KuwaharaSaito2020,Tran2021} for details). We write $\rho$ for $\rhob$ and let $R\ge2$, so that $H=H_{AB}+H_{BC}$, where $H_{AB}$ collects the terms acting on $A$ and $H_{BC}$ is supported on $BC$. The proof consists of the two reductions (i) and (iii) below; End Matter presents it as a chain of claims.

\emph{(i) Reduction to the strong HHKL decomposition.} With the entanglement Hamiltonians $\tilde H_L:=-\log\rho_L$, the CMI~\eqref{eq:CMI} is the expectation value
\begin{align}
\cI_\rho(A:C|B)=\tr\bigl[\rho\,(\tilde H_{AB}+\tilde H_{BC}-\tilde H_B-\tilde H_{ABC})\bigr]. \label{eq:CMIEH}
\end{align}
Instead of analyzing these nonlocal objects~\cite{Kuwahara2025}, we observe that Eq.~\eqref{eq:CMIEH} is the derivative $-F'(0)$ of the single trace
\begin{align}
F(z):=\tr\left(\rho_{AB}^{z}\,\rho_{B}^{-z}\,\rho_{BC}^{z}\,\rho^{1-z}\right), \label{eq:F}
\end{align}
in which the four logarithms are generated by complex powers. The function $F$ is entire and satisfies
\begin{align}
F(0)&=F(1)=1, \notag\\
F'(0)&=F'(1)=-\cI_\rho(A:C|B). \label{eq:endpoint}
\end{align}
The identity for $F'(1)$ is specific to the Gibbs state, whose logarithm is a sum of operators on $AB$ and on $BC$ (Claim~\ref{cl:endpoint} in End Matter). In terms of the free energy, $-F'(1)$ is $\beta$ times the error of the Markov entropy decomposition~\cite{LiebRuskai1973,PoulinHastings2011,SM}. Therefore, an upper bound on $|F|$ near $z=1$ gives an upper bound on the CMI.

We obtain such a bound from the boundary values on the strip $0\le{\rm Re}\,z\le1$, in which $F$ is analytic and bounded, as in the three-line theorem. On the line ${\rm Re}\,z=0$, $|F(it)|\le1$ by H\"older's inequality. On the line ${\rm Re}\,z=1$, the global factor becomes the physical time evolution, $\rho^{-it}\propto e^{it\beta H}$, whereas the other factors contain the ill-conditioned $\rho_B^{-1}$ and the time evolutions $\rho_L^{it}=e^{-it\tilde H_L}$ generated by the entanglement Hamiltonians. If the physical time evolution were a single product of an operator on $AB$ and one on $BC$, the partial traces over $A$ and $C$ could be taken independently, and the consistency of the marginals, $\tr_A(\rho_{AB})=\rho_B=\tr_C(\rho_{BC})$, would cancel $\rho_B^{-1}$, while the evolutions generated by the entanglement Hamiltonians would enter only as unitaries, so that their locality is never needed. In general, we consider exact decompositions of the time evolution into ordered products,
\begin{align}
e^{-it\beta H}=\sum_aX^{(a)}_{AB}\,Y^{(a)}_{BC}, \label{eq:SHD}
\end{align}
where the subscripts indicate the supports. Each product then contributes to $|F(1+it)|$ at most $\nnorm{X^{(a)}_{AB}}\nnorm{Y^{(a)}_{BC}}$, without any estimate on $\rho_B^{-1}$. We call Eq.~\eqref{eq:SHD} a strong HHKL decomposition and define the factorization norm $\nu(W)$ of an operator $W$ as the infimum of $\sum_a\nnorm{X^{(a)}_{AB}}\nnorm{Y^{(a)}_{BC}}$ over all such decompositions, so that $|F(1+it)|\le\nu(e^{-it\beta H})$. Combining the two boundary lines with the Poisson kernel of the strip, which arises from the Fourier transform in ${\rm Im}\,z$, and taking the logarithm before the integration, which is allowed since $\log|F|$ is subharmonic, we obtain
\begin{align}
\cI_\rho(A:C|B)\le\int_{-\infty}^{\infty}\frac{\pi\log\nu\left(e^{-it\beta H}\right)}{4\sinh^2(\pi t/2)}\,dt. \label{eq:Poisson}
\end{align}
In Eq.~\eqref{eq:Poisson}, the entanglement Hamiltonians no longer appear, and the right-hand side refers only to the real-time evolution by the physical Hamiltonian up to times $\orderof{\beta}$. Because the logarithm is taken before the integration, the bound is linear in the boundary size rather than exponential. For commuting Hamiltonians, $\nu(e^{-it\beta H})=1$, and the exact Markov property is reproduced. The Gibbs form of the state thus enters only through the locality of $-\log\rho=\beta H+\log Z_\beta$, in Eqs.~\eqref{eq:endpoint} and~\eqref{eq:Poisson}.

\emph{(ii) Strong versus ordinary HHKL decomposition.} The HHKL decomposition~\cite{HHKL2021} approximates the time evolution by a single product of evolutions under partial Hamiltonians,
\begin{align}
e^{-iTH}\approx\underbrace{e^{-iT(H_{AB}+H_B)}e^{iTH_B}}_{=:X^{(1)}_{AB}}\,\underbrace{e^{-iTH_{BC}}}_{=:Y^{(1)}_{BC}}, \label{eq:HHKL}
\end{align}
where $H_B$ collects the terms inside $B$. With the remainder (the tail) also written as $\sum_{a\ge2}X^{(a)}_{AB}Y^{(a)}_{BC}$, the ordinary and the strong decompositions require, respectively,
\begin{align}
\text{ordinary:}\quad&\Bigl\|\sum_{a\ge2}X^{(a)}_{AB}Y^{(a)}_{BC}\Bigr\|\ll1, \notag\\
\text{strong:}\quad&\sum_{a\ge2}\nnorm{X^{(a)}_{AB}}\nnorm{Y^{(a)}_{BC}}\ll1, \label{eq:normsum}
\end{align}
i.e., a small norm of the sum and a small sum of the norms. The former holds until the Lieb-Robinson light cone~\cite{LiebRobinson1972,BHV2006,NachtergaeleSims2006} crosses $B$, and it suffices when the evolution acts on normalized states, as in quantum simulation. The latter directly gives $\log\nu(e^{-iTH})\le\sum_{a\ge2}\nnorm{X^{(a)}_{AB}}\nnorm{Y^{(a)}_{BC}}$, since the first product is unitary. In Eq.~\eqref{eq:F}, however, the evolution appears together with $\rho_B^{-1}$, whose norm is exponentially large in $|B|$, and the two conditions are essentially different. For example, if $A$, $B$, and $C$ are blocks of dimension $\mathcal{D}$, the swap $S_{AC}$ of $A$ and $C$ satisfies $\nnorm{S_{AC}}=1$ but $\nu(S_{AC})\ge\mathcal{D}$~\cite{SM}. Physically, the strong decomposition expresses the independence of the dynamics on the two sides of the buffer in a form that is robust against arbitrary operators surrounding the evolution, here $\rho_B^{-1}$ and the evolutions generated by the entanglement Hamiltonians.

\emph{(iii) Reduction to particle transport.} It remains to bound $\nu(e^{-iTH})$. Whereas the HHKL argument truncates the Lieb-Robinson tail at once, we keep track, site by site, of how much nontrivial action the evolution can carry across the buffer. This quantity obeys the same equations as particle transport, which was used to bound information propagation in interacting-particle systems~\cite{SHOE2011}. Forward in time, the interaction terms acting on $A$ create nontrivial operator components on $B$, which we regard as particles. They are carried by the terms inside $BC$, and only those reaching $C$ obstruct the factorization and increase the factorization norm. We count them backward in time. To each site $j\in B$, we assign a weight $w_j(\tau)$ that bounds how strongly the evolution inside $BC$ during the last time $\tau$ acts on $j$ through the influence propagating from $C$. The weight plays the role of the density of particles emitted by the source $C$, on which $w\equiv1$. We note that it is not the norm of a local component of an operator but is defined through $\nu$ itself, uniformly in the operator on which the evolution acts; this is why it bounds the factorization norm directly (End Matter). With $w_j(0)=0$ on $B$, the weights obey the linear transport equation
\begin{align}
\frac{dw_i}{d\tau}=2d^k\sum_{Z\subseteq BC:\,Z\ni i}\nnorm{h_Z}\sum_{j\in Z}w_j \qquad (i\in B), \label{eq:weight}
\end{align}
and the factorization norm is bounded by the density absorbed by the boundary terms of $A$ (Claims~\ref{cl:rec} and~\ref{cl:forward} in End Matter),
\begin{align}
\log\nu\left(e^{-iTH}\right)\le\ &2d^k\int_0^{T}d\tau\sum_{Z:\,Z\cap A\neq\emptyset}\nnorm{h_Z} \notag\\
&\times\sum_{j\in Z\cap B}\min\{1,w_j(\tau)\}. \label{eq:LRcost}
\end{align}
Although the particle number is not conserved because the weights only increase, Eq.~\eqref{eq:weight} is the nonnegative linear recursion behind the Lieb-Robinson bound, to which the standard analysis applies. Counting the paths from $C$ on the interaction graph, we obtain $w_j(\tau)\le\sum_{\ell\ge R-1}(Kg\tau)^\ell/\ell!$ next to $A$, and hence $\log\nu(e^{-it\beta H})\lesssim|\partial A|(K\beta g|t|)^{R}/R!$ at early times. At late times, the trivial bound $w_j\le1$ gives a growth linear in $|t|$, which allows us to treat arbitrarily low temperatures. When these bounds are inserted into Eq.~\eqref{eq:Poisson}, the times $|t|\le u_\ast:=R/[12(1+K\beta g)]$ contribute through the shortest paths and the later times through the tail of the kernel, both of the order $\orderof{\beta g|\partial A|}e^{-\pi u_\ast}$. Exchanging the roles of $A$ and $C$ completes the proof of Theorem~\ref{thm:main}.

\emph{Outlook.---}We have shown that the classical Markov property survives quantum fluctuations at all temperatures. Since the proof uses the Gibbs form only through the locality of $-\log\rho$, Theorem~\ref{thm:main} applies to every state for which $-\log\rho$ is short-ranged. This opens three directions.

\emph{Entanglement Hamiltonians and topological order.} The entanglement Hamiltonian of a subsystem, i.e., minus the logarithm of its reduced state, is, up to a constant, $\beta$ times the Hamiltonian of mean force~\cite{TalknerHanggi2020}. If it is short-ranged, Theorem~\ref{thm:main} yields the decay of the CMI also for tripartitions of the subsystem and hence the vanishing of the topological entanglement entropy~\cite{KitaevPreskill2006,LevinWen2006}. Conversely, in topologically ordered phases at nonzero temperature, where the CMI of subsystems does not decay~\cite{Castelnovo2008,Hastings2011}, the entanglement Hamiltonian must be long-ranged. Likewise, Theorem~\ref{thm:main} applies to Gibbs states subject to local noise~\cite{ZhangGopalakrishnan2025stab,SangHsieh2025} as long as $-\log\rho$ remains short-ranged. The quasilocality of entanglement Hamiltonians beyond one dimension~\cite{Kuwahara2025}, a finite-temperature analog of the problem posed by Li and Haldane~\cite{LiHaldane2008}, is thus a key question for mixed-state phases at nonzero temperature.

\emph{Quantum Hammersley-Clifford theorem.} The converse, whether every state with a finite Markov length is close to the Gibbs state of a quasilocal Hamiltonian, is known only in one dimension~\cite{KatoBrandao2019} and for exact Markov networks on graphs without triangles~\cite{LeiferPoulin2008,BrownPoulin2012}. Together with Theorem~\ref{thm:main}, it would complete the quantum Hammersley-Clifford theorem, so that a finite Markov length, which is used to characterize mixed-state phases~\cite{SangHsieh2025}, would become a criterion for a state to be thermal with respect to a local Hamiltonian.

\emph{Locality beyond the Lieb-Robinson bound.} The strong HHKL decomposition controls the time evolution even when it is surrounded by arbitrary operators, here $\rho_B^{-1}$ and the evolutions generated by the entanglement Hamiltonians, whereas the Lieb-Robinson bound controls it only when it acts on normalized states. Identifying which physical properties are governed by such strengthened locality, and lifting it to an operator-level statement that would control entanglement Hamiltonians directly, are natural next steps.

\emph{Note added.---}Our related work~\cite{QBP2D}, posted shortly before this Letter, proves the exponential decay of the CMI in two dimensions for cuts admitting a one-dimensional ordering, using quantum belief propagation~\cite{HastingsQBP2007}. The locality of the belief-propagation operator limits that analysis to two dimensions, but it relates the quasilocality of the belief propagation to the local structure of Gibbs states. After completion of this work, we learned that I.~H.~Kim~\cite{IKim2026} and T.~H.~Yang~\cite{THYang2026} independently proved the global Markov property in arbitrary dimensions, the former by an essentially identical approach based on the same factorization norm, called the ordered norm there.

\begin{acknowledgments}
\emph{Acknowledgments.---}Both authors acknowledge the Hakubi projects of RIKEN. T.~K. is supported by JST PRESTO (Grant No.~JPMJPR2116), Exploratory Research for Advanced Technology (Grant No.~JPMJER2302), and JSPS Grants-in-Aid for Scientific Research (Grants No.~JP23H01099 and No.~JP24H00071), Japan.

\emph{Data availability.---}No data were created or analyzed in this study.

\emph{AI use disclosure.---}This work was developed through extensive interaction with the large language models GPT-6.2 Astra and GPT-6.3 Astra (OpenAI) and Claude Opus 5.5 and Claude Fable 5.2 (Anthropic), which were used for scientific reasoning, derivations, literature synthesis, and drafting. In particular, the key idea that made all dimensions accessible, namely the strong HHKL decomposition of the real-time evolution and the reduction of the CMI to it, was proposed by GPT-6.3 Astra. The authors directed the research, provided the physical interpretation and the connections to the existing literature, reconstructed the proof, and checked all statements and calculations in detail, for which they take full responsibility.
\end{acknowledgments}

\clearpage
\onecolumngrid
\begin{center}
\textbf{\large End Matter}
\end{center}
\vspace{1mm}
\twocolumngrid

\emph{Structure of the proof.---}Here we present the proof of Theorem~\ref{thm:main} as a chain of claims, each of which is proved in Ref.~\cite{SM}; the statement numbers S1, S2, \ldots{} refer to Ref.~\cite{SM}. Throughout, $\rho=\rhob$, $R\ge2$, $F(z)$ is the function~\eqref{eq:F}, $\nu$ is the factorization norm, and $\kappa(t):=\pi/[4\sinh^2(\pi t/2)]$ is the kernel in Eq.~\eqref{eq:Poisson}. We also use the Lieb-Robinson-type function
\begin{align}
\mathcal{N}(T):=Kg|\partial A|\int_0^Td\tau\,\min\Bigl\{1,\sum_{\ell\ge R-1}\frac{(Kg\tau)^\ell}{\ell!}\Bigr\}, \label{eq:Ndef}
\end{align}
which behaves as $|\partial A|(KgT)^R/R!$ for small $T$ and grows only linearly for large $T$. The claims are combined as
\begin{align}
\cI_\rho(A:C|B)&\overset{\rm C1\text{--}C3}{\le}\int_{-\infty}^{\infty}\kappa(t)\log\nu\bigl(e^{-it\beta H}\bigr)\,dt \notag\\
&\overset{\rm C4}{\le}\int_{-\infty}^{\infty}\kappa(t)\,\mathcal{N}(\beta|t|)\,dt \notag\\
&\le2K\beta g|\partial A|\,e^{-R/\xi_\beta}. \label{eq:chain}
\end{align}
Claims~1--3 use the Gibbs form of the state and reduce the CMI to the factorization norm of the real-time evolution. Claim~4 follows from Claims~5 and~6, concerns only the real-time dynamics, and bounds the factorization norm by particle transport, which leads to the Lieb-Robinson-type function~\eqref{eq:Ndef}. The last inequality is an elementary integration against the filter $\kappa(t)\sim e^{-\pi|t|}$ [Sec.~S.I\,D], in which the early times contribute through $(K\beta g|t|)^R/R!$ and the late times through the tail of the filter, as in the proofs of the exponential clustering theorems~\cite{Hastings2004LSM,HastingsKoma2006,NachtergaeleSims2006,KuwaharaSaito2022}. At short distances, the thermal area law~\cite{Wolf2008} is used instead, and exchanging $A$ and $C$ replaces $|\partial A|$ by $|\partial C|$.

\emph{Reduction to the factorization norm.---}We use the values of $F$ on the boundary lines ${\rm Re}\,z=0$ and ${\rm Re}\,z=1$ of the strip $0\le{\rm Re}\,z\le1$.

\begin{claim}[Lemma~S7] \label{cl:endpoint}
The function $F(z)$ is entire and satisfies $F(0)=F(1)=1$ and $F'(0)=F'(1)=-\cI_\rho(A:C|B)$.
\end{claim}

The identities at $z=0$ hold for any faithful state, and those at $z=1$ follow from the marginals $\tr_C\Omega=\rho_{AB}$ and $\tr_A\Omega=\rho_{BC}$ of $\Omega:=\rho_{AB}\rho_B^{-1}\rho_{BC}$ and from $\log\rho=-\beta H_{AB}-\beta H_{BC}-\log Z_\beta$. Hence, an upper bound on $|F|$ slightly to the left of $z=1$ gives an upper bound on the CMI.

\begin{claim}[Lemmas~S8, S9 and Proposition~S10] \label{cl:Fourier}
For $0<x<1$ and real $\omega$,
\begin{align}
\frac{\sinh(x\omega)}{\sinh\omega}&=\int_{-\infty}^{\infty}P_x(t)\,e^{it\omega}\,dt, \notag\\
P_x(t)&:=\frac{\sin(\pi x)}{2[\cosh(\pi t)+\cos(\pi x)]}. \label{eq:Px}
\end{align}
Consequently, the CMI is expressed by the values of $F$ on the two boundary lines,
\begin{align}
\cI_\rho(A:C|B)=\ &\frac{\pi}{4}\int_{-\infty}^{\infty}\frac{{\rm Re}\,F(it)-1}{\cosh^2(\pi t/2)}\,dt \notag\\
&+\int_{-\infty}^{\infty}\kappa(t)\bigl[{\rm Re}\,F(1+it)-1\bigr]\,dt. \label{eq:realtime}
\end{align}
Moreover, if $|F(1+it)|\le e^{m(t)}$ for a bounded continuous function $m(t)\ge0$ with $m(t)=\orderof{t^2}$ at $t=0$, then
\begin{align}
\cI_\rho(A:C|B)\le\int_{-\infty}^{\infty}\kappa(t)\,m(t)\,dt. \label{eq:logP}
\end{align}
\end{claim}

Since $F(z)$ is a finite sum of exponentials $e^{z\omega}$ with real $\omega$, Eq.~\eqref{eq:Px} expresses $F(1-\epsilon)$ by the values of $F$ on the two boundary lines, and the term of first order in $\epsilon$ gives Eq.~\eqref{eq:realtime}. The line ${\rm Re}\,z=0$ contributes nonpositively, since $|F(it)|\le1$ by H\"older's inequality. On the line ${\rm Re}\,z=1$, the kernel $\kappa(t)$ decays as $e^{-\pi|t|}$, so that only the real times $T=\beta|t|\lesssim\beta$ are relevant, which leads to $\xi_\beta=\orderof{\beta}$. In Eq.~\eqref{eq:logP}, ${\rm Re}\,F-1$ is replaced by $\log|F|$, which is justified by the subharmonicity of $\log|F|$.

\begin{claim}[Lemma~S13 and Proposition~S14] \label{cl:right}
For all operators $O_{AB}$ on $AB$ and $O_{BC}$ on $BC$,
\begin{align}
&\bigl|\tr\bigl(\rho_{AB}^{1+it}\rho_B^{-1-it}\rho_{BC}^{1+it}O_{BC}O_{AB}\bigr)\bigr| \notag\\
&\qquad\qquad\qquad\le\nnorm{O_{AB}}\nnorm{O_{BC}}. \label{eq:gen}
\end{align}
Consequently, $|F(1+it)|\le\nu(e^{-it\beta H})$ for all real $t$.
\end{claim}

On the line ${\rm Re}\,z=1$, the function is
\begin{align}
F(1+it)=\tr\bigl(\rho_{AB}^{1+it}\rho_B^{-1-it}\rho_{BC}^{1+it}\rho^{-it}\bigr), \label{eq:Fright}
\end{align}
where $\rho^{-it}=Z_\beta^{it}e^{it\beta H}$ is the real-time evolution up to a phase. For a single product $O_{BC}O_{AB}$ in place of $\rho^{-it}$, the partial traces over $A$ and $C$ can be taken independently, and the trace becomes $\tr_B(X_B\rho_B^{-it}Y_B)$ with $X_B:=\tr_A(O_{AB}\rho_{AB}^{1+it})\rho_B^{-1/2}$ and $Y_B:=\rho_B^{-1/2}\tr_C(\rho_{BC}^{1+it}O_{BC})$. The consistency $\tr_A\rho_{AB}=\rho_B=\tr_C\rho_{BC}$ and the Cauchy-Schwarz inequality give $\nnorm{X_B}_2\le\nnorm{O_{AB}}$ and $\nnorm{Y_B}_2\le\nnorm{O_{BC}}$ in the Hilbert-Schmidt norm, so that $\rho_B^{-1}$ is cancelled without any bound on its norm. Inserting the adjoint $e^{it\beta H}=\sum_aY^{(a)\dagger}_{BC}X^{(a)\dagger}_{AB}$ of any decomposition~\eqref{eq:SHD} into Eq.~\eqref{eq:Fright} gives
\begin{align}
|F(1+it)|\le\sum_a\nnorm{X^{(a)}_{AB}}\nnorm{Y^{(a)}_{BC}}, \label{eq:rightsum}
\end{align}
and taking the infimum over the decompositions gives the claim. With $m(t)=\log\nu(e^{-it\beta H})$, Claims~\ref{cl:Fourier} and~\ref{cl:right} yield the first inequality in Eq.~\eqref{eq:chain} [Theorem~S3].

\emph{The factorization norm.---}For an operator $W$, $\nu(W)$ is the infimum of $\sum_a\nnorm{X_a}\nnorm{Y_a}$ over all finite decompositions $W=\sum_aX_aY_a$ with $X_a$ on $AB$ and $Y_a$ on $BC$, in this order. It is a norm with $\nnorm{W}\le\nu(W)\le d^{2|C|}\nnorm{W}$ [Lemma~S25], and it is invariant under unitaries on the appropriate sides,
\begin{align}
\nu(U_{AB}W)=\nu(WU_{BC})=\nu(U_CW)=\nu(W), \label{eq:inv}
\end{align}
since such unitaries are absorbed into the factors; in particular, $\nu(e^{-iTH})=1$ for commuting Hamiltonians. Unlike the operator norm, however, $\nu(OX)$ cannot be bounded by $\nnorm{O}\nu(X)$ for a general local operator $O$ [Appendix~S.A\,2]. The influence of the evolution on each site therefore has to be measured inside $\nu$, uniformly in the operator on which it acts.

\emph{Reduction to particle transport.---}We next bound the factorization norm of the real-time evolution.

\begin{claim}[Theorem~S4 and Lemma~S5] \label{cl:transport}
For all $T\ge0$, $\log\nu(e^{\mp iTH})\le\mathcal{N}(T)$ with $\mathcal{N}(T)$ in Eq.~\eqref{eq:Ndef}.
\end{claim}

The proof is based on the following three definitions.

(a) \emph{A single product.} We decompose $e^{-iTH}$ by the product formula into a circuit of gates $G_n=e^{-i\delta s\,h_n}$ $(n=1,\ldots,N)$, where $h_n$ is an interaction term on $Z_n$, and take the limit $\delta s\to0$ at the end, which is allowed since $\nu$ is continuous on a finite system [Lemma~S25]. We write $G_n\cdots G_1=X^{(n)}Y^{(n)}$ with a unitary $Y^{(n)}$ on $BC$ and update the factors as
\begin{align}
X^{(n)}&=G_nX^{(n-1)}G_n^\dagger,\qquad Y^{(n)}=G_nY^{(n-1)}, \notag\\
X^{(n)}&=G_nX^{(n-1)},\qquad\quad\ \ Y^{(n)}=Y^{(n-1)}, \label{eq:update}
\end{align}
for a gate inside $BC$ and for a gate acting on $A$, respectively. A gate inside $BC$ only moves the existing nontrivial action of $X^{(n-1)}$, whereas a gate acting on $A$ creates new components on $B$, i.e., particles. By Eq.~\eqref{eq:inv}, $\nu(e^{-iTH})=\nu(X^{(N)})$.

(b) \emph{An auxiliary norm.} We cut the circuit right after the $n$th gate. The gates after the cut, with those acting on $A$ removed, form the subsequent circuit $V^{(n)}$ inside $BC$, which determines whether the components of $X^{(n)}$ on $B$ obstruct the factorization. Rather than following the actual subsequent circuit, we allow each of its gates $G_m$ to be replaced by any unitary $\hat G_m$ on $Z_m$ with $\nnorm{\hat G_m-1}\le\delta s\nnorm{h_m}$ [Definition~S15] and take the worst case, which is natural for an upper bound,
\begin{align}
\nu_n(X):=\sup_{V^{(n)}}\nu\bigl(V^{(n)}X\bigr) \label{eq:aux}
\end{align}
[Definition~S16]. Then $\nu_0(X^{(0)})=1$ and $\nu_N(X^{(N)})=\nu(e^{-iTH})$. Since the conjugation by a product unitary $Q$ maps the admissible circuits onto themselves, $\nu_n(QX)=\nu_n(X)$ [Lemma~S17]. Hence, product unitaries that appear in front of the input do not increase $\nu_n$, and the contributions of different sites add up, whereas they would multiply for a fixed circuit.

(c) \emph{Single-site weights.} The weights should detect only the influence originating from $C$. The gates of $V^{(n)}$ inside $B$ spread operators over $B$, so that $V^{(n)}$ is nonlocal on $B$; however, this spreading does not obstruct the factorization, since any operator on $B$ can be absorbed into the factors on $AB$. We therefore remove it and set $\tilde V^{(n)}:=(V^{(n)}_B)^\dagger V^{(n)}$, where $V^{(n)}_B$ is the product of the gates of $V^{(n)}$ inside $B$; by Eq.~\eqref{eq:inv}, $\nu(\tilde V^{(n)}X)=\nu(V^{(n)}X)$. For example, if every gate of $V^{(n)}$ acts inside $B$ or inside $C$, then $\tilde V^{(n)}$ acts only on $C$. In general, the nontrivial action of $\tilde V^{(n)}$ on $B$ is the influence that has propagated from $C$. We call $w_i^{(n)}\ge0$ a weight of the site $i\in B$ if
\begin{align}
\nu\bigl([\tilde V^{(n)},U_i]X\bigr)\le2w_i^{(n)}\nu_n(X) \label{eq:wdef}
\end{align}
for all admissible $V^{(n)}$, all unitaries $U_i$ on $i$, and all operators $X$ [Definition~S18]. The weight plays the role of the density of particles emitted by the source $C$.

\begin{claim}[Lemma~S19 and Propositions~S20 and~S22] \label{cl:rec}
Let $w_i^{(N)}=0$ for $i\in B$, and fix $w\equiv0$ on $A$ and $w\equiv1$ on $C$. When the cut is moved from $n$ to $n-1$ across a gate inside $BC$, set
\begin{align}
w_i^{(n-1)}=w_i^{(n)}+2d^{|Z_n|}\delta s\nnorm{h_n}\sum_{j\in Z_n}w_j^{(n)} \label{eq:rec}
\end{align}
for $i\in Z_n\cap B$, and $w_i^{(n-1)}=w_i^{(n)}$ otherwise. Then $w_i^{(n)}$ and $\min\{1,w_i^{(n)}\}$ are weights at every step $n$.
\end{claim}

Equation~\eqref{eq:rec} is a discrete transport equation running backward in time from the source $C$, whose continuum limit is Eq.~\eqref{eq:weight}; it is linear owing to the invariance of $\nu_n$ under product unitaries. Its solution is a sum over the paths of the particles emitted by $C$, and a site that shares an interaction term with $A$ is reached only by paths of at least $R-1$ steps. Hence, the weights decay exponentially with the distance from $C$; in the continuum limit, $w_j(\tau)\le\sum_{\ell\ge R-1}(Kg\tau)^\ell/\ell!$ for these sites, which is the Lieb-Robinson bound [Lemma~S5].

\begin{claim}[Lemmas~S17, S19 and Proposition~S21] \label{cl:forward}
A gate inside $BC$ does not increase the auxiliary norm, $\nu_n(X^{(n)})\le\nu_{n-1}(X^{(n-1)})$, whereas a gate acting on $A$ amplifies it at most as
\begin{align}
\nu_n(X^{(n)})\le\ &\nu_{n-1}(X^{(n-1)}) \notag\\
&\times\Bigl(1+2d^{|Z_n|}\delta s\nnorm{h_n}\sum_{j\in Z_n\cap B}w_j^{(n)}\Bigr). \label{eq:forward}
\end{align}
\end{claim}

A gate inside $BC$ is only moved from the subsequent circuit, over which the supremum is taken, to the executed part, so that only the gates acting on $A$ increase $\nu_n$. Such a gate does not commute with the subsequent circuit, and its commutator with $\tilde V^{(n)}$ is bounded through Eq.~\eqref{eq:wdef} by the weights on $Z_n\cap B$, i.e., by the density of the particles from $C$ that have reached the gate. Multiplying Eq.~\eqref{eq:forward} over all the gates, using $\log(1+x)\le x$, and taking $\delta s\to0$, we obtain the transport bound~\eqref{eq:LRcost}. Inserting the Lieb-Robinson bound on the weights next to $A$ and $\sum_{Z\cap A\neq\emptyset}2d^k\nnorm{h_Z}|Z\cap B|\le Kg|\partial A|$, we arrive at Claim~\ref{cl:transport}.

\clearpage
\onecolumngrid
\makeatletter
\let\addcontentsline\SMorigaddcontentsline
\def\bibsection{\par\onecolumngrid@push\begingroup\baselineskip26\p@\bib@device{\textwidth}{245.5\p@}\endgroup\nobreak\@nobreaktrue\addvspace{19\p@}\par\onecolumngrid@pop}
\let\@FMN@list\relax
\def\NAT@bibsetnum#1{\setlength{\topsep}{\z@}\NATx@bibsetnum{\ref{LastBibItemS}}}
\def\endthebibliography{\auto@bib@innerbib\edef\@currentlabel{\arabic{NAT@ctr}}\label{LastBibItemS}\endNAT@thebibliography\aftergroup\auto@bib@empty}
\makeatother
\setcounter{secnumdepth}{4}
\setcounter{section}{0}
\setcounter{equation}{0}
\setcounter{figure}{0}
\setcounter{table}{0}
\renewcommand{\theequation}{S.\arabic{equation}}
\renewcommand{\thesection}{S.\Roman{section}}
\renewcommand{\thetable}{S.\Roman{table}}
\renewcommand{\thefigure}{S\arabic{figure}}
\providecommand{\theHequation}{}\renewcommand{\theHequation}{S.\arabic{equation}}
\providecommand{\theHsection}{}\renewcommand{\theHsection}{S.\Roman{section}}
\providecommand{\theHtable}{}\renewcommand{\theHtable}{S.\Roman{table}}
\providecommand{\theHfigure}{}\renewcommand{\theHfigure}{S\arabic{figure}}

\begin{center}
{\large\bfseries Supplemental Material for ``Quantum Thermal States Are Globally Markov at Any Temperature''\par}
\vspace{3mm}
Hideaki Nishikawa and Tomotaka Kuwahara
\end{center}
\vspace{2mm}
\tableofcontents

\section{Setup, main result, and proof of the main theorem} \label{sec:setup}

In this Supplemental Material, we prove that the conditional mutual information (CMI) of a quantum Gibbs state at finite temperature decays exponentially with the distance between $A$ and $C$, when the system is divided into three regions $A$, $B$, and $C$. The decay of the CMI of Gibbs states has been shown above a threshold temperature~\cite{Sref:BLMT2025dobrushin,Sref:KimYangLee2026} (see also Ref.~\cite{Sref:KKB2020} and its erratum) and, at arbitrary temperatures, with a prefactor that depends on the Hilbert-space dimension of $AC$ in dimensions greater than one~\cite{Sref:Kuwahara2025}. The local Markov property at arbitrary temperatures, i.e., the existence of quasilocal recovery maps for local regions, has been shown in Refs.~\cite{Sref:ChenRouze2025,Sref:Yang2026}. Our proof is based on ordered decompositions of the real-time evolution and on single-site weights.

\subsection{Setup and notation}

We consider a quantum spin system on a finite set of sites $\Lam$, where the Hilbert space of each site has dimension at most $d$. An operator is said to be supported on $X\subseteq\Lam$ if it acts as the identity on $X^\co:=\Lam\setminus X$; operators on $X$ are always identified with their extensions by the identity. The partial trace over $X$ is denoted by $\tr_X$. We use the operator norm $\norm{\cdot}$ and the Hilbert-Schmidt norm $\norm{O}_2:=[\tr(O^\dagger O)]^{1/2}$. All logarithms are natural.

The Hamiltonian is $k$-local with bounded one-site energy:
\begin{align}
H=\sum_{Z\subseteq\Lam:\,1\le|Z|\le k}h_Z,\qquad h_Z=h_Z^\dagger \ \ \text{supported on $Z$},\qquad \max_{i\in\Lam}\sum_{Z:\,Z\ni i}\norm{h_Z}\le g. \label{S:Ham}
\end{align}
The \emph{interaction graph} has the vertex set $\Lam$, and two distinct sites $i,i'$ are adjacent if there exists $Z\ni i,i'$ with $h_Z\neq0$. The graph distance is denoted by $d_{i,i'}$ ($d_{i,i'}=\infty$ if the two sites are not connected), and $d_{X,Y}:=\min_{i\in X,i'\in Y}d_{i,i'}$ for $X,Y\subseteq\Lam$. For example, in a chain with nearest-neighbor interactions and a buffer $B$ of $m$ sites between $A$ and $C$, we have $d_{A,C}=m+1$. For $X\subset\Lam$, the boundary energy is
\begin{align}
g_{\partial X}:=\sum_{Z:\,Z\cap X\neq\emptyset,\ Z\cap X^\co\neq\emptyset}\norm{h_Z}. \label{S:bdry}
\end{align}
If $\partial X:=\{i\in X: d_{i,X^\co}=1\}$ denotes the inner boundary, every $Z$ in the sum~\eqref{S:bdry} with $h_Z\neq0$ contains a site of $\partial X$, and hence
\begin{align}
g_{\partial X}\le\sum_{i\in\partial X}\sum_{Z\ni i}\norm{h_Z}\le g|\partial X|. \label{S:bdry2}
\end{align}
For a Hamiltonian on a $D$-dimensional lattice with interaction range $r$ (i.e., $h_Z=0$ if the diameter of $Z$ exceeds $r$), every edge of the interaction graph connects two sites within the lattice distance $r$, so that $d_{X,Y}\ge{\rm dist}(X,Y)/r$ with the lattice distance ${\rm dist}$.

The Gibbs state and the partition function are $\rhob:=e^{-\beta H}/Z_\beta$ and $Z_\beta:=\tr(e^{-\beta H})$ with $0<\beta<\infty$. For a state $\rho$ on $\Lam$ and $L\subseteq\Lam$, $\rho_L:=\tr_{L^\co}(\rho)$ is the reduced density matrix and $S(\rho_L):=-\tr(\rho_L\log\rho_L)$ the von Neumann entropy. Throughout, $\Lam=A\sqcup B\sqcup C$ is a partition of the \emph{entire} system into three subsets with $A,C\neq\emptyset$, and
\begin{align}
\cI_\rho(A:C|B):=S(\rho_{AB})+S(\rho_{BC})-S(\rho_{ABC})-S(\rho_B),\qquad R:=d_{A,C},\qquad \Jb:=\min\br{g_{\partial A},g_{\partial C}}. \label{S:CMI}
\end{align}
The constant that governs all the estimates is
\begin{align}
K:=2kd^k. \label{S:K}
\end{align}
The basic parameters are summarized in Table~\ref{tab:param}. In the proofs we simply write $\rho$ for the Gibbs state $\rhob$.

\begin{table}[h]
\caption{Basic parameters.} \label{tab:param}
\begin{ruledtabular}
\begin{tabular}{ll}
Definition & Parameter \\
\hline
Local dimension & $d$ \\
Maximum number of sites in an interaction term [Eq.~\eqref{S:Ham}] & $k$ \\
One-site energy [Eq.~\eqref{S:Ham}] & $g$ \\
Boundary energy [Eq.~\eqref{S:bdry}] & $g_{\partial A}$, $g_{\partial C}$ \\
Distance between $A$ and $C$ on the interaction graph & $R$ \\
Constant $2kd^k$ & $K$ \\
\end{tabular}
\end{ruledtabular}
\end{table}

\subsection{Main result}

\begin{Stheorem}[Exponential clustering of the CMI] \label{Sthm:main}
For every $0<\beta<\infty$ and every tripartition $\Lam=A\sqcup B\sqcup C$, the Gibbs state $\rhob$ of the Hamiltonian~\eqref{S:Ham} satisfies
\begin{align}
\cI_{\rhob}(A:C|B)\le2K\beta\Jb\exp\br{-\frac{\pi R}{12(1+K\beta g)}}. \label{S:main}
\end{align}
In particular,
\begin{align}
\cI_{\rhob}(A:C|B)\le2K\beta g\,\min(|\partial A|,|\partial C|)\,e^{-R/\xi_\beta},\qquad \xi_\beta:=\frac{12K(1+\beta g)}{\pi}. \label{S:main2}
\end{align}
\end{Stheorem}

\begin{remark}
The inequality~\eqref{S:main2} follows from Eq.~\eqref{S:main} by Eq.~\eqref{S:bdry2} and $1+K\beta g\le K(1+\beta g)$; it is Theorem~1 of the main text. For fixed $d$ and $k$, the decay length is $\orderof{1+\beta g}$, i.e., it grows only linearly with $\beta$.

The bound~\eqref{S:main} should be compared with the thermal area law~\cite{Sref:Wolf2008},
\begin{align}
\cI_{\rhob}(A:C|B)\le\cI_{\rhob}(A:BC)\le2\beta g_{\partial A}, \label{S:area}
\end{align}
which holds at every distance, and likewise with $C$ in place of $A$. Here $\cI_\rho(A:BC):=S(\rho_A)+S(\rho_{BC})-S(\rho)$. For $\rho=\rhob$ and $\sigma:=\rho_A\otimes\rho_{BC}$, the relative entropy $S(\sigma\|\rho)=\beta\,\tr[H(\sigma-\rho)]-\cI_\rho(A:BC)$ is nonnegative, and only the terms acting on both $A$ and $BC$ contribute to $\tr[H(\sigma-\rho)]$, each by at most $2\norm{h_Z}$; the first inequality is the chain rule $\cI_\rho(A:C|B)=\cI_\rho(A:BC)-\cI_\rho(A:B)$ with $\cI_\rho(A:B)\ge0$. Hence Eq.~\eqref{S:main} is weaker than the area law as long as $K\exp[-\pi R/(12(1+K\beta g))]\ge1$, in particular for $R=1$ since $K\ge4$, and it is informative only at larger distances. In the proof, these short distances are covered by Eq.~\eqref{S:area}.
\end{remark}

\subsection{Key of the proof}

The proof of Theorem~\ref{Sthm:main} consists of two reductions, which we state in this subsection as Theorems~\ref{Sthm:red} and~\ref{Sthm:LR}. The first reduces the CMI to the factorization norm of the real-time evolution, and the second reduces this norm to the transport of particles. They are combined in Sec.~\ref{sec:proof} and proved in Part~I (Sec.~\ref{sec:red}) and Part~II (Sec.~\ref{sec:LR}), respectively. Throughout, let $R\ge2$, so that no interaction term acts on both $A$ and $C$, and split the Hamiltonian as
\begin{align}
H=H_{AB}+H_{BC},\qquad H_{AB}:=\sum_{Z:\,Z\cap A\neq\emptyset}h_Z,\qquad H_{BC}:=\sum_{Z:\,Z\cap A=\emptyset}h_Z, \label{S:split}
\end{align}
where $H_{AB}$ is supported on $AB$ and $H_{BC}$ on $BC$; the terms inside $B$ are included in $H_{BC}$ once.

\emph{First reduction: from the CMI to the factorization norm.} We generalize the expression of the CMI in terms of the entanglement Hamiltonians (EHs) of the subsystems by a complex parameter $z$, and connect it with the real-time evolution by the physical Hamiltonian through the Fourier transform in $z$. This consists of the following four stages.

\emph{(i) EH representation.} With $\tilde H_X:=-\log\rho_X$, we have $\cI_\rho(A:C|B)=\tr[\rho(\tilde H_{AB}+\tilde H_{BC}-\tilde H_B-\tilde H_{ABC})]$ (Sec.~\ref{sec:EH}). The expansion of the EHs was treated directly in Ref.~\cite{Sref:Kuwahara2025}. Here we do not investigate the locality of the EHs of the subsystems.

\emph{(ii) Generalization by a complex parameter.} The analytic function
\begin{align}
F(z)=\tr\brr{e^{-z\tilde H_{AB}}e^{z\tilde H_B}e^{-z\tilde H_{BC}}e^{-(1-z)\tilde H_{ABC}}} \notag
\end{align}
satisfies $F(0)=F(1)=1$ and $F'(0)=F'(1)=-\cI_\rho(A:C|B)$ (Lemma~\ref{Slem:deriv}). We use the right end point $z=1$.

\emph{(iii) Fourier transform in $z$.} The function $F(z)$ is a finite sum of terms of the form $e^{z\omega}$. Expressing the values of each term inside the strip $0\le{\rm Re}\,z\le1$ by Fourier integrals of its values on the boundary, we obtain
\begin{align}
F(1-\epsilon)=\int_{-\infty}^\infty P_\epsilon(t)F(it)\,dt+\int_{-\infty}^\infty P_{1-\epsilon}(t)F(1+it)\,dt \notag
\end{align}
(Lemma~\ref{Slem:Poisson}). On the right boundary $z=1+it$, the factor $e^{-(1-z)\tilde H_{ABC}}$ of the whole system becomes the real-time evolution $e^{it\beta H}$ up to a phase.

\emph{(iv) Reduction to the strong HHKL decomposition.} On the right boundary, the partial traces over $A$ and $C$ and the Cauchy-Schwarz inequality show that a product of an operator on $AB$ and an operator on $BC$ contributes to $|F(1+it)|$ at most the product of their norms (Lemma~\ref{Slem:gen}). Decomposing the real-time evolution into a sum of such products, we obtain $|F(1+it)|\le\nu(e^{-it\beta H})$ (Proposition~\ref{Sprop:right}) with the following norm.

\begin{definition}[Strong HHKL decomposition and factorization norm] \label{Sdef:nu}
For an operator $W$ on $\Lam$, we define
\begin{align}
\nu(W):=\inf\brrr{\sum_a\norm{X_{a}}\norm{Y_{a}}\ :\ W=\sum_aX_{a}Y_{a}}, \label{S:nu}
\end{align}
where the infimum is taken over all the finite decompositions of $W$ into products of an operator $X_a$ supported on $AB$ and an operator $Y_a$ supported on $BC$, in this order. In the main text, $X_a$ and $Y_a$ are written as $X^{(a)}_{AB}$ and $Y^{(a)}_{BC}$ to indicate the supports. The supports of $X_a$ and $Y_a$ may overlap on $B$, and the decomposition is an equality, not an approximation. For the time evolution $W=e^{-it\beta H}$, we call such a decomposition a \emph{strong Haah-Hastings-Kothari-Low (HHKL) decomposition} of $e^{-it\beta H}$. We call $\nu(W)$ the \emph{factorization norm} of $W$; $\nu(e^{-it\beta H})$ is the infimum of $\sum_a\norm{X_a}\norm{Y_a}$ over all strong HHKL decompositions.
\end{definition}

Since $\log|F|$ is subharmonic, the Fourier formula of stage~(iii) holds for $\log|F|$ as an upper bound (Proposition~\ref{Sprop:logP}). The logarithm of this bound can therefore be taken before the integration over the real time, and we obtain the first reduction.

\begin{Stheorem}[Reduction to the strong HHKL decomposition] \label{Sthm:red}
Let $R\ge2$. Then
\begin{align}
\cI_{\rhob}(A:C|B)\le\frac{\pi}{4}\int_{-\infty}^\infty\frac{\log\nu\br{e^{-it\beta H}}}{\sinh^2(\pi t/2)}\,dt. \label{S:red}
\end{align}
\end{Stheorem}

\begin{remark}
Theorem~\ref{Sthm:red} involves neither the EHs of the subsystems nor the Gibbs state, except through the real-time evolution $e^{-it\beta H}$. The CMI is thus controlled by how far the real-time evolution is from a product of an operator on $AB$ and an operator on $BC$, as measured by $\nu$. The integrand is nonnegative, since $\nu(e^{-it\beta H})\ge\norm{e^{-it\beta H}}=1$. For commuting Hamiltonians, $e^{-it\beta H}=e^{-it\beta H_{AB}}e^{-it\beta H_{BC}}$ gives $\nu(e^{-it\beta H})=1$, and Theorem~\ref{Sthm:red} reproduces the exact Markov property~\cite{Sref:LeiferPoulin2008,Sref:BrownPoulin2012}. Near $t=0$, $\nu(e^{-it\beta H})=1+\orderof{t^2}$ cancels the singularity of the kernel (Sec.~\ref{sec:SHD}). The kernel decays as $e^{-\pi|t|}$, so that only the real times $\beta|t|\lesssim\beta$ matter; this is the origin of the linear dependence of the decay length on $\beta$. Since the logarithm is taken before the integration, the bound is linear in the boundary energy rather than exponential (Sec.~\ref{sec:log}).

The ordinary HHKL decomposition~\cite{Sref:HHKL2021} approximates $e^{-it\beta H}$ by a single product $U_{AB}U_{BC}$ of unitaries on $AB$ and on $BC$ and estimates the remainder, the tail, in the operator norm. Theorem~\ref{Sthm:red} requires instead that the whole $e^{-it\beta H}$, including the tail, be expanded into ordered products with a small sum of the norms. A small tail in the operator norm does not imply a small factorization norm (Sec.~\ref{sec:HHKL}).
\end{remark}

\emph{Second reduction: from the factorization norm to particle transport.} The second reduction concerns the real-time dynamics only and does not refer to the Gibbs state. We formulate it for time-dependent Hamiltonians $H(s)=\sum_{|Z|\le k}h_Z(s)$, where each $h_Z(s)$ is a bounded and piecewise continuous self-adjoint operator supported on $Z$, and denote by $W(T)$ the time evolution from the time $0$ to $T$, i.e., $dW(s)/ds=-iH(s)W(s)$ and $W(0)=1$. Viewed forward in time, an interaction term acting on $A$ creates a nontrivial action on $B$, and the terms inside $BC$ carry it; the factorization norm grows when this action reaches $C$. We count this backward in time by single-site weights, which play the role of the density of particles emitted by the source $C$~\cite{Sref:SHOE2011}.

\begin{Stheorem}[Transport bound for the factorization norm] \label{Sthm:LR}
Let $w(\tau)=\{w_i(\tau)\}_{i\in BC}$ be the solution of the linear equation
\begin{align}
\frac{dw_i}{d\tau}=2d^k\sum_{Z\subseteq BC:\,Z\ni i}\norm{h_Z(T-\tau)}\sum_{j\in Z}w_j(\tau)\quad(i\in B),\qquad w_i(0)=0\quad(i\in B),\qquad w_i(\tau)=1\quad(i\in C). \label{S:weq}
\end{align}
Then
\begin{align}
\log\nu(W(T))\le2d^k\int_0^Td\tau\sum_{Z:\,Z\cap A\neq\emptyset}\norm{h_Z(T-\tau)}\sum_{j\in Z\cap BC}\min\{1,w_j(\tau)\}. \label{S:LR}
\end{align}
\end{Stheorem}

\begin{remark}
Here $\tau$ is the time measured backward from the final time $T$. Equation~\eqref{S:weq} is a transport equation of particles emitted by the source $C$, on which the weights are fixed to $1$; the interaction terms inside $BC$ carry the particles. The right-hand side of Eq.~\eqref{S:LR} is the time integral of the particle density picked up by the interaction terms acting on $A$ (Sec.~\ref{sec:transport}); only these terms contribute. Equation~\eqref{S:weq} is the nonnegative linear recursion behind the Lieb-Robinson bound, so that the bound~\eqref{S:LR} inherits the light cone of the Lieb-Robinson type, and the minimum with $1$ removes the exponential growth of the weights at long times. For $R\ge2$, no term acts on both $A$ and $C$, so that $Z\cap BC=Z\cap B$ in Eq.~\eqref{S:LR}; this is the form used in Eq.~(14) of the main text.
\end{remark}

Counting the paths of the transport equation~\eqref{S:weq} on the interaction graph turns Theorem~\ref{Sthm:LR} into a bound of the Lieb-Robinson type on $\log\nu(e^{-it\beta H})$ (Lemma~\ref{Slem:path} below). Inserting it into Theorem~\ref{Sthm:red} and integrating over the real time completes the proof (Sec.~\ref{sec:proof}).

\subsection{Proof of \texorpdfstring{Theorem~\ref{Sthm:main}}{Theorem S1}} \label{sec:proof}

Theorem~\ref{Sthm:main} follows from three ingredients:
\begin{enumerate}
\item[(a)] Theorem~\ref{Sthm:red}, which bounds the CMI by the integral of $\log\nu(e^{-it\beta H})$ against the kernel $\pi/[4\sinh^2(\pi t/2)]$;
\item[(b)] Lemma~\ref{Slem:path} below, which bounds $\log\nu(e^{-it\beta H})$ by a function of the Lieb-Robinson type that is $\orderof{|t|^R}$ at short times and grows at most linearly at long times; it follows from Theorem~\ref{Sthm:LR} by counting the paths along which the weights propagate on the interaction graph;
\item[(c)] the thermal area law~\eqref{S:area}, which is used at short distances.
\end{enumerate}
Given these, the proof is an elementary integration over the real time, which we present in this subsection. Theorem~\ref{Sthm:red} is proved in Part~I (Sec.~\ref{sec:red}), and Theorem~\ref{Sthm:LR} and Lemma~\ref{Slem:path} are proved in Part~II (Sec.~\ref{sec:LR}).

In this subsection, $H$ is time independent and $\rho=\rhob$. Exchanging the names of $A$ and $C$ if necessary, we assume
\begin{align}
g_{\partial A}\le g_{\partial C},\qquad\text{i.e.,}\qquad g_{\partial A}=\Jb. \label{S:order}
\end{align}
When $A$ and $C$ are exchanged, the order of the factors in the function $F(z)$ and in the factorization norm~\eqref{S:nu} is exchanged simultaneously; since the CMI is symmetric in $A$ and $C$, the smaller of the two bounds can be used.

For $R=1$, we have $Ke^{-\pi/[12(1+K\beta g)]}\ge4e^{-\pi/12}>1$, and Theorem~\ref{Sthm:main} follows from Eq.~\eqref{S:area}. For $R=\infty$, the Gibbs state is a product over the connected components of the interaction graph, each of which does not meet at least one of $A$ and $C$, and the additivity of the entropy gives $\cI_\rho(A:C|B)=0$. In the following, $2\le R<\infty$.

\begin{lemma}[Factorization norm on the interaction graph] \label{Slem:path}
Let $2\le R<\infty$ and $g_{\partial A}\le g_{\partial C}$. For every $t\in\mathbb{R}$,
\begin{align}
\log\nu\br{e^{-it\beta H}}\le K\beta g_{\partial A}\int_0^{|t|}\min\brrr{1,\ \sum_{\ell\ge R-1}\frac{(K\beta gu)^\ell}{\ell!}}du. \label{S:path}
\end{align}
\end{lemma}

\begin{remark}
The sum in Eq.~\eqref{S:path} bounds the weights at the sites next to $A$, which are reached from $C$ only along paths of at least $R-1$ steps, and the minimum with $1$ is the truncation of the weights (Proposition~\ref{Sprop:trunc}). The right-hand side of Eq.~\eqref{S:path} is thus $\orderof{|t|^R}$ at the origin, which cancels the singularity of the kernel in Eq.~\eqref{S:red}, and it does not exceed $K\beta g_{\partial A}|t|$ at long times. With $T=\beta|t|$ and $g_{\partial A}\le g|\partial A|$, it is at most the Lieb-Robinson-type function $\mathcal{N}(T)$ used in the End Matter of the main text.
\end{remark}

Lemma~\ref{Slem:path} is proved in Sec.~\ref{sec:path}. We now combine the ingredients.

\begin{proof}[Proof of Theorem~\ref{Sthm:main}]
The cases $R=1$ and $R=\infty$ have been treated above. Let $2\le R<\infty$ and $g_{\partial A}\le g_{\partial C}$.

\emph{Exchange of the integrals.} We insert Eq.~\eqref{S:path} into Eq.~\eqref{S:red}. The bound~\eqref{S:path} is even in $t$ and the integrand is nonnegative, so that the order of the integrals can be exchanged:
\begin{align}
\cI_\rho(A:C|B)&\le\frac{\pi K\beta g_{\partial A}}{2}\int_0^\infty\frac{dt}{\sinh^2(\pi t/2)}\int_0^t\min\brrr{1,\sum_{\ell\ge R-1}\frac{(K\beta gu)^\ell}{\ell!}}du \notag\\
&=K\beta g_{\partial A}\int_0^\infty\frac{2}{e^{\pi u}-1}\min\brrr{1,\sum_{\ell\ge R-1}\frac{(K\beta gu)^\ell}{\ell!}}du, \label{S:uint}
\end{align}
where $(\pi/2)\int_u^\infty\sinh^{-2}(\pi t/2)dt=\coth(\pi u/2)-1=2/(e^{\pi u}-1)$. We compare the propagation time of the weights with the decay time of the kernel and split the integral at
\begin{align}
u_\ast:=\frac{R}{12(1+K\beta g)}. \label{S:ustar}
\end{align}
If $e^{-\pi u_\ast}\ge1/2$, then $Ke^{-\pi u_\ast}\ge1$ by $K\ge4$, and the theorem follows from the area law~\eqref{S:area}. We assume $e^{-\pi u_\ast}<1/2$ below.

\emph{Short times.} For $u\le u_\ast$, we use the contribution of the shortest paths. Let $q:=R-1\ge1$. For $0<x\le q$, multiplying each term with $\ell\ge q$ by $(q/x)^{\ell-q}\ge1$,
\begin{align}
\sum_{\ell\ge q}\frac{x^\ell}{\ell!}\le\br{\frac{x}{q}}^q\sum_{\ell\ge q}\frac{q^\ell}{\ell!}\le\br{\frac{ex}{q}}^q. \notag
\end{align}
For $0<u\le u_\ast$ and $x=K\beta gu$, since $R\ge2$ implies $K\beta gu_\ast\le R/12\le q/6$,
\begin{align}
\sum_{\ell\ge q}\frac{(K\beta gu)^\ell}{\ell!}\le\br{\frac{e}{6}}^q\br{\frac{u}{u_\ast}}^q\le2^{-q}\br{\frac{u}{u_\ast}}^q. \notag
\end{align}
The factor $(u/u_\ast)^q$ is kept, since the kernel in Eq.~\eqref{S:uint} has the singularity $1/u$ at the origin. With $e^{\pi u}-1\ge\pi u$,
\begin{align}
\int_0^{u_\ast}\frac{2}{e^{\pi u}-1}\min\brrr{1,\sum_{\ell\ge q}\frac{(K\beta gu)^\ell}{\ell!}}du\le\int_0^{u_\ast}\frac{2}{\pi u}2^{-q}\br{\frac{u}{u_\ast}}^qdu=\frac{2}{\pi q}2^{-q}\le\frac{2}{\pi}e^{-\pi u_\ast}, \label{S:short}
\end{align}
where the last inequality uses $q\ge1$ and $\pi u_\ast\le\pi R/12\le\pi q/6\le q\log2$.

\emph{Long times.} For $u\ge u_\ast$, we bound the minimum in Eq.~\eqref{S:uint} by $1$, which originates from the bound~\eqref{S:trivial} on the single-site commutators. Since $e^{-\pi u}\le e^{-\pi u_\ast}<1/2$,
\begin{align}
\int_{u_\ast}^\infty\frac{2}{e^{\pi u}-1}\min\brrr{1,\sum_{\ell\ge q}\frac{(K\beta gu)^\ell}{\ell!}}du\le\int_{u_\ast}^\infty\frac{2e^{-\pi u}}{1-e^{-\pi u}}du\le\int_{u_\ast}^\infty4e^{-\pi u}du=\frac{4}{\pi}e^{-\pi u_\ast}. \label{S:long}
\end{align}
At low temperatures the solution of the linear equation for the weights may grow rapidly, but the value entering the factorization norm is truncated at $1$; no condition of high temperatures such as $K\beta g<\pi$ is needed.

\emph{Conclusion.} Inserting Eqs.~\eqref{S:short} and~\eqref{S:long} into Eq.~\eqref{S:uint} and using $6/\pi<2$,
\begin{align}
\cI_\rho(A:C|B)\le\frac{6}{\pi}K\beta g_{\partial A}e^{-\pi u_\ast}\le2K\beta g_{\partial A}\exp\br{-\frac{\pi R}{12(1+K\beta g)}}. \notag
\end{align}
Together with the short distances covered by Eq.~\eqref{S:area} and the symmetry in $A$ and $C$, this proves Eq.~\eqref{S:main}.
\end{proof}

Dropping the minimum in the integral~\eqref{S:uint} gives a bound that is perturbative in $\beta$.

\begin{corol}[High temperatures] \label{Scor:highT}
Let $\beta_c:=\pi/(Kg)$. For $\beta<\beta_c$,
\begin{align}
\cI_{\rhob}(A:C|B)\le\frac{\pi^2}{3}\,\frac{\Jb}{g}\,\frac{(\beta/\beta_c)^{R}}{1-\beta/\beta_c}\le\frac{\pi^2}{3}\,\min(|\partial A|,|\partial C|)\,\frac{(\beta/\beta_c)^{R}}{1-\beta/\beta_c}. \label{S:highT}
\end{align}
\end{corol}

\begin{proof}[Proof of Corollary~\ref{Scor:highT}]
Let $2\le R<\infty$ and $g_{\partial A}\le g_{\partial C}$. Dropping the minimum in Eq.~\eqref{S:uint} and using $\int_0^\infty u^\ell(e^{\pi u}-1)^{-1}du=\ell!\,\zeta(\ell+1)/\pi^{\ell+1}$ with the Riemann zeta function and $\zeta(\ell+1)\le\zeta(2)=\pi^2/6$ for $\ell\ge1$, we have for $\beta<\beta_c=\pi/(Kg)$
\begin{align}
\cI_\rho(A:C|B)\le2K\beta g_{\partial A}\sum_{\ell\ge R-1}\frac{\zeta(\ell+1)}{\pi}\br{\frac{K\beta g}{\pi}}^\ell\le\frac{\pi}{3}K\beta g_{\partial A}\frac{(\beta/\beta_c)^{R-1}}{1-\beta/\beta_c}=\frac{\pi^2}{3}\frac{g_{\partial A}}{g}\frac{(\beta/\beta_c)^{R}}{1-\beta/\beta_c}, \notag
\end{align}
where $K\beta g=\pi\beta/\beta_c$. For $R=1$, Eq.~\eqref{S:area} gives $\cI_\rho(A:C|B)\le2\beta g_{\partial A}=(2\pi/K)(g_{\partial A}/g)(\beta/\beta_c)$ and $2\pi/K\le\pi/2<\pi^2/3$; for $R=\infty$ the CMI vanishes. The second inequality in Eq.~\eqref{S:highT} is Eq.~\eqref{S:bdry2}.
\end{proof}

\begin{remark}
The bound~\eqref{S:highT} decays as $(\beta/\beta_c)^R$, i.e., with the decay length $1/\log(\beta_c/\beta)$, which vanishes as $\beta\to0$. Since the minimum in Eq.~\eqref{S:uint} is dropped, it holds only above the threshold temperature, $\beta<\beta_c$, whereas Theorem~\ref{Sthm:main} holds at every temperature.
\end{remark}

\subsection{Organization}

\begin{figure}[p]
\centering
\begin{tikzpicture}[font=\small,>={Stealth[length=2.2mm]},
 hdr/.style={fill=kwblue,text=white,font=\small\bfseries,inner xsep=6pt,inner ysep=3pt,anchor=north},
 hdrgray/.style={fill=black!50,text=white,font=\small\bfseries,inner xsep=6pt,inner ysep=3pt,anchor=north},
 hdrres/.style={fill=kworange!90!black,text=white,font=\small\bfseries,inner xsep=6pt,inner ysep=3pt,anchor=north},
 body/.style={draw=kwblue,fill=white,text width=#1,align=flush center,inner xsep=6pt,inner ysep=5pt,anchor=north},
 bodyres/.style={draw=kworange!90!black,fill=kworange!8,text width=#1,align=flush center,inner xsep=4pt,inner ysep=5pt,anchor=north},
 stp/.style={draw=kwblue!80,fill=kwlight,rounded corners=3pt,text width=7.7cm,align=flush center,inner xsep=5pt,inner ysep=4pt,anchor=north},
 res/.style={draw=kworange!90!black,fill=kworange!12,rounded corners=3pt,text width=7.7cm,align=flush center,inner xsep=5pt,inner ysep=4pt,anchor=north},
 tool/.style={font=\footnotesize\itshape,text=black!75,align=flush left,text width=6.6cm,anchor=west},
 up/.style={single arrow,fill=kworange,draw=none,minimum height=6.5mm,minimum width=9mm,single arrow head extend=2.5pt,rotate=90,inner sep=0pt},
 down/.style={->,thick,kwblue},
 frame/.style={draw=kwblue,dashed,thick,rounded corners=4pt,inner sep=9pt}]
\node[hdr,minimum width=17.6cm] (h0) at (0,0) {Theorem~\ref*{Sthm:main}: exponential clustering of the CMI (Sec.~\ref*{sec:setup}\,B)};
\node[body=17.15cm] (b0) at (h0.south) {$\displaystyle\cI_{\rhob}(A:C|B)\le2K\beta\Jb\exp\br{-\frac{\pi R}{12(1+K\beta g)}}$};
\node[hdr,minimum width=17.6cm] (h1) at ($(b0.south)+(0,-0.95)$) {Proof of Theorem~\ref*{Sthm:main} (Sec.~\ref*{sec:proof}): integration over the real time};
\node[body=17.15cm,align=flush left] (b1) at (h1.south) {%
Insert (b) into (a). The times $|t|\le u_*:=R/[12(1+K\beta g)]$ contribute through the shortest paths from $C$ to $A$, and the later times through the tail of the kernel $\pi/[4\sinh^2(\pi t/2)]$; both are of the order of $K\beta\Jb\,e^{-\pi u_*}$.\\[2pt]
(c) The thermal area law~\eqref{S:area}, $\cI_{\rhob}(A:C|B)\le2\beta g_{\partial A}$, covers the short distances.};
\node[up] at ($(b0.south)!0.5!(h1.north)$) {};
\node[hdrres,minimum width=8.7cm] (ha) at ($(b1.south)+(-4.45,-0.95)$) {(a) Theorem~\ref*{Sthm:red} (proved in Part~I)};
\node[bodyres=8.42cm] (ba) at (ha.south) {$\displaystyle\cI_{\rhob}(A:C|B)\le\frac{\pi}{4}\int_{-\infty}^{\infty}\frac{\log\nu\br{e^{-it\beta H}}}{\sinh^2(\pi t/2)}\,dt$};
\node[hdrres,minimum width=8.7cm] (hb) at ($(b1.south)+(4.45,-0.95)$) {(b) Lemma~\ref*{Slem:path} (proved in Part~II)};
\node[bodyres=8.42cm] (bb) at (hb.south) {$\displaystyle\log\nu\br{e^{-it\beta H}}\le K\beta g_{\partial A}\int_0^{|t|}\min\brrr{1,\sum_{\ell\ge R-1}\frac{(K\beta gu)^\ell}{\ell!}}du$};
\path let \p1=(ba.south), \p2=(bb.south) in coordinate (abot) at (0,{min(\y1,\y2)});
\node[up] at ($(ha.north)!0.5!(ha.north|-b1.south)$) {};
\node[up] at ($(hb.north)!0.5!(hb.north|-b1.south)$) {};
\node[font=\small\bfseries,text=kwblue,anchor=north] (p1) at ($(ha.north|-abot)+(0,-0.55)$) {Part~I (Sec.~\ref*{sec:red}): proof of (a)};
\node[stp] (i1) at ($(p1.south)+(0,-0.2)$) {EHs $\tilde H_X=-\log\rho_X$ of the subsystems (Sec.~\ref{sec:EH})\\[2pt]
$\cI_\rho(A:C|B)=\tr\brr{\rho\br{\tilde H_{AB}+\tilde H_{BC}-\tilde H_B-\tilde H_{ABC}}}$};
\node[stp] (i2) at ($(i1.south)+(0,-0.95)$) {$F(z)=\tr\br{\rho_{AB}^{z}\,\rho_B^{-z}\,\rho_{BC}^{z}\,\rho^{1-z}}$\\[2pt]
$F(0)=F(1)=1,\qquad F'(0)=F'(1)=-\cI_\rho(A:C|B)$};
\node[stp] (i3) at ($(i2.south)+(0,-0.95)$) {Values of $F$ inside the strip $0\le{\rm Re}\,z\le1$ expressed by those on the two boundary lines; $|F(it)|\le1$ on the left one};
\node[stp] (i4) at ($(i3.south)+(0,-0.95)$) {If $|F(1+it)|\le e^{m(t)}$ on the right boundary line, then\\[1pt]
$\displaystyle\cI_\rho(A:C|B)\le\frac{\pi}{4}\int_{-\infty}^{\infty}\frac{m(t)}{\sinh^2(\pi t/2)}\,dt$};
\node[res] (i5) at ($(i4.south)+(0,-0.95)$) {$|F(1+it)|\le\nu\br{e^{-it\beta H}}$, i.e., $m(t)=\log\nu\br{e^{-it\beta H}}$\\[1pt] $\Longrightarrow$\ (a)};
\draw[down] ($(i1.south)+(-2.95,0)$)--($(i2.north)+(-2.95,0)$) node[tool,midway,xshift=3pt] {complex parameter $z$ (Lemma~\ref{Slem:deriv})};
\draw[down] ($(i2.south)+(-2.95,0)$)--($(i3.north)+(-2.95,0)$) node[tool,midway,xshift=3pt] {Fourier transform in $z$ (Lemmas~\ref{Slem:Poisson} and~\ref{Slem:realtime})};
\draw[down] ($(i3.south)+(-2.95,0)$)--($(i4.north)+(-2.95,0)$) node[tool,midway,xshift=3pt] {logarithm before the integration (Proposition~\ref{Sprop:logP})};
\draw[down] ($(i4.south)+(-2.95,0)$)--($(i5.north)+(-2.95,0)$) node[tool,midway,xshift=3pt] {partial traces and the Cauchy-Schwarz inequality\\ (Lemma~\ref{Slem:gen} and Proposition~\ref{Sprop:right})};
\node[frame,fit=(p1)(i1)(i5)] (f1) {};
\node[font=\small\bfseries,text=kwblue,anchor=north] (p2) at ($(hb.north|-abot)+(0,-0.55)$) {Part~II (Sec.~\ref*{sec:LR}): proof of (b)};
\node[stp] (j1) at ($(p2.south)+(0,-0.2)$) {Real-time evolution as a circuit of local gates $G_n$, kept as a single product $W^{(n)}=X^{(n)}Y^{(n)}$ (Sec.~\ref{sec:forward})};
\node[stp] (j2) at ($(j1.south)+(0,-0.95)$) {Auxiliary norm $\nu_n$ including the subsequent circuits, invariant under product unitaries (Lemma~\ref{Slem:aux})};
\node[stp] (j3) at ($(j2.south)+(0,-0.95)$) {Commutators with local operators bounded by sums of single-site weights $w_j^{(n)}$ (Lemma~\ref{Slem:multi})};
\node[res] (j4) at ($(j3.south)+(0,-0.95)$) {Transport equation~\eqref{S:weq} for the weights and the bound~\eqref{S:LR} on $\log\nu$ by the weights picked up at $A$\ \ $\Longrightarrow$\ Theorem~\ref{Sthm:LR}};
\node[res] (j5) at ($(j4.south)+(0,-0.95)$) {$\displaystyle w_j(\tau)\le\sum_{\ell\ge R-1}\frac{(Kg\tau)^\ell}{\ell!}$ at the sites next to $A$\ \ $\Longrightarrow$\ (b)};
\draw[down] ($(j1.south)+(-2.95,0)$)--($(j2.north)+(-2.95,0)$) node[tool,midway,xshift=3pt] {subsequent circuits (Definitions~\ref{Sdef:sub} and~\ref{Sdef:aux})};
\draw[down] ($(j2.south)+(-2.95,0)$)--($(j3.north)+(-2.95,0)$) node[tool,midway,xshift=3pt] {single-site weights (Definition~\ref{Sdef:weight})};
\draw[down] ($(j3.south)+(-2.95,0)$)--($(j4.north)+(-2.95,0)$) node[tool,midway,xshift=3pt] {backward recursion, forward estimate, truncation\\ (Propositions~\ref{Sprop:rec}--\ref{Sprop:trunc})};
\draw[down] ($(j4.south)+(-2.95,0)$)--($(j5.north)+(-2.95,0)$) node[tool,midway,xshift=3pt] {paths on the interaction graph (Sec.~\ref{sec:path})};
\node[frame,fit=(p2)(j1)(j5)] (f2) {};
\path let \p1=(f1.south), \p2=(f2.south) in coordinate (pbot) at (0,{min(\y1,\y2)});
\node[hdrgray,minimum width=17.6cm] (h4) at ($(pbot)+(0,-0.45)$) {Further results (Sec.~\ref*{sec:free} and Appendix~\ref*{sec:aux})};
\node[draw=black!50,fill=white,text width=17.15cm,align=flush left,inner xsep=6pt,inner ysep=4pt,anchor=north] (b4) at (h4.south) {%
$\bullet$ Relaxation of the free energy (Proposition~\ref{Sprop:free}) and comparison of the two end points of $F$ (Sec.~\ref{sec:leftright})\\
$\bullet$ Expansion in product unitaries (Lemma~\ref{Slem:weyl}), counterexample to $\nu(OX)\le\norm{O}\nu(X)$ (Appendix~\ref{sec:counter}), continuity of $\nu$ (Lemma~\ref{Slem:cont}), and harmonic and subharmonic functions on the strip (Lemma~\ref{Slem:subh})};
\end{tikzpicture}
\caption{Structure of the proof. Top: Theorem~\ref{Sthm:main} follows from the two ingredients (a) and (b) and the thermal area law (c) by an integration over the real time (Sec.~\ref{sec:proof}). Middle: the dashed frames show how (a) and (b) are proved in Part~I and Part~II; the arrows indicate the order of the derivation, the labels on the arrows name the tools and the statements used, and the orange boxes are the results of the two parts. Bottom: further results and the auxiliary results in the appendix.}
\label{fig:roadmap}
\end{figure}
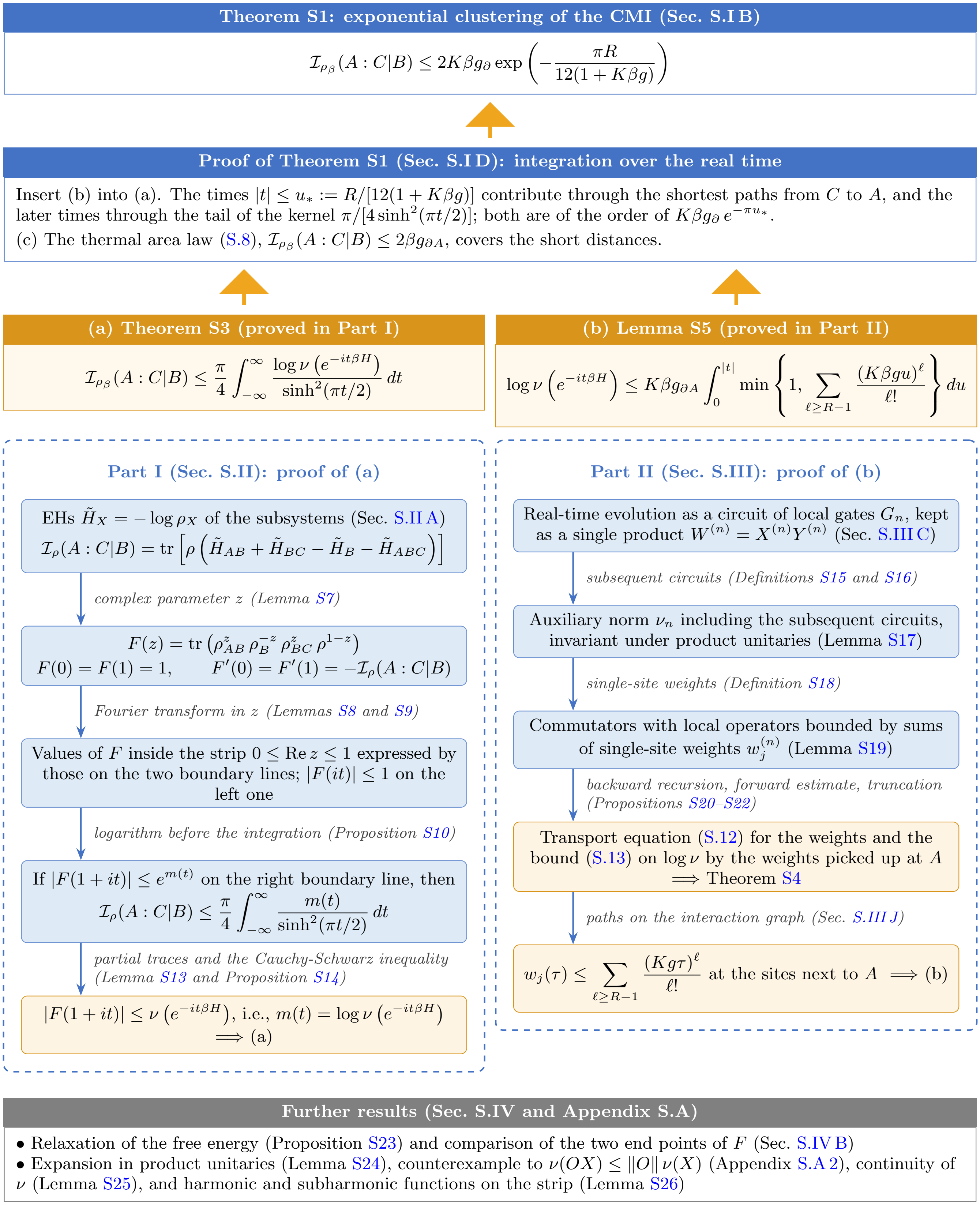

The structure of the proof is shown in Fig.~\ref{fig:roadmap}. The ingredients used in Sec.~\ref{sec:proof} are proved in the following two parts. In Part~I (Sec.~\ref{sec:red}), we reduce the estimate of the CMI to that of the factorization norm of the real-time evolution and prove Theorem~\ref{Sthm:red}. In Part~II (Sec.~\ref{sec:LR}), we reduce the estimate of this norm to a particle-transport problem, derive a linear recursion, i.e., a transport equation, for single-site weights, and prove Theorem~\ref{Sthm:LR}; counting the paths along which the weights propagate on the interaction graph, we then prove Lemma~\ref{Slem:path}. Section~\ref{sec:free} discusses the relation to the free-energy variational principle, including Proposition~\ref{Sprop:free} on the relaxation of the free energy, and compares the two end points of the analytic function. Appendix~\ref{sec:aux} collects the auxiliary results: the expansion in product unitaries, a counterexample, the continuity of the factorization norm, and harmonic and subharmonic functions on the strip, including the proof of Proposition~\ref{Sprop:logP}.

We use the following symbols for the times: $t$ is the imaginary part of the complex variable $z=x+it$; $T=\beta|t|$ is the length of the physical real time, $s$ a time in between, and $\tau=T-s$ the time measured backward from the end.

\section{Part I: Reduction of the CMI to the strong HHKL decomposition} \label{sec:red}

In this part we prove Theorem~\ref{Sthm:red}, which we recall: for $R\ge2$,
\begin{align}
\cI_{\rhob}(A:C|B)\le\frac{\pi}{4}\int_{-\infty}^\infty\frac{\log\nu\br{e^{-it\beta H}}}{\sinh^2(\pi t/2)}\,dt, \tag{\ref*{S:red}}
\end{align}
where $\nu(W)$ is the factorization norm~\eqref{S:nu}, i.e., the infimum of $\sum_a\norm{X_a}\norm{Y_a}$ over the decompositions $W=\sum_aX_aY_a$ with $X_a$ on $AB$ and $Y_a$ on $BC$. Throughout this part, $\rho=\rhob$ and $H=H_{AB}+H_{BC}$ as in Eq.~\eqref{S:split}, and we do not investigate the locality of the EHs of the subsystems. The order of the factors in $\nu$ (operators on $AB$ on the left and on $BC$ on the right) is chosen to match the order in which the gates are applied in Part~II. The argument proceeds as follows. We express the CMI by the EHs (Sec.~\ref{sec:EH}) and write it as the derivative, at the end points, of an analytic function $F(z)$ obtained by generalizing this expression by a complex parameter $z$ (Sec.~\ref{sec:z}). By the Fourier transform in $z$, we express the values of $F$ inside the strip by those on the boundary (Sec.~\ref{sec:Fourier}), and we show that the same formula holds for $\log|F|$ as an upper bound, so that the logarithm can be taken before the integration (Sec.~\ref{sec:log}). Finally, we bound the values on the right boundary by the factorization norm of the real-time evolution (Secs.~\ref{sec:rightedge} and~\ref{sec:SHD}).

\subsection{Entanglement-Hamiltonian representation of the CMI} \label{sec:EH}

For $X\subseteq\Lam$, the EH is
\begin{align}
\tilde H_X:=-\log\rho_X, \label{S:EH}
\end{align}
which is well defined since all the reduced density matrices of a Gibbs state of a finite system at finite temperature are positive definite. For the whole system, $\tilde H_{ABC}=\beta H+\log Z_\beta$. By $S(\rho_X)=\tr_X(\rho_X\tilde H_X)=\tr(\rho\tilde H_X)$, the CMI reads
\begin{align}
\cI_\rho(A:C|B)=\tr\brr{\rho\br{\tilde H_{AB}+\tilde H_{BC}-\tilde H_B-\tilde H_{ABC}}}. \label{S:CMI_EH}
\end{align}
The EH of the whole system is given by the physical Hamiltonian, but that of a subsystem, e.g., $\tilde H_{AB}$, differs from the restriction of $\beta H$ to $AB$ in general. In Ref.~\cite{Sref:Kuwahara2025}, Eq.~\eqref{S:CMI_EH} was estimated by treating the expansion of the EHs of the subsystems directly. Here we do not investigate their locality. Instead, we rewrite the sum in Eq.~\eqref{S:CMI_EH} as the first derivative of a product of exponentials and absorb the EHs of the subsystems into a trace.

\subsection{Generalization by a complex parameter} \label{sec:z}

\begin{lemma}[Derivative representation of the CMI] \label{Slem:deriv}
For $z\in\mathbb{C}$, let
\begin{align}
F(z):=\tr\br{e^{-z\tilde H_{AB}}e^{z\tilde H_B}e^{-z\tilde H_{BC}}e^{-(1-z)\tilde H_{ABC}}}=\tr\br{\rho_{AB}^{z}\,\rho_B^{-z}\,\rho_{BC}^{z}\,\rho^{1-z}}. \label{S:F}
\end{align}
Then
\begin{align}
F(0)=F(1)=1,\qquad F'(0)=F'(1)=-\cI_\rho(A:C|B). \label{S:endpoint}
\end{align}
\end{lemma}

\begin{remark}
$F(0)=F(1)=1$ and $F'(0)=-\cI_\rho(A:C|B)$ hold for any positive definite state $\rho$. The Gibbs form and the splitting~\eqref{S:split} are used only for $F'(1)=-\cI_\rho(A:C|B)$.
\end{remark}

\begin{proof}
\emph{From the sum of EHs to a product of exponentials.} Equation~\eqref{S:CMI_EH} is the derivative of a single exponential,
\begin{align}
\cI_\rho(A:C|B)=-\frac{d}{dz}\tr\brr{\rho\,e^{-z(\tilde H_{AB}-\tilde H_B+\tilde H_{BC}-\tilde H_{ABC})}}\bigg|_{z=0}. \label{S:onederiv}
\end{align}
Since the noncommutativity of the factors does not contribute to the first derivative at $z=0$, we may take each term as a separate exponential and combine the factor of the whole system with $\rho=e^{-\tilde H_{ABC}}$; this gives $F(z)$ in Eq.~\eqref{S:F}. We keep the order of the factors in Eq.~\eqref{S:F} throughout. At $z=0$ only the last factor remains, and $F(0)=\tr(\rho)=1$. Differentiating the four factors of Eq.~\eqref{S:F} in order, we have $-F'(0)=\tr[\rho(\tilde H_{AB}-\tilde H_B+\tilde H_{BC}-\tilde H_{ABC})]=\cI_\rho(A:C|B)$ by Eq.~\eqref{S:CMI_EH}.

\emph{Normalization at the right end point.} At $z=1$ the last factor is the identity, and
\begin{align}
F(1)=\tr(\Omega),\qquad \Omega:=\rho_{AB}\,\rho_B^{-1}\rho_{BC}. \label{S:Omega}
\end{align}
The operator $\Omega$ is neither self-adjoint nor positive in general. However, $\rho_{AB}\rho_B^{-1}$ acts trivially on $C$ and $\rho_B^{-1}\rho_{BC}$ on $A$, so that
\begin{align}
\tr_C(\Omega)=\rho_{AB}\rho_B^{-1}\tr_C(\rho_{BC})=\rho_{AB},\qquad \tr_A(\Omega)=\tr_A(\rho_{AB})\rho_B^{-1}\rho_{BC}=\rho_{BC}. \label{S:margOmega}
\end{align}
Hence $F(1)=\tr(\Omega)=1$.

\emph{Derivative at the right end point.} We differentiate the four factors of Eq.~\eqref{S:F} and set $z=1$. In the terms from the first and the third factors, $\tilde H_{AB}$ commutes with $\rho_{AB}$ and $\tilde H_{BC}$ with $\rho_{BC}$, and Eq.~\eqref{S:margOmega} applies. In the term from the second factor, $\tilde H_B$ overlaps with the operators on both sides, but keeping the order of the factors and taking the partial traces over $A$ and $C$ first, we find
\begin{align}
\tr\br{\rho_{AB}\rho_B^{-1}\tilde H_B\rho_{BC}}=\tr_B\br{\rho_B\rho_B^{-1}\tilde H_B\rho_B}=\tr_B(\rho_B\tilde H_B). \notag
\end{align}
We thus obtain
\begin{align}
-F'(1)=\tr(\rho_{AB}\tilde H_{AB})-\tr(\rho_B\tilde H_B)+\tr(\rho_{BC}\tilde H_{BC})-\tr(\Omega\tilde H_{ABC}), \label{S:Fp1}
\end{align}
where the first three terms are $S(\rho_{AB})$, $-S(\rho_B)$, and $S(\rho_{BC})$. For the last term we use the Gibbs form and the splitting~\eqref{S:split}: $\tilde H_{ABC}=\beta H_{AB}+\beta H_{BC}+\log Z_\beta$, where $H_{AB}$ is supported on $AB$ and $H_{BC}$ on $BC$. By Eq.~\eqref{S:margOmega} and $\tr(\Omega)=1$,
\begin{align}
\tr(\Omega H)=\tr(\rho_{AB}H_{AB})+\tr(\rho_{BC}H_{BC})=\tr(\rho H),\qquad \tr(\Omega\tilde H_{ABC})=\beta\tr(\rho H)+\log Z_\beta=S(\rho). \label{S:OmegaH}
\end{align}
Inserting Eq.~\eqref{S:OmegaH} into Eq.~\eqref{S:Fp1} gives $-F'(1)=\cI_\rho(A:C|B)$.
\end{proof}

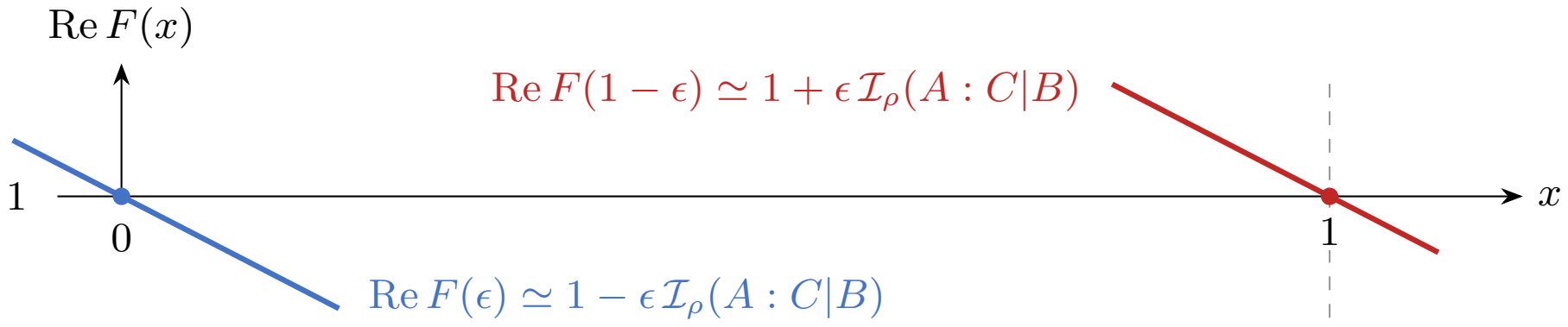
\begin{figure}[htbp]
\centering
\begin{tikzpicture}[x=9.25cm,y=1cm,>=Stealth,font=\small]
 \draw[->] (-.053,0)--(1.16,0) node[right] {$x$};
 \draw[->] (0,0)--(0,1.02) node[above] {${\rm Re}\,F(x)$};
 \draw[black!40,dashed] (1,-.93)--(1,.9);
 \draw[very thick,kwblue] (-.09,.43)--(.18,-.86);
 \draw[very thick,kwred] (.82,.86)--(1.09,-.43);
 \fill[kwblue] (0,0) circle (1.9pt);\fill[kwred] (1,0) circle (1.9pt);
 \node[fill=white,inner sep=1pt] at (-.087,0) {$1$};
 \node[below] at (0,-.10) {$0$};\node[below,fill=white,inner sep=1pt] at (1,-.13) {$1$};
 \node[kwblue,anchor=west] at (.192,-.78) {${\rm Re}\,F(\epsilon)\simeq1-\epsilon\,\cI_\rho(A:C|B)$};
 \node[kwred,anchor=east] at (.807,.81) {${\rm Re}\,F(1-\epsilon)\simeq1+\epsilon\,\cI_\rho(A:C|B)$};
\end{tikzpicture}
\caption{Schematic of the tangents of ${\rm Re}\,F(x)$ at the two end points $x=0$ and $x=1$ given by Lemma~\ref{Slem:deriv}. The horizontal axis is drawn at the height ${\rm Re}\,F=1$, and both tangents have the slope $-\cI_\rho(A:C|B)$. The behavior of $F$ inside the strip is not drawn.}
\label{fig:tangent}
\end{figure}

By Lemma~\ref{Slem:deriv}, for $\epsilon>0$,
\begin{align}
F(\epsilon)=1-\epsilon\,\cI_\rho(A:C|B)+\orderof{\epsilon^2},\qquad F(1-\epsilon)=1+\epsilon\,\cI_\rho(A:C|B)+\orderof{\epsilon^2}, \label{S:Feps}
\end{align}
i.e., ${\rm Re}\,F(x)$ for real $x$ has the same slope $-\cI_\rho(A:C|B)$ at the two end points (Fig.~\ref{fig:tangent}).

\emph{Why the right end point.} We use the neighborhood of the right end point $z=1$. There, an upper bound on $|F(1-\epsilon)|$ gives an upper bound on the CMI; in particular,
\begin{align}
\cI_\rho(A:C|B)=\lim_{\epsilon\to+0}\frac{\log|F(1-\epsilon)|}{\epsilon}. \label{S:limit}
\end{align}
The values of $F$ on the right boundary $z=1+it$ can be estimated by the decomposition of the real-time evolution generated by the physical Hamiltonian (Secs.~\ref{sec:rightedge} and~\ref{sec:SHD}), and the values inside the strip are bounded from above by the boundary values through the Fourier formula for the logarithm (Sec.~\ref{sec:log}). If one starts from the left end point $z=0$ instead, an upper bound on the CMI requires a lower bound on $|F(\epsilon)|$. However, what the subharmonicity directly gives is an upper bound on $\log|F(\epsilon)|$, i.e., a lower bound on the CMI, and the values on the left boundary have to be estimated separately. In this sense, the estimate is harder from the left end point (Sec.~\ref{sec:leftright}). The derivative at the right end point can be used because $F'(1)=F'(0)$ holds by the Gibbs form and the splitting~\eqref{S:split}.

\begin{remark}
The derivative at the right end point, $-F'(1)$, equals $\beta$ times the difference between the free energy and its relaxation. Let $F_\beta(\rho)=\tr(H\rho)-\beta^{-1}S(\rho)$, and let $\tilde F_\beta(\rho_{AB},\rho_{BC})$ be obtained by replacing the entropy of the whole system by the right-hand side $S(\rho_{AB})+S(\rho_{BC})-S(\rho_B)$ of the strong subadditivity~\cite{Sref:LiebRuskai1973}. Then $-F'(1)=\beta[F_\beta(\rho)-\tilde F_\beta(\rho_{AB},\rho_{BC})]$ (Sec.~\ref{sec:free}). This relaxation is the Markov entropy decomposition~\cite{Sref:PoulinHastings2011} applied to three regions. Hence, our estimate can also be regarded as an estimate of the error of the free energy caused by this relaxation.
\end{remark}

\subsection{Fourier transform in \texorpdfstring{$z$}{z}} \label{sec:Fourier}

We decompose $F$ spectrally and apply the Fourier transform in $z$ to each component, so as to express the values of $F$ inside the strip $0\le{\rm Re}\,z\le1$ by integrals of its values on the two boundaries. With the spectral decompositions $\tilde H_X=\sum_aE^X_a\Pi^X_a$, where $\Pi^X_a$ is the projection onto the eigenspace of the eigenvalue $E^X_a$, Eq.~\eqref{S:F} becomes
\begin{align}
F(z)&=\sum_{a,b,c,l}C_{abcl}\,e^{z\omega_{abcl}},\qquad \omega_{abcl}:=-E^{AB}_a+E^B_b-E^{BC}_c+E^{ABC}_l, \notag\\
C_{abcl}&:=e^{-E^{ABC}_l}\tr\br{\Pi^{AB}_a\Pi^B_b\Pi^{BC}_c\Pi^{ABC}_l}. \label{S:spec}
\end{align}
The coefficients $C_{abcl}$ are complex in general. The frequencies $\omega_{abcl}$ are real and finite in number, and hence $F$ is entire and bounded on the strip.

\begin{lemma}[Poisson representation on the strip] \label{Slem:Poisson}
For $0<x<1$, let
\begin{align}
P_x(t):=\frac{\sin(\pi x)}{2[\cosh(\pi t)+\cos(\pi x)]}. \label{S:Px}
\end{align}
Then, for every real $\omega$,
\begin{align}
\frac{\sinh(x\omega)}{\sinh\omega}=\int_{-\infty}^\infty P_x(t)\,e^{it\omega}dt, \label{S:Fourier}
\end{align}
where the left-hand side is understood by continuity at $\omega=0$; in particular $\int P_x(t)dt=x$. Moreover, for $0<\epsilon<1$,
\begin{align}
F(1-\epsilon)=\int_{-\infty}^\infty P_\epsilon(t)F(it)\,dt+\int_{-\infty}^\infty P_{1-\epsilon}(t)F(1+it)\,dt. \label{S:PoissonF}
\end{align}
\end{lemma}

\begin{proof}
Equation~\eqref{S:Fourier} is the Fourier transform of $P_x$ and can be verified by direct integration; a derivation by harmonic functions on the strip is given in Sec.~\ref{sec:poissonkernel}. To show Eq.~\eqref{S:PoissonF}, we note that, for real $\omega$ and $0<\epsilon<1$,
\begin{align}
e^{(1-\epsilon)\omega}=\frac{\sinh(\epsilon\omega)}{\sinh\omega}+e^{\omega}\frac{\sinh((1-\epsilon)\omega)}{\sinh\omega}, \label{S:splitexp}
\end{align}
which is verified by writing the hyperbolic functions in exponentials. Applying Eq.~\eqref{S:Fourier} with $x=\epsilon$ and $x=1-\epsilon$ to the two terms gives $e^{(1-\epsilon)\omega}=\int P_\epsilon(t)e^{it\omega}dt+\int P_{1-\epsilon}(t)e^{(1+it)\omega}dt$. Setting $\omega=\omega_{abcl}$, multiplying by $C_{abcl}$, and summing as in Eq.~\eqref{S:spec}, we obtain Eq.~\eqref{S:PoissonF}.
\end{proof}

By Eq.~\eqref{S:PoissonF}, the value $F(1-\epsilon)$ inside the strip is expressed by the integrals of the real-time quantities on the two boundaries.

\begin{lemma}[Real-time integral representation of the CMI] \label{Slem:realtime}
\begin{align}
\cI_\rho(A:C|B)=\frac{\pi}{4}\int_{-\infty}^\infty\frac{{\rm Re}\,F(it)-1}{\cosh^2(\pi t/2)}\,dt+\frac{\pi}{4}\int_{-\infty}^\infty\frac{{\rm Re}\,F(1+it)-1}{\sinh^2(\pi t/2)}\,dt. \label{S:realtime}
\end{align}
Moreover, $|F(it)|\le1$ for all $t\in\mathbb{R}$, and hence
\begin{align}
\cI_\rho(A:C|B)\le\frac{\pi}{4}\int_{-\infty}^\infty\frac{|F(1+it)|-1}{\sinh^2(\pi t/2)}\,dt. \label{S:realtime2}
\end{align}
\end{lemma}

\begin{proof}
By the normalization~\eqref{S:endpoint} and $\int P_\epsilon(t)dt+\int P_{1-\epsilon}(t)dt=1$, Eq.~\eqref{S:PoissonF} gives
\begin{align}
\frac{F(1-\epsilon)-1}{\epsilon}=\int_{-\infty}^\infty\frac{P_\epsilon(t)}{\epsilon}[F(it)-1]\,dt+\int_{-\infty}^\infty\frac{P_{1-\epsilon}(t)}{\epsilon}[F(1+it)-1]\,dt. \label{S:diffquot}
\end{align}
We take the real part and let $\epsilon\to+0$. By $\cosh y+1=2\cosh^2(y/2)$ and $\cosh y-1=2\sinh^2(y/2)$,
\begin{align}
\lim_{\epsilon\to+0}\frac{P_\epsilon(t)}{\epsilon}=\frac{\pi}{4\cosh^2(\pi t/2)},\qquad \lim_{\epsilon\to+0}\frac{P_{1-\epsilon}(t)}{\epsilon}=\frac{\pi}{4\sinh^2(\pi t/2)}\quad(t\neq0), \label{S:kernels}
\end{align}
and the left-hand side of Eq.~\eqref{S:diffquot} converges to $\cI_\rho(A:C|B)$ by Lemma~\ref{Slem:deriv}. The exchange of the limit and the integral is justified as follows. The kernel of the second term has the singularity $t^{-2}$ at the origin, but since $F'(1)$ is real, $F(1+it)=1+itF'(1)+\orderof{t^2}$ and ${\rm Re}\,F(1+it)-1=\orderof{t^2}$. Moreover, for $0<\epsilon\le1/2$, we have $0\le P_\epsilon(t)/\epsilon\le\pi/[2\cosh(\pi t)]$ and $0\le P_{1-\epsilon}(t)/\epsilon\le\pi/[4\sinh^2(\pi t/2)]$. The integrands are thus bounded near the origin uniformly in $\epsilon$; since $F$ is bounded on the strip and the kernels decay exponentially, the dominated convergence theorem applies, which proves Eq.~\eqref{S:realtime}.

On the left boundary, $F(it)=\tr(e^{-it\tilde H_{AB}}e^{it\tilde H_B}e^{-it\tilde H_{BC}}e^{it\tilde H_{ABC}}\rho)$ is the expectation value of a product of unitaries in the state $\rho$, and hence $|F(it)|\le1$. The first term of Eq.~\eqref{S:realtime} is therefore nonpositive, and bounding the real part by the absolute value in the second term gives Eq.~\eqref{S:realtime2}.
\end{proof}

Lemma~\ref{Slem:realtime} reduces the upper bound on the CMI to an estimate of $|F(1+it)|$ on the right boundary.

\subsection{Fourier formula for the logarithm} \label{sec:log}

Suppose that $|F(1+it)|\le e^{g_{\partial A}f(t)}$ is obtained with some function $f(t)$. Inserted into Eq.~\eqref{S:realtime2}, it leaves $e^{g_{\partial A}f(t)}-1$ in the numerator, i.e., an upper bound that is exponential in the boundary energy. If, instead, an estimate of the form $\log|F(1+it)|\le g_{\partial A}f(t)$ can be used, the bound is proportional to $g_{\partial A}$. We therefore want to take the logarithm before integrating over the real time. Since $F(1-\epsilon)=1+\epsilon\,\cI_\rho(A:C|B)+\orderof{\epsilon^2}$ by Eq.~\eqref{S:Feps}, we have $\log|F(1-\epsilon)|=\epsilon\,\cI_\rho(A:C|B)+\orderof{\epsilon^2}$, i.e., Eq.~\eqref{S:limit}, and the CMI can be extracted from $\log|F|$ as well as from $F$. The question is whether the Fourier formula~\eqref{S:PoissonF} applies to $\log|F|$. In short, it does, as an upper bound.

\emph{Without zeros: the same Fourier formula.} The formula~\eqref{S:PoissonF} holds because $F$ is a finite sum of exponentials $e^{z\omega}$, each of which is a harmonic function of $(x,t)$, $\Delta e^{(x+it)\omega}=0$ with $\Delta:=\partial_x^2+\partial_t^2$. The Fourier transform in $t$ turns the Laplace equation into $(\partial_x^2-\omega^2)\hat g(x,\omega)=0$, whose solution with given values at $x=0$ and $x=1$ is reproduced by the kernels of Lemma~\ref{Slem:Poisson}; equivalently, these kernels give the harmonic extension from the two boundaries (Appendix~\ref{sec:poissonkernel}). Suppose that $F$ had no zeros in the strip. Then $\log F$ would be holomorphic, and $u(x,t):=\log|F(x+it)|={\rm Re}\,\log F(x+it)$ would be harmonic, $\Delta u=0$. For bounded $u$, the same Fourier formula would hold for $\log|F|$:
\begin{align}
\log|F(1-\epsilon)|=\int_{-\infty}^\infty P_\epsilon(t)\log|F(it)|\,dt+\int_{-\infty}^\infty P_{1-\epsilon}(t)\log|F(1+it)|\,dt. \label{S:logPoissonEq}
\end{align}

\emph{With zeros: an inequality in the right direction.} In general, $F$ may vanish inside the strip, where $\log|F|$ is not harmonic. Near a zero $z_j$ of multiplicity $n_j$, $\log|F(z)|=n_j\log|z-z_j|+(\text{harmonic})$, and since $(2\pi)^{-1}\log|z|$ is the fundamental solution of the Laplace equation in two dimensions,
\begin{align}
\Delta\log|F(z)|=2\pi\sum_jn_j\,\delta^{(2)}(z-z_j)\ge0 \label{S:zeros}
\end{align}
in the sense of distributions. The zeros thus break the Laplace equation, but with a definite sign: $\log|F|$ is subharmonic. A subharmonic function lies below the harmonic function with the same boundary values, and the equality~\eqref{S:logPoissonEq} turns into the inequality
\begin{align}
\log|F(1-\epsilon)|\le\int_{-\infty}^\infty P_\epsilon(t)\log|F(it)|\,dt+\int_{-\infty}^\infty P_{1-\epsilon}(t)\log|F(1+it)|\,dt, \label{S:logPoisson}
\end{align}
which is exactly the direction needed for an upper bound on the CMI. Since $|F(it)|\le1$ (Lemma~\ref{Slem:realtime}), the first term is nonpositive and can be dropped. Dividing the rest by $\epsilon$ and letting $\epsilon\to+0$ as in Eq.~\eqref{S:kernels}, we obtain the following estimate, in which $\log|F|$ takes over the role of ${\rm Re}\,F-1$ in Eq.~\eqref{S:realtime}.

\begin{prop}[Logarithmic Poisson estimate] \label{Sprop:logP}
Let $m(t)$ be a nonnegative, bounded, and continuous function with $m(t)=\orderof{t^2}$ near the origin. If $|F(1+it)|\le e^{m(t)}$ for all $t\in\mathbb{R}$, then
\begin{align}
\cI_\rho(A:C|B)\le\frac{\pi}{4}\int_{-\infty}^\infty\frac{m(t)}{\sinh^2(\pi t/2)}\,dt. \label{S:logP}
\end{align}
\end{prop}

The proof is given in Appendix~\ref{sec:poissonkernel}. To avoid the singularities at the zeros, it uses the regularization $u_\delta=\frac12\log[(|F|^2+\delta)/(1+\delta)]$, which is smooth and still subharmonic, $\Delta u_\delta=2\delta|F'|^2/(|F|^2+\delta)^2\ge0$, so that the maximum principle applies without locating the zeros; the limit $\delta\to+0$ is taken at the end.

\begin{remark}
In short, replacing $F$ by $\log|F|$ turns the Laplace equation $\Delta F=0$, which gives the Fourier formula~\eqref{S:PoissonF} as an equality, into the inequality $\Delta\log|F|\ge0$, which gives the same formula as an upper bound. The zeros of $F$ destroy the equality but not the upper bound, which is all that is needed for the CMI. Inequality~\eqref{S:logPoisson} has the same content as Hirschman's inequality~\cite{Sref:Hirschman1952}, a refinement of Hadamard's three-line theorem. In quantum information theory, Hirschman's inequality has been used to derive multivariate trace inequalities~\cite{Sref:SBT2017} and lower bounds on the CMI by recovery maps~\cite{Sref:Junge2018}.
\end{remark}

In the following, we construct a function $m(t)$ that satisfies the assumption of Proposition~\ref{Sprop:logP}.

\subsection{Right-boundary values and the decomposition of the real-time evolution} \label{sec:rightedge}

At $z=1+it$, since $e^{it\tilde H_{ABC}}=\rho^{-it}=Z_\beta^{it}e^{it\beta H}$ and $Z_\beta^{it}$ is a phase,
\begin{align}
|F(1+it)|=\left|\tr\br{\rho_{AB}^{1+it}\,\rho_B^{-1-it}\,\rho_{BC}^{1+it}\,e^{it\beta H}}\right|. \label{S:F1it}
\end{align}
We ask in which order $e^{it\beta H}$ should be decomposed into operators on $AB$ and on $BC$. As a guide, we recall the ordinary HHKL decomposition~\cite{Sref:HHKL2021}. With the sum $H_B:=\sum_{Z\subseteq B}h_Z$ of the terms inside $B$ and with $H_{AB}$ and $H_{BC}$ in Eq.~\eqref{S:split}, it states that outside the light cone
\begin{align}
e^{it\beta H}\simeq\underbrace{e^{it\beta H_{BC}}e^{-it\beta H_B}}_{\text{unitary on $BC$}}\ \underbrace{e^{it\beta(H_{AB}+H_B)}}_{\text{unitary on $AB$}}, \label{S:HHKLform}
\end{align}
which is the adjoint form of Eq.~(11) of the main text. Here $H_{AB}+H_B$ is the sum of the terms supported on $AB$, and the terms inside $B$, which appear both in $H_{AB}+H_B$ and in $H_{BC}$, are compensated by $e^{-it\beta H_B}$. We do not estimate the error of the approximation~\eqref{S:HHKLform}, i.e., the tail, in the operator norm. Instead, we decompose the whole time evolution, including the tail, into a sum of ordered products (Secs.~\ref{sec:SHD} and~\ref{sec:HHKL}). We first consider the ideal case in which
\begin{align}
e^{it\beta H}=U_{BC}U_{AB} \label{S:ideal}
\end{align}
holds exactly with unitaries $U_{AB}$ on $AB$ and $U_{BC}$ on $BC$.

\emph{Reduction to operators on $B$ by partial traces.} Inserting Eq.~\eqref{S:ideal} into Eq.~\eqref{S:F1it} and moving $U_{AB}$ to the left by the cyclicity of the trace, the first two factors are supported on $AB$, the middle one on $B$, and the last two on $BC$. The partial traces over $A$ and $C$ can therefore be taken independently:
\begin{align}
|F(1+it)|=\left|\tr_B\brr{\tr_A\br{U_{AB}\rho_{AB}^{1+it}}\,\rho_B^{-1-it}\,\tr_C\br{\rho_{BC}^{1+it}U_{BC}}}\right|. \notag
\end{align}
The two outer factors need not commute on $B$. Splitting $\rho_B^{-1-it}=\rho_B^{-1/2}\rho_B^{-it}\rho_B^{-1/2}$ and defining
\begin{align}
X_B:=\tr_A\br{U_{AB}\rho_{AB}^{1+it}}\rho_B^{-1/2},\qquad Y_B:=\rho_B^{-1/2}\,\tr_C\br{\rho_{BC}^{1+it}U_{BC}}, \label{S:XBYB}
\end{align}
we obtain, since $\rho_B^{-it}$ is unitary,
\begin{align}
|F(1+it)|=\left|\tr_B\br{X_B\,\rho_B^{-it}\,Y_B}\right|\le\norm{X_B}_2\norm{Y_B}_2 \label{S:CS}
\end{align}
by the Cauchy-Schwarz inequality. The following lemma shows that the large factor $\rho_B^{-1/2}$ is cancelled by the consistency of the reduced density matrices.

\begin{lemma}[Direct estimate of the Hilbert-Schmidt norms] \label{Slem:HS}
The operators $X_B$ and $Y_B$ in Eq.~\eqref{S:XBYB} satisfy $\norm{X_B}_2\le1$ and $\norm{Y_B}_2\le1$.
\end{lemma}

\begin{proof}
Inserting Eq.~\eqref{S:XBYB} into the right factor of $\tr_B(X_B^\dagger X_B)$ and restoring the trace over $AB$, we have $\norm{X_B}_2^2=\tr_{AB}(X_B^\dagger U_{AB}\rho_{AB}^{1+it}\rho_B^{-1/2})$. Splitting $\rho_{AB}^{1+it}=\rho_{AB}^{1/2+it}\rho_{AB}^{1/2}$ and moving the last two factors to the left,
\begin{align}
\norm{X_B}_2^2=\tr_{AB}\brr{\br{\rho_{AB}^{1/2}\rho_B^{-1/2}X_B^\dagger}\br{U_{AB}\rho_{AB}^{1/2+it}}}\le\norm{X_B\rho_B^{-1/2}\rho_{AB}^{1/2}}_2\norm{U_{AB}\rho_{AB}^{1/2+it}}_2 \label{S:XB1}
\end{align}
by the Cauchy-Schwarz inequality. For the first factor, we expand the square and take the partial trace over $A$ first:
\begin{align}
\norm{X_B\rho_B^{-1/2}\rho_{AB}^{1/2}}_2^2=\tr_{AB}\br{X_B^\dagger X_B\,\rho_B^{-1/2}\rho_{AB}\rho_B^{-1/2}}=\tr_B\brr{X_B^\dagger X_B\,\rho_B^{-1/2}\tr_A(\rho_{AB})\rho_B^{-1/2}}=\norm{X_B}_2^2, \label{S:XB2}
\end{align}
where the consistency $\tr_A(\rho_{AB})=\rho_B$ makes the product of the three operators on $B$ the identity. For the second factor, $U_{AB}^\dagger U_{AB}=1$ and $\tr(\rho_{AB})=1$ give $\nnorm{U_{AB}\rho_{AB}^{1/2+it}}_2^2=\tr(\rho_{AB})=1$. Hence $\norm{X_B}_2^2\le\norm{X_B}_2$, i.e., $\norm{X_B}_2\le1$. This estimate does not depend on the smallest eigenvalue of $\rho_B$. For $Y_B$, the adjoint $Y_B^\dagger=\tr_C(U_{BC}^\dagger\rho_{BC}^{1-it})\rho_B^{-1/2}$ is obtained from $X_B$ by replacing $A$ with $C$, $U_{AB}$ with $U_{BC}^\dagger$, and $t$ with $-t$, and the same computation with $\tr_C(\rho_{BC})=\rho_B$ gives $\norm{Y_B}_2=\nnorm{Y_B^\dagger}_2\le1$.
\end{proof}

Applying Lemma~\ref{Slem:HS} to Eq.~\eqref{S:CS}, we obtain the following for the ideal case.

\begin{corol} \label{Scor:ideal}
If $e^{it\beta H}=U_{BC}U_{AB}$ with unitaries $U_{AB}$ on $AB$ and $U_{BC}$ on $BC$, then $|F(1+it)|\le1$.
\end{corol}

No assumption on the locality or on the operator norm of the EHs of the subsystems has been made.

\subsection{Reduction to the strong HHKL decomposition} \label{sec:SHD}

Corollary~\ref{Scor:ideal} concerns the ideal case in which the time evolution is exactly a product of two unitaries. We now decompose a general time evolution into a sum of ordered products and bound $|F(1+it)|$ by its factorization norm.

\begin{lemma}[From unitaries to general operators] \label{Slem:gen}
For arbitrary operators $O_{AB}$ on $AB$ and $O_{BC}$ on $BC$,
\begin{align}
\left|\tr\br{\rho_{AB}^{1+it}\,\rho_B^{-1-it}\,\rho_{BC}^{1+it}\,O_{BC}O_{AB}}\right|\le\norm{O_{BC}}\norm{O_{AB}}. \label{S:gen}
\end{align}
\end{lemma}

\begin{proof}
We replace $U_{AB}$ by $O_{AB}$ and $U_{BC}$ by $O_{BC}$ in the computation above. Equation~\eqref{S:XB2} is unchanged, and only the second factor in Eq.~\eqref{S:XB1} is replaced by $\nnorm{O_{AB}\rho_{AB}^{1/2+it}}_2^2=\tr(O_{AB}^\dagger O_{AB}\rho_{AB})\le\norm{O_{AB}}^2$. Hence $\norm{X_B}_2\le\norm{O_{AB}}$, likewise $\norm{Y_B}_2\le\norm{O_{BC}}$, and Eq.~\eqref{S:CS} gives Eq.~\eqref{S:gen}.
\end{proof}

Suppose now that the time evolution is decomposed as $e^{it\beta H}=\sum_aO_{a,BC}O_{a,AB}$. Lemma~\ref{Slem:gen} and the triangle inequality give $|F(1+it)|\le\sum_a\norm{O_{a,BC}}\norm{O_{a,AB}}$. In Part~II we multiply gates to $e^{-it\beta H}$ from the left, and we therefore use the adjoint form $e^{-it\beta H}=\sum_aO_{a,AB}^\dagger O_{a,BC}^\dagger$. The two forms are in one-to-one correspondence with the same products of the norms, and the order of the factors in Definition~\ref{Sdef:nu} is the one of the adjoint form; i.e., the adjoint form is a strong HHKL decomposition of $e^{-it\beta H}$.

\begin{prop} \label{Sprop:right}
For every $t\in\mathbb{R}$,
\begin{align}
|F(1+it)|\le\nu\br{e^{-it\beta H}},\qquad \nu\br{e^{-it\beta H}}\ge1. \label{S:right}
\end{align}
\end{prop}

\begin{proof}
The first inequality follows from the preceding paragraph by taking the infimum over the strong HHKL decompositions; no exchange of the two factors in a product has been used. For any decomposition $W=\sum_aX_aY_a$, the triangle inequality gives $\norm{W}\le\sum_a\norm{X_a}\norm{Y_a}$, and hence $\nu(W)\ge\norm{W}$, which equals $1$ for a unitary.
\end{proof}

\begin{proof}[Proof of Theorem~\ref{Sthm:red}]
We choose $m(t):=\log\nu(e^{-it\beta H})$ in Proposition~\ref{Sprop:logP}. By Proposition~\ref{Sprop:right}, $m(t)\ge0$ and $|F(1+it)|\le e^{m(t)}$. Near the origin, $H=H_{AB}+H_{BC}$ gives $e^{-it\beta H}=e^{-it\beta H_{AB}}e^{-it\beta H_{BC}}+\orderof{t^2}$ in the operator norm. The product on the right-hand side has the order of Definition~\ref{Sdef:nu} and the norm $1$. On a finite system, $\nu$ is a norm equivalent to the operator norm (Lemma~\ref{Slem:cont}), so that the remainder is $\orderof{t^2}$ also in $\nu$, and
\begin{align}
1\le\nu\br{e^{-it\beta H}}\le1+\orderof{t^2},\qquad 0\le m(t)=\orderof{t^2}. \notag
\end{align}
This quadratic vanishing cancels the singularity of the kernel in Eq.~\eqref{S:red} at the origin. Moreover, $m(t)$ is bounded and continuous on a fixed finite system by Lemma~\ref{Slem:cont}. All the conditions of Proposition~\ref{Sprop:logP} are satisfied, and Eq.~\eqref{S:logP} is Eq.~\eqref{S:red}.
\end{proof}

\begin{remark}
The equivalence of $\nu$ and the operator norm involves a constant that grows with the system size; it is used only for the convergence of the integral and for the continuity. The estimates of Part~II bound $\nu(e^{-it\beta H})$ in terms of the distance and the boundary energy only.
\end{remark}

\subsection{Ordinary and strong HHKL decompositions} \label{sec:HHKL}

In the ordinary HHKL decomposition~\cite{Sref:HHKL2021}, Eq.~\eqref{S:HHKLform} is written as
\begin{align}
e^{it\beta H}=U_{BC}U_{AB}+\mathcal{R}(t), \label{S:approxdecomp}
\end{align}
and the tail $\mathcal{R}(t)$ is estimated in the operator norm. By the Lieb-Robinson bounds~\cite{Sref:LiebRobinson1972,Sref:NachtergaeleSims2006,Sref:HastingsKoma2006}, $\norm{\mathcal{R}(t)}$ is small outside the light cone. Taking the adjoint of Eq.~\eqref{S:approxdecomp}, the leading term $U_{AB}^\dagger U_{BC}^\dagger$ is an ordered product of unitaries, whose norms multiply to $1$, so that $\nu(e^{-it\beta H})\le1+\nu(\mathcal{R}(t)^\dagger)$ and
\begin{align}
\log\nu\br{e^{-it\beta H}}\le\log\brr{1+\nu(\mathcal{R}(t)^\dagger)}\le\nu(\mathcal{R}(t)^\dagger). \label{S:approxcost}
\end{align}
That is, to obtain the strong HHKL decomposition from the ordinary one, it suffices to estimate the factorization norm $\nu(\mathcal{R}(t)^\dagger)$ of the tail. However, the ratio between $\nu$ and the operator norm can grow with the dimension of the regions. For instance, if $A$, $B$, and $C$ are blocks of dimension $\mathcal{D}$, the swap operator $S_{AC}$ between $A$ and $C$ satisfies $\norm{S_{AC}}=1$ and $\nu(S_{AC})\ge\mathcal{D}$ (Sec.~\ref{sec:counter}). The bound $\nu(\mathcal{R})\le d^{2|C|}\norm{\mathcal{R}}$ valid on finite systems (Lemma~\ref{Slem:cont}) also depends on the system size. Hence, the smallness of $\norm{\mathcal{R}(t)}$ does not directly imply that of $\nu(\mathcal{R}(t)^\dagger)$. In Part~II, we estimate $\nu(e^{-it\beta H})$ directly, without separating the tail. The two decompositions are compared in Table~\ref{tab:compare}.

\begin{table}[h]
\caption{Ordinary and strong HHKL decompositions.} \label{tab:compare}
\begin{ruledtabular}
\begin{tabular}{lll}
 & Form of the decomposition & Quantity to be estimated \\
\hline
Ordinary HHKL decomposition & $e^{-it\beta H}\simeq U_{AB}U_{BC}$ (the tail is an error) & $\norm{e^{-it\beta H}-U_{AB}U_{BC}}$ \\
Strong HHKL decomposition & $e^{-it\beta H}=\sum_aX_aY_a$ (the tail is included) & $\sum_a\norm{X_a}\norm{Y_a}$ \\
\end{tabular}
\end{ruledtabular}
\end{table}

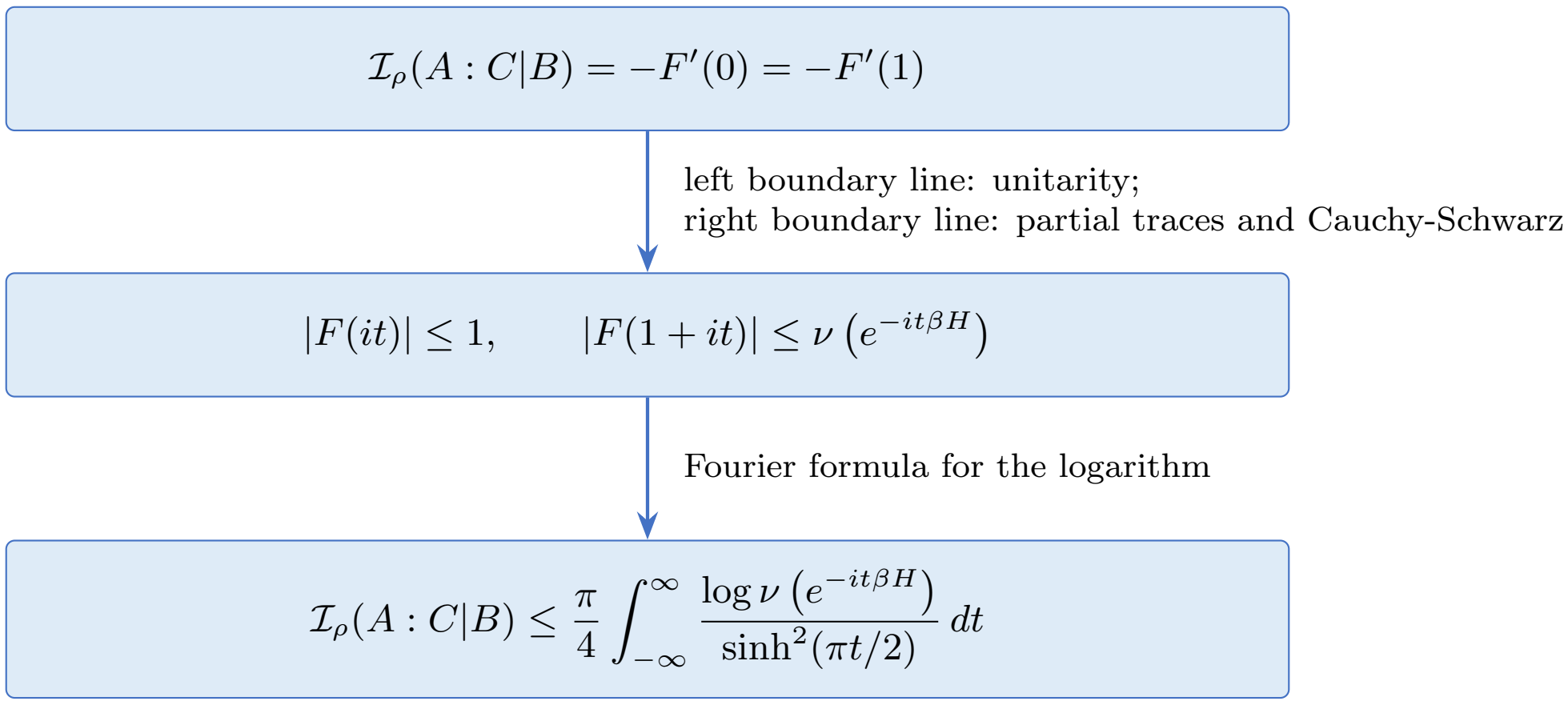
\begin{figure}[htbp]
\centering
\begin{tikzpicture}[>=Stealth,font=\small]
\tikzset{b/.style={fill=kwlight,draw=kwblue,rounded corners=2pt,minimum width=10.6cm,minimum height=1.02cm,inner xsep=7pt}}
\node[b] (a) at (0,0) {$\cI_\rho(A:C|B)=-F'(0)=-F'(1)$};
\node[b] (b) at (0,-2.2) {$|F(it)|\le1,\qquad|F(1+it)|\le\nu\br{e^{-it\beta H}}$};
\node[b,minimum height=1.3cm] (c) at (0,-4.55) {$\displaystyle\cI_\rho(A:C|B)\le\frac{\pi}{4}\int_{-\infty}^{\infty}\frac{\log\nu\br{e^{-it\beta H}}}{\sinh^2(\pi t/2)}\,dt$};
\draw[->,thick,kwblue] (a.south)--(b.north) node[midway,right=5pt,black,align=left,font=\footnotesize]{left boundary line: unitarity;\\ right boundary line: partial traces and Cauchy-Schwarz};
\draw[->,thick,kwblue] (b.south)--(c.north) node[midway,right=5pt,black,font=\footnotesize]{Fourier formula for the logarithm};
\end{tikzpicture}
\caption{Flow of the argument of Part~I.}
\label{fig:flowI}
\end{figure}

\emph{Summary of Part~I.} The argument of Part~I is summarized in Fig.~\ref{fig:flowI}. The EHs of the subsystems no longer appear on the right-hand side of Eq.~\eqref{S:red}, and the problem is reduced to the factorization norm of the real-time evolution generated by the local Hamiltonian, which is estimated in Part~II.

\section{Part II: Reduction of the factorization norm to particle transport} \label{sec:LR}

In this part we estimate the factorization norm $\nu(e^{-it\beta H})$ that appeared in Theorem~\ref{Sthm:red}, i.e., we prove Theorem~\ref{Sthm:LR}, which we recall: for the time evolution $W(T)$ generated by $H(s)=\sum_{|Z|\le k}h_Z(s)$ and the solution $w(\tau)=\{w_i(\tau)\}_{i\in BC}$ of the transport equation
\begin{align}
\frac{dw_i}{d\tau}=2d^k\sum_{Z\subseteq BC:\,Z\ni i}\norm{h_Z(T-\tau)}\sum_{j\in Z}w_j(\tau)\quad(i\in B),\qquad w_i(0)=0\quad(i\in B),\qquad w_i(\tau)=1\quad(i\in C), \tag{\ref*{S:weq}}
\end{align}
we have
\begin{align}
\log\nu(W(T))\le2d^k\int_0^Td\tau\sum_{Z:\,Z\cap A\neq\emptyset}\norm{h_Z(T-\tau)}\sum_{j\in Z\cap BC}\min\{1,w_j(\tau)\}. \tag{\ref*{S:LR}}
\end{align}
We then prove Lemma~\ref{Slem:path} for the time-independent Hamiltonian by counting the paths of this equation on the interaction graph (Sec.~\ref{sec:path}). The argument does not refer to the Gibbs state, and Theorem~\ref{Sthm:LR} holds for general local circuits. We write $T$ for the length of the real time, $s$ for a time in between, and $\delta s$ for the time step of the gates; at the end we set $T=\beta|t|$.

\subsection{Reduction to particle transport} \label{sec:transport}

The aim of Part~II is to reduce the estimate of the factorization norm to a problem of the same form as the estimate of particle transport. Schuch, Harrison, Osborne, and Eisert~\cite{Sref:SHOE2011} studied information propagation in interacting-particle systems through bounds on the speed at which particles are carried across the lattice. Our argument has the same structure.

\begin{figure}[t]
\centering
\begin{tikzpicture}[x=1cm,y=1cm,>={Stealth[length=2mm]},font=\small]
\foreach \y in {0,1.95}{
 \foreach \l/\r/\tone in {0/3/kwlight,3/8/black!6,8/11.6/kwred!10}{
  \filldraw[fill=\tone,draw=black!40] (\l,\y) rectangle (\r,\y+.9);}}
\foreach \x/\reg in {1.5/A,5.5/B,9.8/C}{\node at (\x,3.15) {$\reg$};}
\node at (3,3.15) {$\partial A$};
\draw[black!55,dashed] (3,-.42)--(3,2.98);
\node[anchor=east,align=right,font=\footnotesize] at (-.15,2.4) {forward\\in time};
\node[anchor=east,align=right,font=\footnotesize] at (-.15,.45) {backward\\in time};
\foreach \x/\tone in {3.35/90,3.95/72,4.55/58,5.15/47,5.75/38,6.35/30,6.95/24,7.55/19,8.3/15,8.9/12,9.5/10,10.1/8,10.7/6,11.3/5}{
 \fill[kwblue!\tone!white] (\x,2.4) circle (.14);}
\draw[kwblue,thick,->] (3.2,1.73)--(11.45,1.73);
\node[fill=white,inner xsep=5pt,font=\footnotesize] at (7.3,1.73) {transport of particles (nontrivial actions): the factorization norm grows when they reach $C$};
\foreach \x/\tone in {3.35/5,3.95/7,4.55/10,5.15/14,5.75/20,6.35/28,6.95/40,7.55/56,8.3/80,8.9/80,9.5/80,10.1/80,10.7/80,11.3/80}{
 \fill[kwred!\tone!white] (\x,.45) circle (.14);}
\draw[kwred,thick,<-] (3.2,-.22)--(11.45,-.22);
\node[fill=white,inner xsep=5pt,font=\footnotesize] at (7.3,-.22) {weights $w_i$: density of particles spreading backward from the source $C$};
\end{tikzpicture}
\caption{Particle-transport picture of the estimate in Part~II. Upper row: Forward in time, the nontrivial actions (particles) created by the gates acting on $A$ are carried by the gates inside $BC$, and the factorization norm grows when they reach $C$. Lower row: In the proof, we compute the weights $w_i^{(n)}$ that spread backward in time from the source $C$ (weight $1$), and bound the factorization norm by the sum of the weights picked up at the positions of the gates acting on $A$. The shading is schematic.}
\label{fig:transport}
\end{figure}
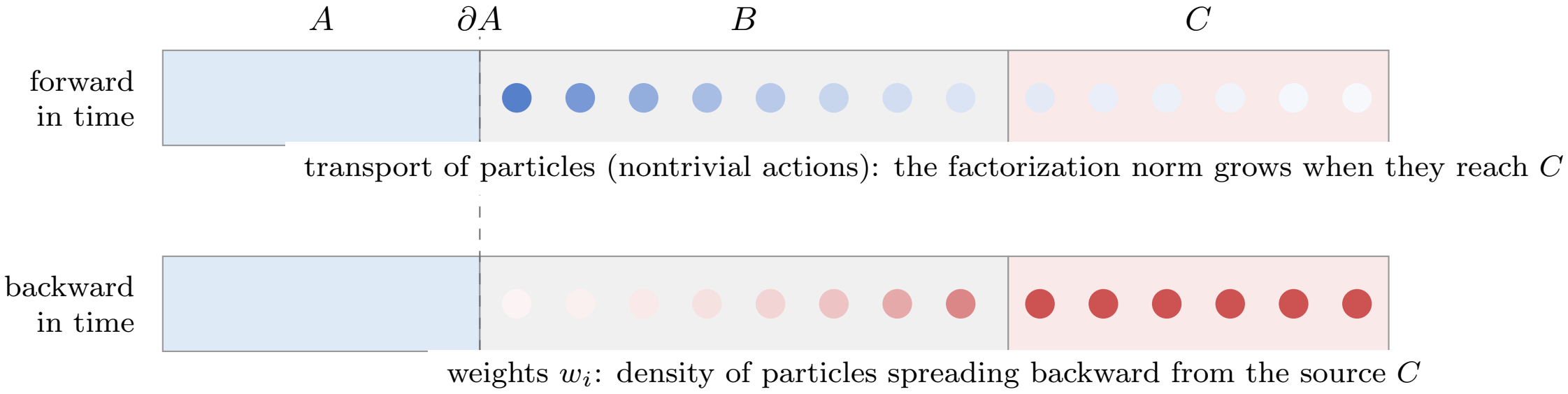

Viewed forward in time, a gate acting on $A$ creates a new nontrivial action on $B$, and the gates inside $BC$ carry it. When this nontrivial action reaches $C$, it obstructs the decomposition into products of operators on $AB$ and on $BC$, and the factorization norm increases. Hence it suffices to estimate the amount of the ``particles'' created at the boundary of $A$ that reach $C$ (upper row of Fig.~\ref{fig:transport}).

In the proof, we count this amount backward in time. The influence that the circuit inside $BC$ after the $n$th gate, called the subsequent circuit, exerts from $C$ on a site $i\in B$ is represented by a single-site weight $w_i^{(n)}$. With the weights on $C$ fixed to $1$, $w_i^{(n)}$ can be regarded as the density of particles that spread backward in time into $B$ from the source $C$ (lower row of Fig.~\ref{fig:transport}). The factorization norm is bounded by the sum of the densities picked up at the positions of the gates acting on $A$. The weight is a single number per site, and its update is linear. The particle number is not conserved, since the weights only increase, but the mathematics of the estimate, i.e., a linear recursion with nonnegative coefficients and the counting of paths, is the same as for particle transport. The correspondence is summarized in Table~\ref{tab:transport}.

Concretely, we reduce the problem to particle transport in the following steps.
\begin{enumerate}
\item[(1)] We advance the time gate by gate and keep the operator at each time as a single product $W^{(n)}=X^{(n)}Y^{(n)}$ (Sec.~\ref{sec:forward}).
\item[(2)] We control the factorization norm at each time by the auxiliary norm $\nu_n$, which includes the subsequent circuit (Sec.~\ref{sec:auxnorm}).
\item[(3)] We define the single-site weights $w_i^{(n)}$ through the commutators of the subsequent circuit with unitaries on single sites (Definition~\ref{Sdef:weight}). By the invariance of $\nu_n$ under product unitaries, the estimates for operators on several sites reduce to sums of single-site weights (Lemma~\ref{Slem:multi}).
\item[(4)] We derive the linear recursion obeyed by the weights (Proposition~\ref{Sprop:rec}). Writing the $n$th gate as $G_n=e^{-i\delta s\,h_n}$ [Eq.~\eqref{S:gate}], a gate inside $BC$ gives
\begin{align}
w_i^{(n-1)}=w_i^{(n)}+2d^{|Z_n|}\,\delta s\norm{h_n}1_{i\in Z_n}\sum_{j\in Z_n}w_j^{(n)}\qquad(i\in B), \label{S:goalrec}
\end{align}
which is a discrete transport equation of particles.
\item[(5)] The factorization norm is bounded by the sum of the weights picked up at the positions of the gates acting on $A$ (Proposition~\ref{Sprop:cost}):
\begin{align}
\log\nu(W^{(N)})\le2d^k\sum_{n:\,Z_n\cap A\neq\emptyset}\delta s\norm{h_n}\sum_{j\in Z_n\cap BC}w_j^{(n)}. \label{S:goalcost}
\end{align}
\end{enumerate}
The weights are evaluated backward in time from the side of the subsequent circuit, and the factorization norm forward in time. In the continuum limit, Eq.~\eqref{S:goalrec} becomes the transport equation~\eqref{S:weq} (Sec.~\ref{sec:cont}). In Sec.~\ref{sec:path}, its solution is estimated by counting paths.

\begin{table}[h]
\caption{Correspondence between particle transport and the estimate of the strong HHKL decomposition.} \label{tab:transport}
\begin{ruledtabular}
\begin{tabular}{ll}
Particle transport & Estimate of the strong HHKL decomposition \\
\hline
Density of particles & Single-site weight $w_i^{(n)}$ (Definition~\ref{Sdef:weight}) \\
Source of particles & $C$ (weights fixed to $1$) \\
Region that the particles do not enter & $A$ (weights fixed to $0$) \\
Hopping of particles & Update of the weights by the gates inside $BC$ [Eq.~\eqref{S:rec}] \\
Transport equation & Linear equation for the weights [Eq.~\eqref{S:weq}] \\
Conservation of the particle number & Does not hold (the weights only increase) \\
Amount of particles reaching the boundary & Upper bound on $\log\nu$ [Eqs.~\eqref{S:cost} and~\eqref{S:LR}] \\
Light cone of the particle propagation & Path expansion of the weights (Lemma~\ref{Slem:path}) \\
\end{tabular}
\end{ruledtabular}
\end{table}

\subsection{Invariance of the factorization norm}

In Part~I, the factor on $AB$ at the right end of the decomposition of $e^{it\beta H}$ was moved to the left end of the trace. In the decomposition of the adjoint $e^{-it\beta H}$, the factors on $AB$ are therefore on the left and those on $BC$ on the right, as in Definition~\ref{Sdef:nu}. Subscripts of operators denote regions that contain their supports. The triangle inequality gives $\nu(W)\ge\norm{W}$. We repeatedly use the following three invariances: For arbitrary unitaries $U_{AB}$ on $AB$, $U_{BC}$ on $BC$, and $U_C$ on $C$,
\begin{align}
\nu(U_{AB}W)=\nu(W),\qquad \nu(WU_{BC})=\nu(W),\qquad \nu(U_CW)=\nu(W). \label{S:inv}
\end{align}
Indeed, the first two hold because the unitaries are absorbed into the left and the right factors of each term of a decomposition, respectively, and the third because $U_C$ commutes with each left factor and is absorbed into the right factor; the inverse unitaries give the opposite inequalities. In particular, $\nu$ is invariant under the left multiplication by an arbitrary product unitary on $\Lam$.

\subsection{Forward update of a single product} \label{sec:forward}

\begin{figure}[htbp]
\centering
\begin{tikzpicture}[x=1cm,y=1cm,>=Stealth,font=\small]
\foreach \l/\r/\tone in {0/3/kwlight,3/8/black!6,8/11.6/kwred!10}{
 \filldraw[fill=\tone,draw=black!40] (\l,0) rectangle (\r,1.2);}
\foreach \x/\reg in {1.5/A,5.5/B,9.8/C}{\node at (\x,.93) {$\reg$};}
\foreach \x/\tone in {.42/90,1.12/90,1.82/90,2.52/90,3.36/75,4.07/60,4.78/45,5.49/33,6.20/23,6.91/15,7.62/10,8.36/7,9.08/5,9.80/3,10.52/2,11.24/1}{
 \fill[kwblue!\tone!white] (\x,.37) circle (.16);}
\draw[kwblue,thick,->] (.42,-.27)--(10.52,-.27);
\node[fill=white,inner xsep=6pt] at (5.47,-.27) {spread of the nontrivial action of $X^{(n)}$};
\draw[kwred,thick] (3,-.79)--(11.6,-.79) (3,-.67)--(3,-.91) (11.6,-.67)--(11.6,-.91);
\node[fill=white,inner xsep=6pt] at (7.3,-.79) {gates inside $BC$, carried by $Y^{(n)}$};
\end{tikzpicture}
\caption{Schematic of the spread of the nontrivial action of $X^{(n)}$ and of the gates inside $BC$ carried by $Y^{(n)}$. The gates acting on $A$ create the nontrivial action, and the gates inside $BC$ spread it. The shading is schematic.}
\label{fig:spread}
\end{figure}
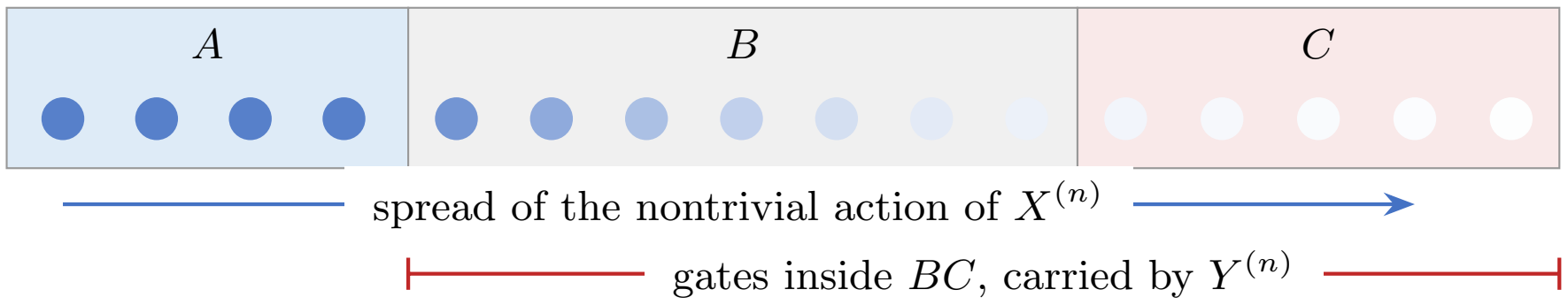

Let the $n$th gate $G_n$ $(n=1,\ldots,N)$ be a unitary supported on $Z_n$ with $|Z_n|\le k$, written with a self-adjoint operator $h_n$ on $Z_n$ and a time step $\delta s>0$ as
\begin{align}
G_n=e^{-i\delta s\,h_n},\qquad \norm{G_n-1}\le\delta s\norm{h_n}, \label{S:gate}
\end{align}
where the inequality follows from $|e^{-ix}-1|\le|x|$ for the eigenvalues. The generators of the gates with the same support may differ from each other. We represent the circuit up to the $n$th gate as a single product,
\begin{align}
W^{(n)}:=G_n\cdots G_1=X^{(n)}Y^{(n)},\qquad X^{(0)}=Y^{(0)}=1, \label{S:XY}
\end{align}
where $Y^{(n)}$ is supported on $BC$ and $X^{(n)}$ is treated as an operator on the whole system; at this stage, a decomposition in the sense of Definition~\ref{Sdef:nu} is not required. The factors are updated as follows. If $Z_n\subseteq BC$, the gate is included in the right factor,
\begin{align}
X^{(n)}=G_nX^{(n-1)}G_n^\dagger,\qquad Y^{(n)}=G_nY^{(n-1)}, \label{S:upBC}
\end{align}
so that $X^{(n)}Y^{(n)}=G_nW^{(n-1)}$; if $X^{(n-1)}$ acts trivially on $Z_n$, then $X^{(n)}=X^{(n-1)}$. That is, the gates inside $BC$ propagate the existing nontrivial action of $X^{(n-1)}$ but do not create a new one. If $Z_n\cap A\neq\emptyset$, the gate cannot be moved to the right factor in general, and we multiply it to the left factor,
\begin{align}
X^{(n)}=G_nX^{(n-1)},\qquad Y^{(n)}=Y^{(n-1)}. \label{S:upA}
\end{align}
The gates acting on $A$ can create new operator components on $B$ (or on $C$); this is the creation of particles in Sec.~\ref{sec:transport} (Fig.~\ref{fig:spread}). With the updates~\eqref{S:upBC} and~\eqref{S:upA}, $X^{(n)}$ and $Y^{(n)}$ are always unitary, and $W^{(n)}$ remains a single product; it is never decomposed again into a sum $\sum_aX_aY_a$. Since $Y^{(n)}$ is a unitary on $BC$, Eq.~\eqref{S:inv} gives
\begin{align}
\nu(W^{(n)})=\nu(X^{(n)}). \label{S:nuX}
\end{align}
As $X^{(n)}$ may act on $C$, Eq.~\eqref{S:nuX} does not imply $\nu(W^{(n)})=1$. The goal is an upper bound on $\nu(X^{(N)})$.

\subsection{Subsequent circuits and the auxiliary norm} \label{sec:auxnorm}

In this and the next subsection, following steps (2) and (3) of Sec.~\ref{sec:transport}, we introduce the auxiliary norm including the subsequent circuit and the single-site weights.

We cut the circuit right after the $n$th gate. In the actual time evolution every gate is fixed, but for an upper bound on the factorization norm we specify a range in which each gate inside $BC$ after the cut may be varied, and take the supremum over this range.

\begin{definition}[Admissible subsequent circuits] \label{Sdef:sub}
At each position $m$ with $n<m\le N$ and $Z_m\subseteq BC$, we choose independently a unitary $\hG_m$ with
\begin{align}
{\rm supp}(\hG_m)\subseteq Z_m,\qquad \nnorm{\hG_m-1}\le\delta s\norm{h_m}. \label{S:adm}
\end{align}
The set of the ordered sequences of gates obtained in this way is denoted by $\cV^{(n)}$. For a sequence in $\cV^{(n)}$, we define
\begin{align}
V^{(n)}:=\prod_{\substack{m=N,\ldots,n+1\\ Z_m\subseteq BC}}\hG_m,\qquad V^{(n)}_B:=\prod_{\substack{m=N,\ldots,n+1\\ Z_m\subseteq B}}\hG_m,\qquad \tV^{(n)}:=\br{V^{(n)}_B}^\dagger V^{(n)}, \label{S:V}
\end{align}
where the products are ordered with decreasing $m$ from the left and the empty product is $1$.
\end{definition}

The operators $V^{(n)}_B$ and $\tV^{(n)}$ are determined by the choice of the sequence and are not chosen independently. The right-hand side of Eq.~\eqref{S:adm} is determined by the generator of the actual gate, so that both the actual gate and the identity are admissible. Even if the support of a replaced gate is smaller than $Z_m$, the product in Eq.~\eqref{S:V} to which it belongs is decided by the original support $Z_m$. Two sequences with the same product $V^{(n)}$ may have different $V^{(n)}_B$ and are distinguished as elements of $\cV^{(n)}$. Note that the gates with $Z_m\cap A\neq\emptyset$ are not included in the subsequent circuit; they are treated by the forward update~\eqref{S:upA}.

\begin{figure}[htbp]
\centering
\begin{tikzpicture}[x=1cm,y=1cm,>=Stealth,font=\small]
\draw[->] (0,1.41)--(13.5,1.41) node[right] {time};
\draw[black!60,dashed] (3.77,1.55)--(3.77,-1.34);
\node[anchor=south] at (3.77,1.54) {cut at $n=2$};
\foreach \i/\lab/\tone in {1/AB/black,2/BC/black,3/B/kwred,4/AB/kwblue,5/BC/kwred,6/AB/kwblue,7/BC/kwred}{
 \pgfmathsetmacro{\xx}{1.96*(\i-1)+.83}
 \filldraw[fill=\tone!7,draw=\tone!80,rounded corners=1.5pt] (\xx-.83,0) rectangle (\xx+.83,1.15);
 \node at (\xx,.78) {$G_{\i}$};
 \node[font=\footnotesize,text=\tone!85!black] at (\xx,.23) {$\lab$};}
\foreach \i in {3,5,7}{
 \pgfmathsetmacro{\xx}{1.96*(\i-1)+.83}
 \draw[kwred,->,thick] (\xx,-.05)--(\xx,-.53);
 \filldraw[fill=kwred!8,draw=kwred,rounded corners=1.5pt] (\xx-.83,-1.39) rectangle (\xx+.83,-.60);
 \node at (\xx,-.99) {$\hG_{\i}$};}
\node[align=center,font=\footnotesize] at (1.8,-.99) {a subsequent\\ circuit};
\foreach \i in {4,6}{\node[kwblue!80!black,font=\footnotesize] at (1.96*\i-1.13,-.99) {acts on $A$};}
\end{tikzpicture}
\caption{Example of a subsequent circuit ($N=7$, $n=2$). The labels in the boxes indicate the regions containing the supports $Z_m$. The fourth and sixth gates act on $A$ and are not included in the subsequent circuit; the third, fifth, and seventh gates are replaced by admissible gates $\hG_m$.}
\label{fig:example}
\end{figure}
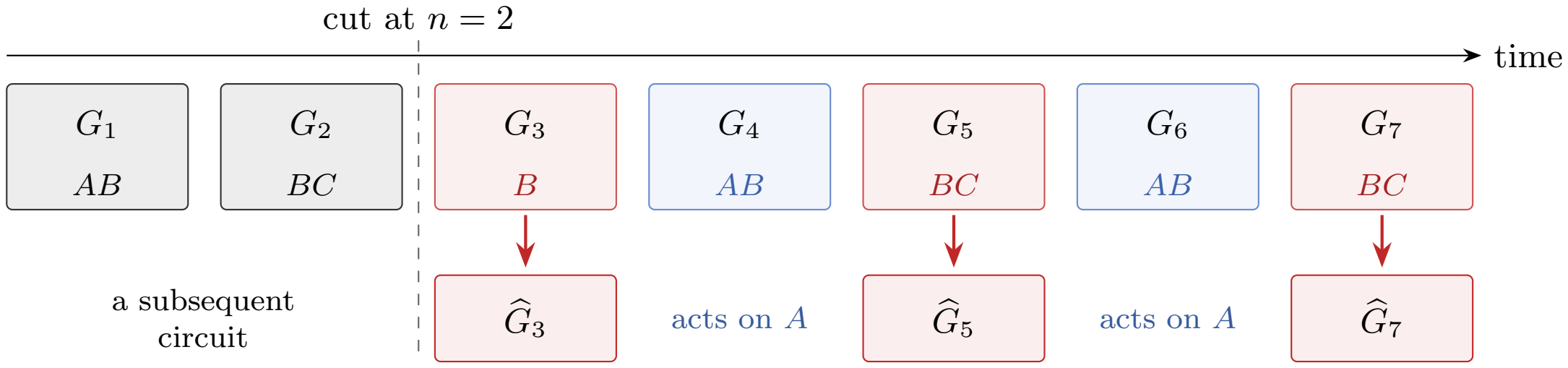

\emph{Example.} Consider the circuit with $N=7$ shown in Fig.~\ref{fig:example} and cut it at $n=2$. The second gate is before the cut, and the fourth and sixth gates act on $A$ and are treated by the forward update~\eqref{S:upA}. Hence, the gates that may be replaced are the third, fifth, and seventh ones, and
\begin{align}
V^{(2)}=\hG_7\hG_5\hG_3,\qquad V^{(2)}_B=\hG_3,\qquad \tV^{(2)}=\hG_3^\dagger\hG_7\hG_5\hG_3. \notag
\end{align}
The set $\cV^{(2)}$ contains all the replacements at these three positions satisfying Eq.~\eqref{S:adm}, where the supports $Z_m$, the right-hand sides of Eq.~\eqref{S:adm}, and the positions and order of the gates are fixed by the original circuit. Since the inverse of the third gate is multiplied from the left, $\tV^{(2)}$ does not require $\hG_3$ to commute with $\hG_5$ and $\hG_7$.

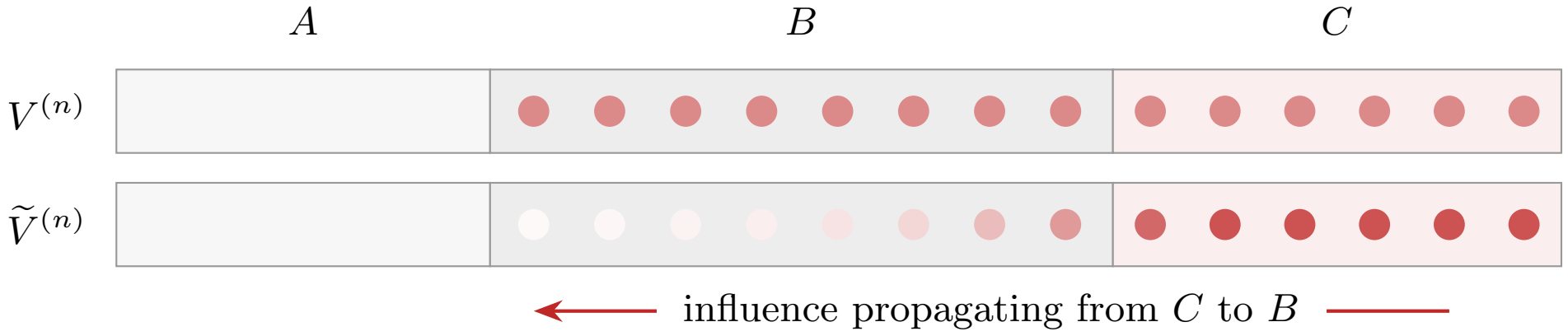
\begin{figure}[htbp]
\centering
\begin{tikzpicture}[x=1cm,y=1cm,>=Stealth,font=\small]
\foreach \x/\reg in {1.5/A,5.5/B,9.8/C}{\node at (\x,1.97) {$\reg$};}
\foreach \y in {0,.91}{
 \foreach \l/\r/\tone in {0/3/black!3,3/8/black!7,8/11.6/kwred!8}{
  \filldraw[fill=\tone,draw=black!40] (\l,\y) rectangle (\r,\y+.67);}}
\node[anchor=east] at (-.12,1.245) {$V^{(n)}$};
\node[anchor=east] at (-.12,.335) {$\tV^{(n)}$};
\foreach \x/\tone in {3.35/3,3.96/4,4.57/6,5.18/8,5.79/13,6.40/19,7.01/31,7.62/47,8.30/70,8.90/80,9.50/80,10.10/80,10.70/80,11.30/80}{
 \fill[kwred!55] (\x,1.245) circle (.125);
 \fill[kwred!\tone!white] (\x,.335) circle (.125);}
\draw[kwred,->,thick] (10.7,-.36)--(3.35,-.36);
\node[fill=white,inner xsep=6pt] at (7.025,-.36) {influence propagating from $C$ to $B$};
\end{tikzpicture}
\caption{Schematic of the actions of $V^{(n)}$ and $\tV^{(n)}$ on $BC$. The evolution inside $B$ is removed in $\tV^{(n)}$, so that its action on $B$ originates from the influence propagating from $C$. The shading is schematic; the decay is estimated in Proposition~\ref{Sprop:rec} and Theorem~\ref{Sthm:LR}.}
\label{fig:Vt}
\end{figure}

\emph{Removal of the evolution inside $B$.} The reason for using $\tV^{(n)}$ instead of $V^{(n)}$ is the following. However far an operator spreads inside $B$, that part can be absorbed into the left factors on $AB$ and is by itself no obstacle to the decomposition. For instance, if $V^{(n)}$ consists of gates inside $B$ only, then $\tV^{(n)}=1$; and if the support of each gate of the subsequent circuit is contained either in $B$ or in $C$, then $\tV^{(n)}$ acts on $C$ only. The nontrivial action of $\tV^{(n)}$ on $B$ therefore represents the influence that originates from the gates acting on $C$ (Fig.~\ref{fig:Vt}). In the following, we measure the nontrivial action of $\tV^{(n)}$ on a site $i$ by the commutator $[\tV^{(n)},U_i]$ with unitaries $U_i$ on $i$.

For a gate $G_n$ with $Z_n\subseteq AB$, Eq.~\eqref{S:inv} and $\tV^{(n)}G_n=G_n\tV^{(n)}+[\tV^{(n)},G_n]$ give
\begin{align}
\nu(V^{(n)}G_nX)\le\nu(\tV^{(n)}X)+\nu([\tV^{(n)},G_n]X). \label{S:comm0}
\end{align}
The commutator has therefore to be estimated uniformly in the input operator $X$. However, although $\nu(O_{AB}X)\le\norm{O_{AB}}\nu(X)$ holds for an operator $O_{AB}$ on $AB$, which is absorbed into the left factors, $\nu(OX)\le\norm{O}\nu(X)$ does not hold for a general operator $O$ (Sec.~\ref{sec:counter}), so that an estimate of the commutator in the operator norm is insufficient. Moreover, when a commutator with a product unitary is expanded, single-site unitaries appear right in front of the input. To handle these two points, we introduce the following norm.

\begin{definition}[Auxiliary norm] \label{Sdef:aux}
For an operator $X$,
\begin{align}
\nu_n(X):=\sup_{\cV^{(n)}}\nu(V^{(n)}X)=\sup_{\cV^{(n)}}\nu(\tV^{(n)}X), \label{S:aux}
\end{align}
where the two suprema are taken over the same set $\cV^{(n)}$ of sequences.
\end{definition}

The second equality in Eq.~\eqref{S:aux} holds because $(V_B^{(n)})^\dagger$ is a unitary on $B$, so that $\nu(\tV^{(n)}X)=\nu(V^{(n)}X)$ for each sequence by Eq.~\eqref{S:inv}; in particular,
\begin{align}
\nu(\tV^{(n)}X)=\nu(V^{(n)}X)\le\nu_n(X). \label{S:auxle}
\end{align}
In the example of Fig.~\ref{fig:example}, $\nu_2(X)=\sup\nu(\hG_7\hG_5\hG_3X)$ over the admissible $\hG_3$, $\hG_5$, and $\hG_7$, and the product $G_7G_5G_3$ of the actual gates is one of the candidates. The index $n$ denotes the position of the cut, independently of the number of the replaced gates. The input $X$ is not restricted to the actual left factor $X^{(n)}$; this uniformity is used below with the inputs $U_iX$, $G_nX$, etc. On a finite system, $\norm{X}\le\nu(X)\le d^{2|C|}\norm{X}$ (Lemma~\ref{Slem:cont}), so that the supremum is finite and $\nu_n$ is a norm.

\begin{lemma}[Basic properties of the auxiliary norm] \label{Slem:aux}
For every operator $X$, the following hold.

(i) For every product unitary $Q$ on $\Lam$, $\nu_n(QX)=\nu_n(X)$.

(ii) If $Z_n\subseteq BC$, then $\nu_n(\hG_nX)\le\nu_{n-1}(X)$ for every $\hG_n$ satisfying Eq.~\eqref{S:adm}. If $Z_n\cap A\neq\emptyset$, then $\cV^{(n-1)}=\cV^{(n)}$ and $\nu_n=\nu_{n-1}$.

(iii) For every unitary $Y$ on $BC$, $\nu_n(XY)=\nu_n(X)$. Moreover, $\nu_0(1)=1$ and $\nu_N(X)=\nu(X)$.
\end{lemma}

\begin{proof}
(i) For a product unitary $Q=\bigotimes_{i\in\Lam}Q_i$, Eq.~\eqref{S:inv} gives
\begin{align}
\nu_n(QX)=\sup_{\cV^{(n)}}\nu\br{Q(Q^\dagger V^{(n)}Q)X}=\sup_{\cV^{(n)}}\nu\br{(Q^\dagger V^{(n)}Q)X}=\nu_n(X), \notag
\end{align}
where the last equality holds because the replacement $\hG_m\mapsto Q^\dagger\hG_mQ$ of each gate is a bijection on $\cV^{(n)}$, since the conjugation by a product unitary does not enlarge the support of a gate and preserves the distance $\nnorm{\hG_m-1}$ from the identity, and the inverse conjugation has the same properties. No restriction on the support of $Q$ is needed.

(ii) If $Z_n\subseteq BC$, the subsequent circuits with the cut moved back to the front of the $n$th gate have the form $V^{(n-1)}=V^{(n)}\hG_n$ with an admissible $n$th gate. Fixing $\hG_n$, since the supremum on the right-hand side also includes the choice of the $n$th gate,
\begin{align}
\nu_n(\hG_nX)=\sup_{\cV^{(n)}}\nu(V^{(n)}\hG_nX)\le\sup_{\cV^{(n-1)}}\nu(V^{(n-1)}X)=\nu_{n-1}(X). \notag
\end{align}
In particular, one may take $\hG_n=G_n$. If $Z_n\cap A\neq\emptyset$, the $n$th gate is not included in the subsequent circuit, so that $\cV^{(n-1)}=\cV^{(n)}$.

(iii) The first claim follows from Eq.~\eqref{S:inv} applied to each subsequent circuit. Every $V^{(0)}$ is a unitary on $BC$, so that $\nu(V^{(0)})=1$, and at $n=N$ the subsequent circuit is empty.
\end{proof}

By Lemma~\ref{Slem:aux}, the sequence of quantities to be estimated forward in time is
\begin{align}
\nu_0(X^{(0)})=1\ \longrightarrow\ \nu_1(X^{(1)})\ \longrightarrow\ \cdots\ \longrightarrow\ \nu_N(X^{(N)})=\nu(W^{(N)}). \label{S:seq}
\end{align}
The suprema need not be computed; the increase along this sequence is estimated by the weights introduced next.

\subsection{Single-site weights}

\begin{definition}[Single-site weights] \label{Sdef:weight}
For $i\in B$, a nonnegative number $w_i^{(n)}$ is called a valid weight of the site $i$ at the step $n$ if
\begin{align}
\nu\br{[\tV^{(n)},U_i]X}\le2w_i^{(n)}\nu_n(X) \label{S:wdef}
\end{align}
holds for all the sequences in $\cV^{(n)}$, all unitaries $U_i$ on the site $i$, and all operators $X$.
\end{definition}

The weight $w_i^{(n)}$ is the particle density of Sec.~\ref{sec:transport}. Equation~\eqref{S:wdef} is a condition to be satisfied by the weights; the smallest weight is not needed. Right after the $N$th gate, the subsequent circuit is empty and $\tV^{(N)}=1$, so that the weights on $B$ may be set to zero. On $A$, $\tV^{(n)}$ always acts trivially and we set the weights to $0$; on $C$, we fix the weights to $1$ as the source of the influence:
\begin{align}
w_i^{(N)}=0\quad(i\in B),\qquad w_i^{(n)}=0\quad(i\in A),\qquad w_i^{(n)}=1\quad(i\in C). \label{S:wterm}
\end{align}
Only the weights on $B$ are updated. The value $1$ on $C$ is set for comparison and does not mean that the commutators on $C$ take this value; no estimate of the commutators on $C$ is used.

\emph{Why the supremum is taken.} For a product of two single-site unitaries, $[\tV^{(n)},U_iU_j]X=[\tV^{(n)},U_i]U_jX+U_i[\tV^{(n)},U_j]X$, and the input of the first term is $U_jX$. Suppose that one subsequent circuit is fixed and that weights $\bar w_i$ satisfy Eq.~\eqref{S:wdef} with $\nu_n(X)$ replaced by $\nu(\tV^{(n)}X)$. Moving $U_j$ to the left under this circuit gives $\nu(\tV^{(n)}U_jX)\le\nu(U_j\tV^{(n)}X)+\nu([\tV^{(n)},U_j]X)\le(1+2\bar w_j)\nu(\tV^{(n)}X)$, and the first term is bounded with the coefficient $2\bar w_i(1+2\bar w_j)$, in which a product of the weights appears. Under the condition~\eqref{S:wdef}, in contrast, the first term involves $\nu_n(U_jX)$, which equals $\nu_n(X)$ by Lemma~\ref{Slem:aux}~(i). The supremum over the subsequent circuits thus prevents products of the weights.

\begin{lemma}[Commutators with local operators and left action] \label{Slem:multi}
Let the weights $w_i^{(n)}$ satisfy Eq.~\eqref{S:wdef}. For every sequence in $\cV^{(n)}$, every operator $X$, and every operator $O_Z$ supported on $Z\subseteq AB$,
\begin{align}
\nu\br{[\tV^{(n)},O_Z]X}\le2d^{|Z|}\norm{O_Z}\sum_{j\in Z\cap B}w_j^{(n)}\,\nu_n(X). \label{S:multi}
\end{align}
For every operator $O_Z$ supported on $Z\subseteq\Lam$,
\begin{align}
\nu_n(O_ZX)\le d^{|Z|}\norm{O_Z}\nu_n(X). \label{S:left}
\end{align}
\end{lemma}

\begin{proof}
For $i,j\in B$, in the expansion $[\tV^{(n)},U_iU_j]X=[\tV^{(n)},U_i]U_jX+U_i[\tV^{(n)},U_j]X$ we apply Eq.~\eqref{S:wdef} with the input $U_jX$ to the first term and absorb $U_i$ at the left end by Eq.~\eqref{S:inv} in the second term:
\begin{align}
\nu\br{[\tV^{(n)},U_iU_j]X}\le2w_i^{(n)}\nu_n(U_jX)+2w_j^{(n)}\nu_n(X)=2\br{w_i^{(n)}+w_j^{(n)}}\nu_n(X), \notag
\end{align}
where Lemma~\ref{Slem:aux}~(i) is used. This is the reason why the auxiliary norm is made invariant under product unitaries; in $\nu(V^{(n)}X)$ for a fixed circuit, the unitary $U_j$ in front of the input cannot be removed in general. Repeating the product rule for the commutator, for every product unitary on $Z\subseteq AB$,
\begin{align}
\nu\br{\Bigl[\tV^{(n)},\prod_{j\in Z}U_j\Bigr]X}\le2\sum_{j\in Z\cap B}w_j^{(n)}\,\nu_n(X), \label{S:prodU}
\end{align}
where the unitaries on $A$ commute with $\tV^{(n)}$ and do not contribute, and each term of the expansion contains exactly one commutator. Next, we expand $O_Z$ into a linear combination of product unitaries on $Z$, $O_Z=\sum_\alpha c_\alpha Q_\alpha$ with $\sum_\alpha|c_\alpha|\le d^{|Z|}\norm{O_Z}$ (Lemma~\ref{Slem:weyl}). Applying Eq.~\eqref{S:prodU} to each term and using the triangle inequality gives Eq.~\eqref{S:multi}. The same expansion, Lemma~\ref{Slem:aux}~(i), and the triangle inequality for $\nu_n$ give $\nu_n(O_ZX)\le\sum_\alpha|c_\alpha|\nu_n(Q_\alpha X)\le d^{|Z|}\norm{O_Z}\nu_n(X)$.
\end{proof}

\subsection{Recursion for the weights: discrete transport equation (backward)}

Starting from the terminal condition~\eqref{S:wterm}, we add the $n$th gate to the subsequent circuit one by one and determine $w^{(n-1)}$ from $w^{(n)}$. The resulting recursion is a discrete transport equation, in which a gate inside $BC$ adds the sum of the weights on $Z_n$ to each site of $Z_n\cap B$ [step (4) of Sec.~\ref{sec:transport}]. No upper limit of the weights is used.

\begin{prop}[Linear update of the weights] \label{Sprop:rec}
Starting from Eq.~\eqref{S:wterm}, update the weights on $i\in B$ simultaneously for $n=N,N-1,\ldots,1$ by
\begin{align}
w_i^{(n-1)}=\begin{cases} w_i^{(n)}+2d^{|Z_n|}\delta s\norm{h_n}\,1_{i\in Z_n}\displaystyle\sum_{j\in Z_n}w_j^{(n)}, & Z_n\subseteq BC,\\[2mm] w_i^{(n)}, & Z_n\cap A\neq\emptyset,\end{cases} \label{S:rec}
\end{align}
with the weights fixed to $0$ on $A$ and to $1$ on $C$. The weights obtained in this way satisfy Eq.~\eqref{S:wdef} at every position of the cut.
\end{prop}

\begin{proof}
At $n=N$ the subsequent circuit is empty and Eq.~\eqref{S:wdef} holds trivially. Assume that Eq.~\eqref{S:wdef} holds at the step $n$ for all the admissible subsequent circuits. For $i\in B$ and a unitary $U_i$ on $i$, we define the change by the conjugation,
\begin{align}
O_{Z_n}(U_i):=\hG_nU_i\hG_n^\dagger-U_i, \label{S:OZ}
\end{align}
which vanishes if $i\notin Z_n$ and is supported on $Z_n$ if $i\in Z_n$. By Eq.~\eqref{S:adm},
\begin{align}
\norm{O_{Z_n}(U_i)}=\nnorm{[\hG_n-1,U_i]}\le2\nnorm{\hG_n-1}\le2\delta s\norm{h_n}. \label{S:OZnorm}
\end{align}

\emph{Case $Z_n\subseteq B$.} The $n$th gate propagates the influence that has already reached $B$. Adding an admissible gate $\hG_n$ gives $V^{(n-1)}=V^{(n)}\hG_n$ and $V^{(n-1)}_B=V^{(n)}_B\hG_n$, and hence
\begin{align}
\tV^{(n-1)}=\hG_n^\dagger\,\tV^{(n)}\hG_n, \label{S:conj}
\end{align}
i.e., a gate inside $B$ acts as a unitary conjugation of $\tV^{(n)}$. Writing the conjugated operator as $U_i+O_{Z_n}(U_i)$,
\begin{align}
[\tV^{(n-1)},U_i]X=\hG_n^\dagger[\tV^{(n)},U_i]\hG_nX+\hG_n^\dagger[\tV^{(n)},O_{Z_n}(U_i)]\hG_nX. \label{S:caseB}
\end{align}
The first term represents the original single-site influence and the second the increment by the gate. In the first term, $\hG_n^\dagger$ at the left end is absorbed by Eq.~\eqref{S:inv}, and Eq.~\eqref{S:wdef} and Lemma~\ref{Slem:aux}~(ii) give
\begin{align}
\nu\br{[\tV^{(n)},U_i]\hG_nX}\le2w_i^{(n)}\nu_n(\hG_nX)\le2w_i^{(n)}\nu_{n-1}(X). \label{S:caseB1}
\end{align}
The second term vanishes for $i\notin Z_n$. For $i\in Z_n$, since $Z_n\subseteq B$, Eq.~\eqref{S:multi} with $O_Z=O_{Z_n}(U_i)$, Eq.~\eqref{S:OZnorm}, and Lemma~\ref{Slem:aux}~(ii) give
\begin{align}
\nu\br{[\tV^{(n)},O_{Z_n}(U_i)]\hG_nX}\le2d^{|Z_n|}\norm{O_{Z_n}(U_i)}\sum_{j\in Z_n}w_j^{(n)}\nu_n(\hG_nX)\le4d^{|Z_n|}\delta s\norm{h_n}\sum_{j\in Z_n}w_j^{(n)}\nu_{n-1}(X). \label{S:caseB2}
\end{align}
Hence, for all $i\in B$,
\begin{align}
\nu\br{[\tV^{(n-1)},U_i]X}\le2\Bigl(w_i^{(n)}+2d^{|Z_n|}\delta s\norm{h_n}1_{i\in Z_n}\sum_{j\in Z_n}w_j^{(n)}\Bigr)\nu_{n-1}(X), \notag
\end{align}
and the choice~\eqref{S:rec} suffices. Every $V^{(n-1)}$ has the form $V^{(n)}\hG_n$ with a sequence in $\cV^{(n)}$ and an admissible $\hG_n$, so that the estimate is uniform over $\cV^{(n-1)}$. The recursion is already linear at this point.

\emph{Case $Z_n\subseteq BC$ and $Z_n\cap C\neq\emptyset$.} The $n$th gate supplies the influence from $C$ to $B$. Now $V^{(n-1)}=V^{(n)}\hG_n$ but $V^{(n-1)}_B=V^{(n)}_B$, since $Z_n$ is not contained in $B$, and
\begin{align}
\tV^{(n-1)}=\tV^{(n)}\hG_n. \notag
\end{align}
Multiplying Eq.~\eqref{S:OZ} by $\hG_n$ from the right gives $[\hG_n,U_i]=O_{Z_n}(U_i)\hG_n$, and therefore
\begin{align}
[\tV^{(n-1)},U_i]X=[\tV^{(n)},U_i]\hG_nX+\tV^{(n)}O_{Z_n}(U_i)\hG_nX. \label{S:caseC}
\end{align}
The first term is bounded by $2w_i^{(n)}\nu_{n-1}(X)$ as in Eq.~\eqref{S:caseB1}. The second term vanishes for $i\notin Z_n$. For $i\in Z_n\cap B$, the operator $O_{Z_n}(U_i)$ may act on $C$, and we use Eq.~\eqref{S:left}, which holds for arbitrary supports:
\begin{align}
\nu\br{\tV^{(n)}O_{Z_n}(U_i)\hG_nX}&=\nu\br{V^{(n)}O_{Z_n}(U_i)\hG_nX}\le\nu_n\br{O_{Z_n}(U_i)\hG_nX} \notag\\
&\le d^{|Z_n|}\norm{O_{Z_n}(U_i)}\nu_n(\hG_nX)\le2d^{|Z_n|}\delta s\norm{h_n}\nu_{n-1}(X), \label{S:caseC2}
\end{align}
where $(V^{(n)}_B)^\dagger$ is absorbed from the left in the first equality; in the next inequality the supremum is taken over the gates at the positions $m>n$ only, with $\hG_n$ and $O_{Z_n}(U_i)$ fixed, so that the influence of $\tV^{(n)}$ is not neglected but contained in $\nu_n$. We thus obtain $\nu([\tV^{(n-1)},U_i]X)\le2(w_i^{(n)}+d^{|Z_n|}\delta s\norm{h_n}1_{i\in Z_n})\nu_{n-1}(X)$. Since $Z_n\cap C\neq\emptyset$ and the weights on $C$ are $1$, we have $\sum_{j\in Z_n}w_j^{(n)}\ge1$, and this weight is bounded from above by the common rule~\eqref{S:rec}.

\emph{Case $Z_n\cap A\neq\emptyset$.} The gate is not included in the subsequent circuit; $\cV^{(n-1)}=\cV^{(n)}$, $\tV^{(n-1)}=\tV^{(n)}$, and $\nu_{n-1}=\nu_n$ for the same sequence, and the weights need not be updated.

In all the three cases, Eq.~\eqref{S:wdef} holds at the step $n-1$, and the claim follows by induction from the terminal condition.
\end{proof}

\begin{figure}[htbp]
\centering
\begin{tikzpicture}[x=1cm,y=1cm,>=Stealth,font=\small]
\foreach \x/\reg in {1.14/A,4.89/B,8.64/C}{\node at (\x,3.58) {$\reg$};}
\foreach \y/\nlab in {0/{n-1},1.28/n,2.56/N}{
 \node[anchor=east] at (-.12,\y+.31) {$w^{(\nlab)}$};
 \foreach \i in {0,...,11}{
  \pgfmathsetmacro{\xx}{.80*\i+(\i>2?.13:0)+(\i>8?.13:0)}
  \pgfmathsetmacro{\tone}{\i<3?0:(\i>8?80:(\y>2?0:(\y>1?max(0,\i-6)*20:max(0,\i-5)*18)))}
  \filldraw[fill=kwred!\tone!white,draw=black!40] (\xx,\y) rectangle +(.73,.62);
  \ifnum\i<3 \node at (\xx+.365,\y+.31) {$0$};\fi
  \ifnum\i>8 \node[white] at (\xx+.365,\y+.31) {$1$};\fi
 }}
\foreach \i in {3,...,8}{\node at (.8*\i+.495,2.87) {$0$};}
\draw[thick,kwred,->] (10.22,2.87)--(10.22,.31) node[midway,right=3pt,black,align=left] {backward\\ update};
\end{tikzpicture}
\caption{Schematic of the backward update of the weights by Eq.~\eqref{S:rec}. The weights on $A$ are fixed to $0$ and those on $C$ to $1$, and only the weights on $B$ are updated; the shading indicates their size.}
\label{fig:backward}
\end{figure}
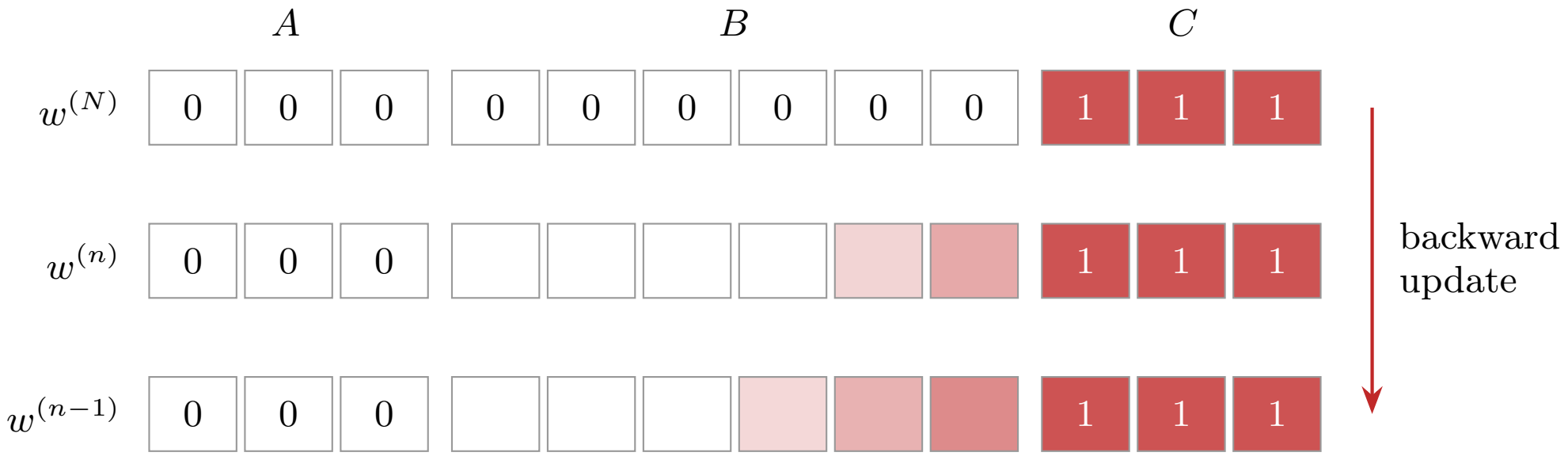

\begin{remark}
The recursion~\eqref{S:rec} is linear in the weights from the outset. The number of the single-site weights equals the number of the sites, and weights of several sites need not be tracked. Performing the update backward from the terminal condition~\eqref{S:wterm} gives the sequence $w^{(N)},\ldots,w^{(0)}$ (Fig.~\ref{fig:backward}). At this stage the weights on $B$ may exceed $1$.
\end{remark}

\subsection{From the weights to the factorization norm (forward)}

As step (5) of Sec.~\ref{sec:transport}, we now perform the actual updates~\eqref{S:upBC} and~\eqref{S:upA} for $n=1,\ldots,N$. The weights $w^{(n)}$ of all the steps are used, not only $w^{(0)}$.

\begin{prop}[Factorization norm of a finite circuit] \label{Sprop:cost}
Let $w_i^{(n)}$ be weights satisfying Eq.~\eqref{S:wdef} at every position of the cut, with the values $0$ on $A$ and $1$ on $C$. Then
\begin{align}
\log\nu(W^{(N)})\le2d^k\sum_{n:\,Z_n\cap A\neq\emptyset}\delta s\norm{h_n}\sum_{j\in Z_n\cap BC}w_j^{(n)}. \label{S:cost}
\end{align}
In particular, the weights of Proposition~\ref{Sprop:rec} can be used.
\end{prop}

\begin{proof}
We estimate the increase from $\nu_{n-1}(X^{(n-1)})$ to $\nu_n(X^{(n)})$.

\emph{Case $Z_n\subseteq BC$.} By Eq.~\eqref{S:upBC}, Lemma~\ref{Slem:aux}~(iii) and~(ii),
\begin{align}
\nu_n(X^{(n)})=\nu_n(G_nX^{(n-1)}G_n^\dagger)=\nu_n(G_nX^{(n-1)})\le\nu_{n-1}(X^{(n-1)}). \label{S:costBC}
\end{align}
What does not increase is the auxiliary norm $\nu_n(X^{(n)})$ including the subsequent circuit, and not necessarily $\nu(X^{(n)})$; Eq.~\eqref{S:costBC} holds because a gate that was contained in the subsequent circuit is moved to the executed part.

\emph{Case $Z_n\cap A\neq\emptyset$ and $Z_n\subseteq AB$.} Here $X^{(n)}=G_nX^{(n-1)}$ and $\nu_n=\nu_{n-1}$. For each sequence in $\cV^{(n)}$, with the actual gate $G_n$ fixed,
\begin{align}
\tV^{(n)}G_nX^{(n-1)}=G_n\tV^{(n)}X^{(n-1)}+[\tV^{(n)},G_n-1]X^{(n-1)}. \notag
\end{align}
In the first term, $G_n$ on $AB$ is absorbed from the left; in the second, Eq.~\eqref{S:multi} with $O_Z=G_n-1$ and Eq.~\eqref{S:gate} apply. With Eq.~\eqref{S:auxle},
\begin{align}
\nu(\tV^{(n)}G_nX^{(n-1)})\le\Bigl(1+2d^{|Z_n|}\delta s\norm{h_n}\sum_{j\in Z_n\cap B}w_j^{(n)}\Bigr)\nu_n(X^{(n-1)}). \notag
\end{align}
The right-hand side does not depend on the sequence, and the supremum over $\cV^{(n)}$ gives
\begin{align}
\nu_n(X^{(n)})\le\Bigl(1+2d^{|Z_n|}\delta s\norm{h_n}\sum_{j\in Z_n\cap B}w_j^{(n)}\Bigr)\nu_{n-1}(X^{(n-1)}). \label{S:costA}
\end{align}
The rate is bounded by the sum of the weights on $Z_n\cap B$; in particular, the auxiliary norm does not increase if $Z_n\subseteq A$.

\emph{Case $Z_n\cap A\neq\emptyset$ and $Z_n\cap C\neq\emptyset$.} Such gates appear, e.g., for long-range interactions. Since $G_n$ is not supported on $AB$, we expand $\tV^{(n)}G_nX^{(n-1)}=\tV^{(n)}X^{(n-1)}+\tV^{(n)}(G_n-1)X^{(n-1)}$ instead, and Eqs.~\eqref{S:auxle} and~\eqref{S:left} give
\begin{align}
\nu(\tV^{(n)}G_nX^{(n-1)})\le\nu_n(X^{(n-1)})+\nu_n\br{(G_n-1)X^{(n-1)}}\le\br{1+d^{|Z_n|}\delta s\norm{h_n}}\nu_n(X^{(n-1)}). \notag
\end{align}
Since the weights on $C$ are $1$, $\sum_{j\in Z_n\cap BC}w_j^{(n)}\ge1$. Together with Eq.~\eqref{S:costA}, every gate acting on $A$ satisfies
\begin{align}
\nu_n(X^{(n)})\le\Bigl(1+2d^{|Z_n|}\delta s\norm{h_n}\sum_{j\in Z_n\cap BC}w_j^{(n)}\Bigr)\nu_{n-1}(X^{(n-1)}). \label{S:costAC}
\end{align}

By Lemma~\ref{Slem:aux}~(iii) and Eq.~\eqref{S:nuX}, $\nu_0(X^{(0)})=1$ and $\nu_N(X^{(N)})=\nu(W^{(N)})$. Applying Eqs.~\eqref{S:costBC} and~\eqref{S:costAC} for $n=1,\ldots,N$, we obtain $\nu(W^{(N)})\le\prod_{n:Z_n\cap A\neq\emptyset}(1+2d^{|Z_n|}\delta s\norm{h_n}\sum_{j\in Z_n\cap BC}w_j^{(n)})$, and $2d^{|Z_n|}\le2d^k$ and $\log(1+x)\le x$ give Eq.~\eqref{S:cost}.
\end{proof}

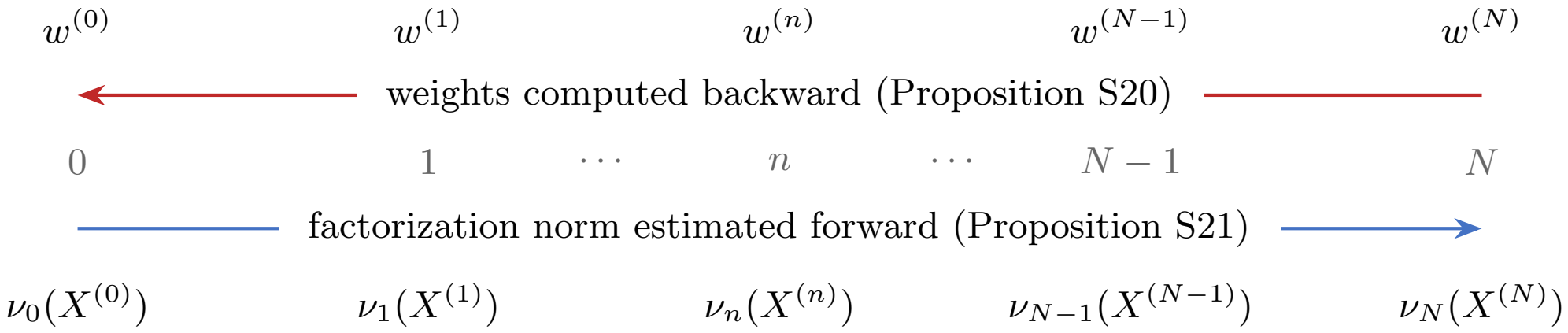
\begin{figure}[htbp]
\centering
\begin{tikzpicture}[x=1cm,y=1cm,>=Stealth,font=\small]
\foreach \x/\lab in {0/0,2.95/1,5.9/n,8.85/{N-1},11.8/N}{
 \node at (\x,1.15) {$w^{(\lab)}$};
 \node[black!60] at (\x,0) {$\lab$};
 \node at (\x,-1.20) {$\nu_{\lab}(X^{(\lab)})$};}
\foreach \x in {4.425,7.375}{\node[black!60] at (\x,0) {$\cdots$};}
\draw[kwred,thick,<-] (0,.56)--(11.8,.56);
\node[fill=white,inner xsep=7pt] at (5.9,.56) {weights computed backward (Proposition~\ref*{Sprop:rec})};
\draw[kwblue,thick,->] (0,-.56)--(11.8,-.56);
\node[fill=white,inner xsep=7pt] at (5.9,-.56) {factorization norm estimated forward (Proposition~\ref*{Sprop:cost})};
\end{tikzpicture}
\caption{Backward computation of the weights (Proposition~\ref{Sprop:rec}) and forward estimate of the factorization norm (Proposition~\ref{Sprop:cost}). The middle row shows the position $n$ of the cut; the estimate starts from $\nu_0(X^{(0)})=1$ and ends at $\nu_N(X^{(N)})=\nu(W^{(N)})$.}
\label{fig:directions}
\end{figure}

\begin{remark}
The weights are computed backward by Eq.~\eqref{S:rec}, and the factorization norm grows only at the positions of the gates acting on $A$ (Fig.~\ref{fig:directions}). The single product $XY$ is never decomposed again along the proof. The argument gives an upper bound on the factorization norm and is not a procedure that constructs a decomposition into operators on $AB$ and $BC$ with a small norm sum.
\end{remark}

\subsection{Continuous-time transport equation and truncation of the weights} \label{sec:cont}

Let $H(s)=\sum_{|Z|\le k}h_Z(s)$ be as in Theorem~\ref{Sthm:LR}, and let
\begin{align}
J_{ij}(s):=\sum_{Z\subseteq BC:\,Z\ni i,j}\norm{h_Z(s)}\qquad(i,j\in BC), \label{S:Jij}
\end{align}
so that Eq.~\eqref{S:weq} reads $dw_i/d\tau=2d^k\sum_{j\in BC}J_{ij}(T-\tau)w_j(\tau)$ for $i\in B$, including the diagonal elements of $J_{ij}$. This is the transport equation of particles emitted by the source $C$ (Table~\ref{tab:transport}). Since the weights on $C$ are fixed, Eq.~\eqref{S:weq} is a linear equation with a constant term on $B$, or a linear equation on $BC$ with the rows of $C$ set to zero.

\begin{prop}[Truncation of the weights] \label{Sprop:trunc}
A weight of $i\in B$ satisfying Eq.~\eqref{S:wdef} may be replaced by $\min\{1,w_i^{(n)}\}$ at each step. Moreover, Eq.~\eqref{S:wdef} is still satisfied if the update rule~\eqref{S:rec} is replaced, for $i\in B$ and $Z_n\subseteq BC$, by
\begin{align}
w_i^{(n-1)}=\min\brrr{1,\ w_i^{(n)}+2d^{|Z_n|}\,\delta s\norm{h_n}1_{i\in Z_n}\sum_{j\in Z_n}w_j^{(n)}}. \label{S:caprec}
\end{align}
\end{prop}

\begin{proof}
For every sequence in $\cV^{(n)}$, every unitary $U_i$ on a site $i$, and every operator $X$, the triangle inequality gives
\begin{align}
\nu\br{[\tV^{(n)},U_i]X}\le\nu(\tV^{(n)}U_iX)+\nu(U_i\tV^{(n)}X)\le\nu_n(U_iX)+\nu_n(X)=2\nu_n(X), \label{S:trivial}
\end{align}
where Eq.~\eqref{S:auxle}, the absorption of the single-site unitary at the left end, and Lemma~\ref{Slem:aux}~(i) are used. Hence $w_i^{(n)}=1$ is a valid weight at every step. The weights of Proposition~\ref{Sprop:rec} and the value $1$ guarantee Eq.~\eqref{S:wdef} independently, and the smaller one can be used at each site. With the update~\eqref{S:caprec}, the proof of Proposition~\ref{Sprop:rec} goes through unchanged, since it uses only Eq.~\eqref{S:wdef} at the step $n$; the other gates leave the weights unchanged, and the weights on $C$ stay at $1$. No operator has to be decomposed again. Using Eq.~\eqref{S:caprec} may give even smaller weights, which we do not need.
\end{proof}

\begin{proof}[Proof of Theorem~\ref{Sthm:LR}]
We approximate the evolution in each time interval $[s,s+\delta s]$ by the product of the local gates $e^{-i\delta s\,h_Z(s)}$; if the gate on $Z$ in this interval is the $n$th gate of the circuit, then $Z_n=Z$ and $h_n=h_Z(s)$. Consider the update~\eqref{S:rec} with $2d^{|Z_n|}$ replaced by $2d^k$. By the nonnegativity of the weights and the monotonicity of the update, the resulting weights bound the original discrete ones from above. For a gate on $Z\subseteq BC$, this update reads $w_i\mapsto w_i+2d^k\delta s\norm{h_Z(s)}1_{i\in Z}\sum_{j\in Z}w_j$ for $i\in B$, with the weights on $C$ kept at $1$. On a finite system, the product of all the updates in one time step consists of the sum of the first-order increments and a remainder of $\orderof{\delta s^2}$; since the norm of the update matrix of one time step is at most $1+\orderof{\delta s}$, the products up to a fixed $T$ are uniformly bounded and the accumulated remainder is $\orderof{\delta s}$. Under the piecewise continuity of $h_Z(s)$, these weights therefore converge to the solution of Eq.~\eqref{S:weq}, which is hence a comparison upper bound for the discrete weights in the continuum limit. We insert the weights into Eq.~\eqref{S:cost}, where each $\delta s\norm{h_n}$ is $\delta s\norm{h_Z(s)}$, replace each weight on $B$ by its minimum with $1$ according to Proposition~\ref{Sprop:trunc}, and take the limit of the product formula and of the Riemann sum. Since $\nu$ is continuous on a finite system (Lemma~\ref{Slem:cont}), we obtain Eq.~\eqref{S:LR}. Here $w_j(\tau)$ is still the solution of the linear equation~\eqref{S:weq}; the continuum limit of an equation with the truncation is not needed.
\end{proof}

\begin{remark}
Theorem~\ref{Sthm:LR} includes the gates acting directly on both $A$ and $C$. Only the weights near the gates acting on $A$ contribute to the right-hand side of Eq.~\eqref{S:LR}, i.e., it is the time integral of the particle density picked up at the positions of the terms acting on $A$. When $A$ is far from $C$, the decay of the weights of the Lieb-Robinson type is therefore directly reflected in the factorization norm. The local dimension $d$ and the size $k$ of the supports are assumed to be finite, and the optimality of the constants is not discussed.
\end{remark}

\subsection{Light cones} \label{sec:cones}

We apply Theorem~\ref{Sthm:LR} to several classes of interactions. The results of this subsection are not used in the proof of Theorem~\ref{Sthm:main}, which is based on the interaction graph (Sec.~\ref{sec:path}). Here ${\rm dist}$ is an arbitrary metric on $\Lam$.

\emph{Exponentially decaying interactions.} Let $J^{\rm all}_{ij}(s):=\sum_{Z\ni i,j}\norm{h_Z(s)}$ and assume, for some $\mu>0$,
\begin{align}
M_\mu:=\sup_{s,i}\sum_jJ^{\rm all}_{ij}(s)\,e^{\mu\,{\rm dist}(i,j)}<\infty,\qquad v_\mu:=2d^kM_\mu. \notag
\end{align}
The triangle inequality gives $\sum_{j\in BC}J_{ij}(s)e^{-\mu\,{\rm dist}(j,C)}\le e^{-\mu\,{\rm dist}(i,C)}\sum_jJ^{\rm all}_{ij}(s)e^{\mu\,{\rm dist}(i,j)}$, so that $e^{v_\mu\tau-\mu\,{\rm dist}(i,C)}$ is a supersolution of Eq.~\eqref{S:weq} that is at least $1$ on $C$. By the comparison for nonnegative matrices,
\begin{align}
w_i(\tau)\le e^{v_\mu\tau-\mu\,{\rm dist}(i,C)}, \label{S:cone}
\end{align}
i.e., the weights are confined to the light cone of $C$ with the velocity $v_\mu/\mu$. Since $\sum_{Z:Z\cap A\neq\emptyset}\norm{h_Z(s)}\sum_{j\in Z\cap BC}w_j(\tau)\le M_\mu e^{v_\mu\tau}\sum_{a\in A}e^{-\mu\,{\rm dist}(a,C)}$, Eq.~\eqref{S:LR} without the minimum gives
\begin{align}
\log\nu(W(T))\le\br{e^{v_\mu T}-1}\sum_{a\in A}e^{-\mu\,{\rm dist}(a,C)}. \label{S:expcone}
\end{align}

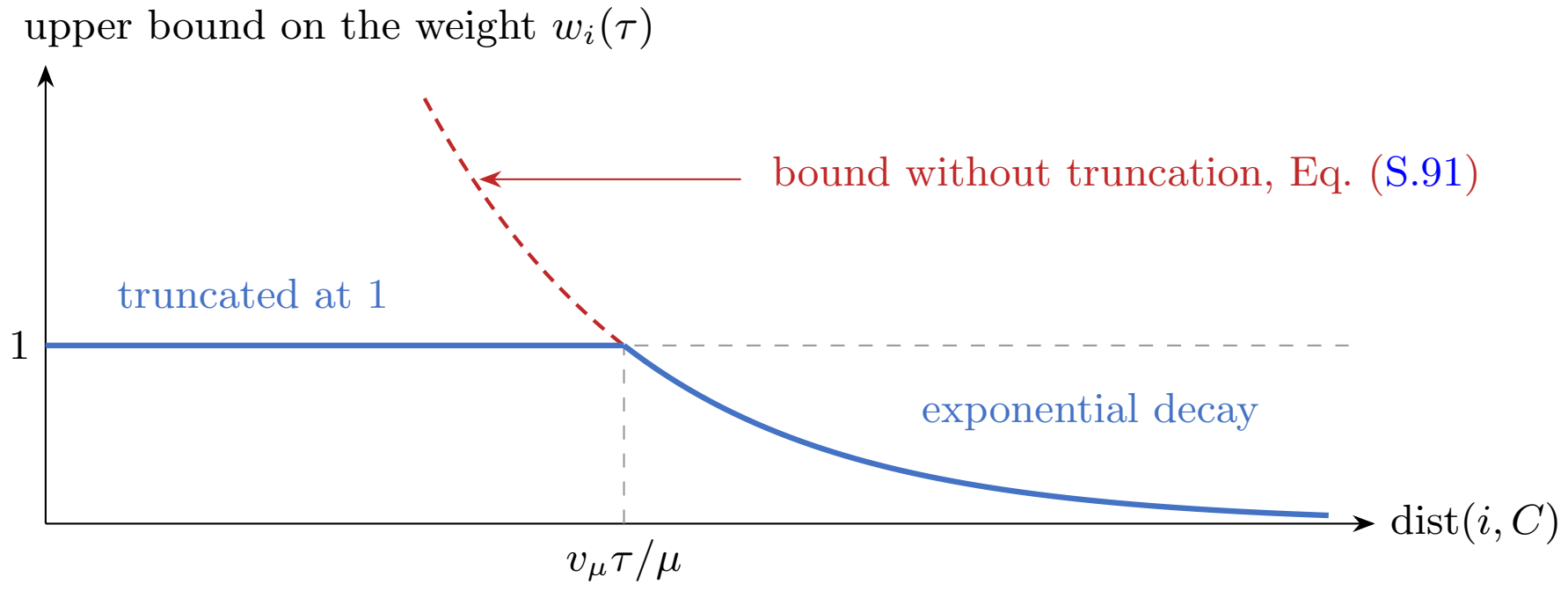
\begin{figure}[htbp]
\centering
\begin{tikzpicture}[x=1cm,y=1cm,>=Stealth,font=\small]
\draw[->] (0,0)--(10.0,0) node[right] {${\rm dist}(i,C)$};
\draw[->] (0,0)--(0,3.45) node[anchor=south west,xshift=-8pt] {upper bound on the weight $w_i(\tau)$};
\draw[dashed,black!40] (0,1.34)--(9.8,1.34);
\node[left] at (0,1.34) {$1$};
\draw[dashed,black!40] (4.35,0)--(4.35,1.34);
\node[below] at (4.35,0) {$v_\mu\tau/\mu$};
\draw[kwred,densely dashed,thick,domain=2.85:4.35,samples=45] plot (\x,{1.34*exp(-.58*(\x-4.35))});
\draw[kwblue,very thick] (0,1.34)--(4.35,1.34);
\draw[kwblue,very thick,domain=4.35:9.65,samples=65] plot (\x,{1.34*exp(-.58*(\x-4.35))});
\node[kwblue] at (1.56,1.73) {truncated at $1$};
\node[kwred,anchor=west] at (5.35,2.62) {bound without truncation, Eq.~\eqref{S:cone}};
\draw[kwred,->] (5.23,2.59)--(3.26,2.59);
\node[kwblue] at (7.86,.84) {exponential decay};
\end{tikzpicture}
\caption{Schematic of the upper bound $\min\{1,e^{v_\mu\tau-\mu\,{\rm dist}(i,C)}\}$ on the weights at a fixed $\tau$ (solid line). Outside the light cone, ${\rm dist}(i,C)>v_\mu\tau/\mu$, it decays exponentially; inside, the truncation (Proposition~\ref{Sprop:trunc}) replaces the exponentially growing bound~\eqref{S:cone} (dashed) by $1$. The figure does not mean that the actual weights reach $1$ inside the light cone.}
\label{fig:cap}
\end{figure}

\emph{Finite-range interactions.} Let the diameter of the support of every interaction term be at most $R_0$, let $\ell:={\rm dist}(A,C)$, $\partial_{R_0}A:=\{a\in A:{\rm dist}(a,BC)\le R_0\}$, and $g:=\sup_{s,i}\sum_{Z\ni i}\norm{h_Z(s)}$. If $Z\cap A\neq\emptyset$ and $j\in Z\cap BC$, then ${\rm dist}(j,C)\ge\ell-R_0$. With $|Z\cap BC|\le k$ and Eq.~\eqref{S:cone}, Eq.~\eqref{S:LR} gives
\begin{align}
\log\nu(W(T))\le2kd^kg\,|\partial_{R_0}A|\int_0^T\min\brrr{1,e^{v_\mu\tau-\mu(\ell-R_0)}}d\tau. \label{S:finiterange}
\end{align}
Outside the light cone, the bound on $\log\nu$ decays exponentially with a prefactor proportional to the size of the boundary rather than of the system; inside the light cone, the truncation removes the exponential growth in time (Fig.~\ref{fig:cap}).

\emph{Power-law decaying interactions.} On a $D$-dimensional lattice, assume $J^{\rm all}_{ij}(s)\le J_0(1+{\rm dist}(i,j))^{-\alpha}$ uniformly with $\alpha>D$. With $P_{ij}:=(1+{\rm dist}(i,j))^{-\alpha}$, there is a constant $c_\alpha$ independent of the system size such that $\sum_zP_{iz}P_{zj}\le c_\alpha P_{ij}$~\cite{Sref:HastingsKoma2006}; this follows since at least one of ${\rm dist}(i,z)$ and ${\rm dist}(z,j)$ is at least ${\rm dist}(i,j)/2$ and from the summability for $\alpha>D$. The solution of the linear equation in which the growth is allowed also in the rows of $C$ bounds the solution of Eq.~\eqref{S:weq} from above. Estimating the time-ordered expansion of this comparison equation, whose $m$th-order term is bounded by $(2d^kJ_0)^mc_\alpha^{m-1}P_{ij}\tau^m/m!$, we obtain with constants $c,c',v>0$ independent of the system size
\begin{align}
w_i(\tau)\le c\,e^{v\tau}\sum_{j\in C}(1+{\rm dist}(i,j))^{-\alpha},\qquad \log\nu(W(T))\le c'\br{e^{vT}-1}\sum_{a\in A,\,j\in C}(1+{\rm dist}(a,j))^{-\alpha}, \label{S:HK}
\end{align}
where the second inequality uses the convolution property once more. This is a bound of the Hastings-Koma type~\cite{Sref:HastingsKoma2006}, with a light cone that is logarithmic in the distance. It is far weaker than the optimal light cones for long-range interactions~\cite{Sref:KuwaharaSaito2020,Sref:Tran2021}, and a sharper analysis of the weights for long-range interactions is left open.

\subsection{Path expansion on the interaction graph} \label{sec:path}

In this subsection we prove Lemma~\ref{Slem:path}, which we recall: for $2\le R<\infty$ and $g_{\partial A}\le g_{\partial C}$,
\begin{align}
\log\nu\br{e^{-it\beta H}}\le K\beta g_{\partial A}\int_0^{|t|}\min\brrr{1,\ \sum_{\ell\ge R-1}\frac{(K\beta gu)^\ell}{\ell!}}du. \tag{\ref*{S:path}}
\end{align}
The bound~\eqref{S:expcone} for exponentially decaying interactions gives the usual light cone. However, $e^{v_\mu T}-1$ is of the first order at $T=0$, and inserting it into Eq.~\eqref{S:red} would produce a divergence $1/|t|$ at the origin. We therefore return to the linear equation~\eqref{S:weq} for the time-independent Hamiltonian and count the number of interactions that are necessary to connect $C$ with the boundary of $A$.

\begin{proof}[Proof of Lemma~\ref{Slem:path}]
\emph{Positive and negative times.} For real $t$, let $T:=\beta|t|$. Evolving by $H$ for $t>0$ and by $-H$ for $t<0$ during the time $T$, the time-evolution operator is $e^{-it\beta H}$ in both cases. Only the norms of the terms enter Eqs.~\eqref{S:weq} and~\eqref{S:LR}, so that the same bound applies to both signs. Moreover, since $R\ge2$, the terms acting on $A$ do not act on $C$; in Eq.~\eqref{S:LR} we may put $Z\cap BC=Z\cap B$, and the terms with $Z\subseteq A$ do not contribute. Hence
\begin{align}
\log\nu\br{e^{-it\beta H}}\le2d^k\int_0^{\beta|t|}d\tau\sum_{Z:\,Z\cap A\neq\emptyset,\,Z\cap B\neq\emptyset}\norm{h_Z}\sum_{j\in Z\cap B}\min\{1,w_j(\tau)\}. \label{S:path1}
\end{align}

\emph{Matrix exponential.} For time-independent $H$, we write Eq.~\eqref{S:weq} as a linear equation on $B\cup C$,
\begin{align}
\frac{dw}{d\tau}=Mw,\qquad w(0)=1_C,\qquad M_{ij}:=\begin{cases}2d^k\sum_{Z\subseteq BC:\,Z\ni i,j}\norm{h_Z}, & i\in B,\\ 0, & i\in C,\end{cases} \label{S:M}
\end{align}
where $1_C$ is the indicator vector of $C$ and the rows of $C$ are zero in order to keep the weights on $C$ at $1$. The matrix $M$ is nonnegative, and its row sums satisfy
\begin{align}
\sum_{j\in BC}M_{ij}\le2d^k\sum_{Z\ni i}|Z|\norm{h_Z}\le2kd^kg=Kg. \label{S:rowsum}
\end{align}
Therefore,
\begin{align}
w_j(\tau)=\br{e^{\tau M}1_C}_j=\sum_{\ell\ge0}\frac{\tau^\ell}{\ell!}\br{M^\ell1_C}_j,\qquad \br{M^\ell1_C}_j=\sum_{i_1,\ldots,i_\ell\in BC}M_{ji_1}M_{i_1i_2}\cdots M_{i_{\ell-1}i_\ell}1_{i_\ell\in C}. \label{S:paths}
\end{align}
A factor $M_{i_{m-1}i_m}$ is nonzero only if the two sites coincide or are adjacent in the interaction graph. Hence the coefficient $(M^\ell1_C)_j$ is nonzero only if $C$ can be reached from $j$ within $\ell$ steps.

\emph{Weights at the boundary sites.} In Eq.~\eqref{S:path1}, let $j\in Z\cap B$ and choose $a\in Z\cap A$ with $h_Z\neq0$. The sites $a$ and $j$ belong to the same nonzero interaction term and are adjacent, so that $R\le d_{a,C}\le1+d_{j,C}$, i.e., $d_{j,C}\ge R-1$. Hence all the terms with $\ell\le R-2$ in Eq.~\eqref{S:paths} vanish. By the nonnegativity and Eq.~\eqref{S:rowsum} used $\ell$ times, $(M^\ell1_C)_j\le(Kg)^\ell$. We obtain
\begin{align}
w_j(\tau)\le\sum_{\ell\ge R-1}\frac{(Kg\tau)^\ell}{\ell!}\qquad(j\in Z\cap B,\ Z\cap A\neq\emptyset,\ h_Z\neq0). \label{S:wbound}
\end{align}
Equation~\eqref{S:wbound} is needed only at the sites on which the boundary terms of $A$ act; the same distance is not imposed on the sites near $C$.

\emph{Conclusion.} Inserting Eq.~\eqref{S:wbound} into Eq.~\eqref{S:path1} and using $|Z\cap B|\le k$,
\begin{align}
\log\nu\br{e^{-it\beta H}}&\le2kd^k\sum_{Z:\,Z\cap A\neq\emptyset,\,Z\cap B\neq\emptyset}\norm{h_Z}\int_0^{\beta|t|}\min\brrr{1,\sum_{\ell\ge R-1}\frac{(Kg\tau)^\ell}{\ell!}}d\tau \notag\\
&=Kg_{\partial A}\int_0^{\beta|t|}\min\brrr{1,\sum_{\ell\ge R-1}\frac{(Kg\tau)^\ell}{\ell!}}d\tau, \notag
\end{align}
where the sum over the boundary terms equals $g_{\partial A}$ because $R\ge2$. The change of the variable $\tau=\beta u$ gives Eq.~\eqref{S:path}.
\end{proof}

In Eq.~\eqref{S:path}, the weights involve $R-1$ time integrals, and one more integral returns them to the factorization norm on the side of $A$; this gives the order $|t|^R$ at the origin.

\begin{remark}
(Three sites.) If each region consists of one site, $H=h_{AB}+h_{BC}$, and $k=2$, Eq.~\eqref{S:weq} is $dw_B/d\tau=2d^2\norm{h_{BC}}(w_B+1)$, i.e., $w_B(\tau)=e^{2d^2\norm{h_{BC}}\tau}-1$, and for $T\to+0$
\begin{align}
\log\nu\br{e^{-iTH}}\le2d^2\norm{h_{AB}}\int_0^Tw_B(\tau)d\tau=2d^4\norm{h_{AB}}\norm{h_{BC}}T^2+\orderof{T^3}. \notag
\end{align}
The term on $AB$ meets the weight generated by the term on $BC$, and the bound starts at the second order in $T$.
\end{remark}

\section{Relation to the free-energy variational principle and the two end points} \label{sec:free}

In this section, we describe what the estimate of the CMI looks at in the language of the free-energy variational principle, and we compare the two end points of the analytic function $F$. The Gibbs state $\rho$ minimizes the free energy $F_\beta(\sigma)=\tr(H\sigma)-\beta^{-1}S(\sigma)$, and $F_\beta(\rho)=-\beta^{-1}\log Z_\beta$. For any state $\sigma$, the strong subadditivity~\cite{Sref:LiebRuskai1973}
\begin{align}
S(\sigma)\le S(\sigma_{AB})+S(\sigma_{BC})-S(\sigma_B) \label{S:SSA}
\end{align}
allows us to replace the entropy of the whole system by the right-hand side. Varying over pairs of reduced density matrices that are consistent on $B$, instead of over global states, we obtain a lower bound on the free energy. This is the Markov entropy decomposition~\cite{Sref:PoulinHastings2011} applied to three regions. As we show below, the derivative at the right end point, $-F'(1)$, equals $\beta$ times the error of the free energy caused by this relaxation, and the error for the reduced density matrices of the Gibbs state is exactly $\beta^{-1}\cI_\rho(A:C|B)$ [Eq.~\eqref{S:Fgibbs}]. That is, the estimate of the CMI can be regarded as an estimate of how well the relaxed free energy approximates the true free energy. Moreover, the error of the relaxation with the infimum over the consistent pairs obeys the same bound as the main theorem (Proposition~\ref{Sprop:free}).

\begin{prop}[Relaxation of the free energy] \label{Sprop:free}
Let $R\ge2$, and let $F_\beta(\sigma):=\tr(H\sigma)-\beta^{-1}S(\sigma)$. For density matrices $\omega_{AB}$ on $AB$ and $\omega_{BC}$ on $BC$ with a common marginal $\omega_B:=\tr_A(\omega_{AB})=\tr_C(\omega_{BC})$, let
\begin{align}
\tilde F_\beta(\omega_{AB},\omega_{BC}):=\tr(H_{AB}\omega_{AB})+\tr(H_{BC}\omega_{BC})-\beta^{-1}\brr{S(\omega_{AB})+S(\omega_{BC})-S(\omega_B)}. \label{S:Ftilde}
\end{align}
Then
\begin{align}
\cI_{\rhob}(A:C|B)\le\beta\brr{F_\beta(\rhob)-\inf_{\omega_{AB},\omega_{BC}}\tilde F_\beta(\omega_{AB},\omega_{BC})}\le2K\beta\Jb\exp\br{-\frac{\pi R}{12(1+K\beta g)}}, \label{S:free}
\end{align}
where the infimum is over all the pairs with a common marginal on $B$; the pair need not be the marginals of a state on $\Lam$.
\end{prop}

\subsection{Proof of Proposition~\ref{Sprop:free}}

Let $R\ge2$.

\emph{Arbitrary pairs of reduced density matrices.} Let $\omega_{AB}$ and $\omega_{BC}$ be positive definite density matrices with $\tr_A(\omega_{AB})=\tr_C(\omega_{BC})=\omega_B$; they need not be the reduced density matrices of a state on $\Lam$. Replacing only the first three factors of Eq.~\eqref{S:F}, we consider
\begin{align}
F_\omega(z):=\tr\br{\omega_{AB}^{z}\,\omega_B^{-z}\,\omega_{BC}^{z}\,\rho^{1-z}}, \label{S:Fomega}
\end{align}
where the last factor is that of the physical Gibbs state. As in Eq.~\eqref{S:margOmega}, the operator $\Omega_\omega:=\omega_{AB}\omega_B^{-1}\omega_{BC}$ satisfies $\tr_C(\Omega_\omega)=\omega_{AB}$ and $\tr_A(\Omega_\omega)=\omega_{BC}$. Hence $F_\omega(0)=F_\omega(1)=1$, and the computation of Lemma~\ref{Slem:deriv} at the right end point gives
\begin{align}
-F_\omega'(1)&=S(\omega_{AB})+S(\omega_{BC})-S(\omega_B)-\beta\,\tr(H_{AB}\omega_{AB})-\beta\,\tr(H_{BC}\omega_{BC})-\log Z_\beta \notag\\
&=\beta\brr{F_\beta(\rho)-\tilde F_\beta(\omega_{AB},\omega_{BC})}, \label{S:Fomegap}
\end{align}
with $F_\beta(\rho)=-\beta^{-1}\log Z_\beta$ and the relaxed free energy~\eqref{S:Ftilde}. The value of $\tilde F_\beta$ does not depend on whether the terms inside $B$ are included in $H_{AB}$ or in $H_{BC}$, by the consistency on $B$. For the reduced density matrices of the Gibbs state,
\begin{align}
\beta\brr{F_\beta(\rho)-\tilde F_\beta(\rho_{AB},\rho_{BC})}=\cI_\rho(A:C|B), \label{S:Fgibbs}
\end{align}
which is the first inequality in Eq.~\eqref{S:free}. By Eq.~\eqref{S:SSA}, $\tilde F_\beta(\sigma_{AB},\sigma_{BC})\le F_\beta(\sigma)$ for every state $\sigma$, and minimizing over $\sigma$ gives $\inf_{\omega_{AB},\omega_{BC}}\tilde F_\beta(\omega_{AB},\omega_{BC})\le F_\beta(\rho)$; i.e., the infimum of $\tilde F_\beta$ is a lower bound on the free energy.

\emph{Uniform bound.} On the left boundary, $F_\omega(it)$ is still the expectation value of a product of unitaries in $\rho$, and $|F_\omega(it)|\le1$. On the right boundary, both $\tr_A(\omega_{AB})=\omega_B$ and $\tr_C(\omega_{BC})=\omega_B$ hold, which is all that is used in Lemmas~\ref{Slem:HS} and~\ref{Slem:gen}; hence $|F_\omega(1+it)|\le\nu(e^{-it\beta H})$ as in Proposition~\ref{Sprop:right}. The proof of Proposition~\ref{Sprop:logP} uses the derivative at the right end point only, and $F_\omega'(0)=F_\omega'(1)$ is not needed. Since the right-hand side of Eq.~\eqref{S:Fomegap} is real, the same argument gives
\begin{align}
\beta\brr{F_\beta(\rho)-\tilde F_\beta(\omega_{AB},\omega_{BC})}\le\frac{\pi}{4}\int_{-\infty}^\infty\frac{\log\nu\br{e^{-it\beta H}}}{\sinh^2(\pi t/2)}\,dt. \label{S:freered}
\end{align}
The right-hand side does not depend on $\omega$. Pairs that are not positive definite are approximated by mixing each reduced density matrix with the maximally mixed state with the same weight, which preserves the consistency; since the entropy is continuous in finite dimensions, all the pairs are included.

\emph{Distance-independent bound and exponential decay.} The estimate of the time integral in the proof of Theorem~\ref{Sthm:main} (Sec.~\ref{sec:proof}) applies to Eq.~\eqref{S:freered}. It remains to find the counterpart of the area law~\eqref{S:area}, which is used at short distances. Let $g_{\partial A}\le g_{\partial C}$ and $\sigma:=\omega_A\otimes\omega_{BC}$ with $\omega_A:=\tr_B(\omega_{AB})$. Subtracting Eq.~\eqref{S:Ftilde} from the Gibbs variational principle $F_\beta(\rho)\le\tr(H\sigma)-\beta^{-1}S(\sigma)$, the energy of $BC$ cancels and
\begin{align}
\beta\brr{F_\beta(\rho)-\tilde F_\beta(\omega_{AB},\omega_{BC})}\le\beta\,\tr\brr{H_{AB}(\omega_A\otimes\omega_B-\omega_{AB})}-\cI_\omega(A:B)\le2\beta g_{\partial A}, \notag
\end{align}
where the expectation values of the terms inside $A$ do not change and $\cI_\omega(A:B)\ge0$. Combining it with the short- and long-time estimates applied to Eq.~\eqref{S:freered} proves the second inequality in Eq.~\eqref{S:free}.

\subsection{Comparison of the two end points} \label{sec:leftright}

The proof uses the neighborhood of $z=1$. We examine what would have to be estimated if one started from $z=0$. By Lemma~\ref{Slem:deriv},
\begin{align}
\cI_\rho(A:C|B)=-\lim_{\epsilon\to+0}\frac{\log|F(\epsilon)|}{\epsilon}=\lim_{\epsilon\to+0}\frac{\log|F(1-\epsilon)|}{\epsilon}. \notag
\end{align}
To show $\cI_\rho(A:C|B)\le L$, a \emph{lower} bound $|F(\epsilon)|\ge e^{-\epsilon L}$ is needed at the left end point, whereas an \emph{upper} bound $|F(1-\epsilon)|\le e^{\epsilon L}$ suffices at the right one. Exchanging $\epsilon$ and $1-\epsilon$ in Eq.~\eqref{S:PoissonF} and proceeding as in Lemma~\ref{Slem:realtime}, we obtain
\begin{align}
\cI_\rho(A:C|B)=\frac{\pi}{4}\int_{-\infty}^\infty\frac{1-{\rm Re}\,F(it)}{\sinh^2(\pi t/2)}\,dt+\frac{\pi}{4}\int_{-\infty}^\infty\frac{1-{\rm Re}\,F(1+it)}{\cosh^2(\pi t/2)}\,dt, \label{S:leftrep}
\end{align}
which holds for any positive definite state. In Eq.~\eqref{S:realtime} the first term is nonpositive by $|F(it)|\le1$ and can be dropped; in Eq.~\eqref{S:leftrep} the first term is nonnegative and its magnitude must be estimated, and the second term requires a lower bound on the real part, which $|F(1+it)|\le\nu(e^{-it\beta H})$ does not provide. With the unitary $U(t):=\rho_{AB}^{it}\rho_B^{-it}\rho_{BC}^{it}\rho^{-it}$, we have $F(it)=\tr[\rho U(t)]$ and $2[1-{\rm Re}\,F(it)]=\nnorm{(U(t)-1)\rho^{1/2}}_2^2$, so that the first term of Eq.~\eqref{S:leftrep} is
\begin{align}
\frac{\pi}{8}\int_{-\infty}^\infty\frac{\nnorm{(\rho_{AB}^{it}\rho_B^{-it}\rho_{BC}^{it}-\rho^{it})\rho^{1/2}}_2^2}{\sinh^2(\pi t/2)}\,dt. \notag
\end{align}
Starting from the left end point, one thus faces the difference between the product of the modular flows of the subsystems and the physical real-time evolution, measured in the Hilbert-Schmidt norm weighted by the state, and the second term has to be estimated separately.

\emph{Relation to the logarithmic estimate.} At the left end point, an upper bound on the CMI requires a lower bound on $\log|F(\epsilon)|$, whereas the subharmonicity, i.e., Hirschman's inequality~\cite{Sref:Hirschman1952}, directly gives an upper bound. Indeed, Lemma~\ref{Slem:subh} applied to $u_\delta$ of Eq.~\eqref{S:udelta} at the point $(\epsilon,0)$, with the term of the left boundary dropped by $|F(it)|\le1$, gives in the limit $\delta\to+0$
\begin{align}
\log|F(\epsilon)|\le\int_{-\infty}^\infty P_\epsilon(t)\log|F(1+it)|\,dt. \label{S:Bupper}
\end{align}
Since $\log|F(\epsilon)|=-\epsilon\,\cI_\rho(A:C|B)+\orderof{\epsilon^2}$, dividing by $\epsilon$ and letting $\epsilon\to+0$, we obtain
\begin{align}
\cI_\rho(A:C|B)\ge-\frac{\pi}{4}\int_{-\infty}^\infty\frac{\log|F(1+it)|}{\cosh^2(\pi t/2)}\,dt. \label{S:Blower}
\end{align}
That is, the left end point is suited to lower bounds on the CMI. The kernel $\pi/[4\cosh^2(\pi t/2)]=\pi/[2(1+\cosh\pi t)]$ in Eq.~\eqref{S:Blower} is the same as the one in the lower bound on the CMI by the rotated Petz recovery map~\cite{Sref:Junge2018}. An upper bound on the CMI from the left end point would require a separate lower bound on $\log|F(\epsilon)|$ that takes the possible zeros of $F$ into account. Moving to the right end point by $F'(0)=F'(1)$, the required estimate turns into an upper bound on the factorization norm of the physical time evolution.

\setcounter{eqsave}{\value{equation}}
\appendix
\renewcommand{\thesection}{S.\Alph{section}}
\renewcommand{\theHsection}{S.\Alph{section}}
\section{Auxiliary results} \label{sec:aux}
\setcounter{equation}{\value{eqsave}}
\renewcommand{\theequation}{S.\arabic{equation}}
\renewcommand{\theHequation}{S.\arabic{equation}}

\subsection{Expansion of local operators in product unitaries}

\begin{lemma} \label{Slem:weyl}
Every operator $O_Z$ supported on $Z\subseteq\Lam$ is expanded in product unitaries $Q_\alpha$ on $Z$ as
\begin{align}
O_Z=\sum_\alpha c_\alpha Q_\alpha,\qquad \sum_\alpha|c_\alpha|\le d^{|Z|}\norm{O_Z}. \label{S:weyl}
\end{align}
\end{lemma}

\begin{proof}
Taking the Weyl unitaries of the shift and the phase as a basis on each site, we obtain $\mathcal{D}_Z^2$ product unitaries $Q_\alpha$ on $Z$, where $\mathcal{D}_Z\le d^{|Z|}$ is the dimension of the Hilbert space of $Z$. They are orthogonal with respect to the normalized trace, so that $O_Z=\sum_\alpha c_\alpha Q_\alpha$ satisfies $\sum_\alpha|c_\alpha|^2=\mathcal{D}_Z^{-1}\tr_Z(O_Z^\dagger O_Z)\le\norm{O_Z}^2$. The Cauchy-Schwarz inequality gives $\sum_\alpha|c_\alpha|\le\mathcal{D}_Z(\sum_\alpha|c_\alpha|^2)^{1/2}\le d^{|Z|}\norm{O_Z}$.
\end{proof}

The factor $d^{|Z|}$ is a local constant that does not depend on the size of the whole system.

\subsection{Counterexample to \texorpdfstring{$\nu(OX)\le\norm{O}\nu(X)$}{nu(OX) <= ||O|| nu(X)}} \label{sec:counter}

For an operator $O_{AB}$ on $AB$, $\nu(O_{AB}X)\le\norm{O_{AB}}\nu(X)$ holds, since $O_{AB}$ is absorbed into the left factor of each product in a decomposition of $X$. We show that $\nu(OX)\le\norm{O}\nu(X)$ does not hold for a general operator $O$, already for $O$ on $BC$; this is the reason why the estimates of Sec.~\ref{sec:LR} include the input $X$. Let $A$, $B$, and $C$ be blocks of the same dimension $\mathcal{D}$, and let $S_{AB}$, $S_{BC}$, and $S_{AC}$ be the swap operators between the blocks. For $X=S_{AB}$ and $O=\delta S_{BC}$ with $\delta>0$, we have $\nu(X)=1$ and $\norm{O}=\delta$, whereas Eq.~\eqref{S:inv} gives
\begin{align}
\nu(OX)=\delta\,\nu(S_{BC}S_{AB})=\delta\,\nu(S_{AB}S_{BC}S_{AB})=\delta\,\nu(S_{AC}). \notag
\end{align}
Consider the linear functional $\Phi(T):=\mathcal{D}^{-2}\tr(S_{AC}T)$. For $X_{AB}$ on $AB$ and $Y_{BC}$ on $BC$, let $\hat Y_{AB}$ be the operator $Y_{BC}$ with $C$ read as $A$; the contraction of the matrix elements gives $\Phi(X_{AB}Y_{BC})=\mathcal{D}^{-2}\tr_{AB}(X_{AB}\hat Y_{AB})$ and hence $|\Phi(X_{AB}Y_{BC})|\le\norm{X_{AB}}\norm{Y_{BC}}$. Summing over a decomposition and taking the infimum, $|\Phi(T)|\le\nu(T)$. Since $\Phi(S_{AC})=\mathcal{D}$,
\begin{align}
\nu(OX)\ge\delta\mathcal{D}=\mathcal{D}\norm{O}\nu(X). \notag
\end{align}

\subsection{Continuity of the factorization norm on finite systems}

The following lemma is used for the finiteness of the supremum defining $\nu_n$ (Sec.~\ref{sec:auxnorm}), in the proof of Theorem~\ref{Sthm:red} (the $\orderof{t^2}$ estimate near the origin, and the boundedness and continuity of $\log\nu(e^{-it\beta H})$), and in the proof of Theorem~\ref{Sthm:LR} (the continuity of $\nu$ in the continuum limit). In none of these does the dependence of the constant on the system size remain in the final estimates. Section~\ref{sec:HHKL} cites it to point out that this constant depends on the system size.

\begin{lemma} \label{Slem:cont}
For every operator $X$ on $\Lam$,
\begin{align}
\norm{X}\le\nu(X)\le d^{2|C|}\norm{X}. \label{S:cont}
\end{align}
Moreover, $\nu$ is a norm and $|\nu(X)-\nu(Y)|\le d^{2|C|}\norm{X-Y}$.
\end{lemma}

\begin{proof}
The left inequality follows from the triangle inequality. Every operator is expanded in the matrix units on $C$ as $X=\sum_{p,q}X_{pq}\otimes|p\rangle\langle q|_C$ with $X_{pq}$ on $AB$ and $\norm{X_{pq}}\le\norm{X}$, and the number of the terms is at most $d^{2|C|}$, which gives the right inequality by Eq.~\eqref{S:nu}. Concatenating decompositions shows the triangle inequality for $\nu$, and the homogeneity is clear from the definition; hence $\nu$ is a norm, and $|\nu(X)-\nu(Y)|\le\nu(X-Y)\le d^{2|C|}\norm{X-Y}$.
\end{proof}

In the limit of the product formula, the values of $\nu$ converge, and since $\nu\ge1$ for unitaries, the logarithm is continuous as well. The constant depending on the system size is used only for the continuity and never enters the estimates of the Lieb-Robinson type.

\subsection{Harmonic and subharmonic functions on the strip} \label{sec:poissonkernel}

In this subsection we construct the Fourier formula~\eqref{S:Fourier} of Lemma~\ref{Slem:Poisson} from harmonic functions on the strip and prove Proposition~\ref{Sprop:logP}. Let $\mathcal{S}:=\{x+it:0<x<1,\ t\in\mathbb{R}\}$, let $\bar{\mathcal{S}}$ be its closure, and let $\Delta:=\partial_x^2+\partial_t^2$.

\emph{Poisson kernel of the strip.} The map $z\mapsto e^{i\pi z}$ maps $\mathcal{S}$ conformally onto the upper half plane. The point $x\in(0,1)$ on the real axis is mapped to $e^{i\pi x}$, the point $1+it$ on the right boundary to the point $y=-e^{-\pi t}$ on the negative real axis, and the point $it$ on the left boundary to the point $y=e^{-\pi t}$ on the positive real axis. Writing the Poisson kernel $\pi^{-1}{\rm Im}\,w/|y-w|^2$ of the upper half plane with $w=e^{i\pi x}$ in terms of the variable $t$ of the right boundary, we find, by $|dy|=\pi e^{-\pi t}dt$,
\begin{align}
\frac{\sin(\pi x)\,|dy|}{\pi|y-e^{i\pi x}|^2}=\frac{\sin(\pi x)e^{-\pi t}}{e^{-2\pi t}+2e^{-\pi t}\cos(\pi x)+1}\,dt=P_x(t)\,dt. \label{S:kernelcheck}
\end{align}
For the point $y=e^{-\pi t}$ on the left boundary, the sign of $\cos(\pi x)$ changes, and the kernel is $P_{1-x}(t)$. Since the strip is invariant under translations in the $t$ direction, for bounded and continuous boundary values $f_0$ (left) and $f_1$ (right),
\begin{align}
v(x,t):=\int_{-\infty}^\infty P_{1-x}(t-y)f_0(y)\,dy+\int_{-\infty}^\infty P_x(t-y)f_1(y)\,dy \label{S:poissonint}
\end{align}
is a bounded harmonic function on the strip that attains $f_0$ and $f_1$ continuously on the boundaries.

\emph{Maximum principle on the strip.} Since the strip is unbounded, the maximum principle is used in the following form.

\begin{lemma}[Comparison with the harmonic majorant] \label{Slem:subh}
Let $u$ be a bounded continuous function on $\bar{\mathcal{S}}$ that is twice continuously differentiable and satisfies $\Delta u\ge0$ in $\mathcal{S}$, and let $v$ be the function~\eqref{S:poissonint} with the boundary values $f_0(t)=u(0,t)$ and $f_1(t)=u(1,t)$. Then $u\le v$ on $\bar{\mathcal{S}}$.
\end{lemma}

\begin{proof}
The function $u-v$ is bounded, vanishes on both boundaries, and satisfies $\Delta(u-v)\ge0$ in $\mathcal{S}$. For $\eta>0$, let
\begin{align}
\psi_\eta(x,t):=u(x,t)-v(x,t)-\eta\cos\brr{\pi(x-1/2)/2}\cosh(\pi t/2). \notag
\end{align}
The last term is harmonic, and the cosine is at least $\cos(\pi/4)>0$ for $0\le x\le1$. Since $u-v$ is bounded, $\psi_\eta\le0$ on the entire boundary of the rectangle $[0,1]\times[-L,L]$ for sufficiently large $L$. As $\psi_\eta$ is subharmonic, the maximum principle gives $\psi_\eta\le0$ inside the rectangle, and the claim follows from $L\to\infty$ and $\eta\to+0$.
\end{proof}

Applying Lemma~\ref{Slem:subh} to $\pm(v-v')$ for two bounded harmonic functions $v$ and $v'$ that are continuous on $\bar{\mathcal{S}}$ and have the same boundary values, we find $v=v'$. Hence, Eq.~\eqref{S:poissonint} is the unique bounded harmonic function on the strip with the given boundary values. For instance, the harmonic function $v=x$ with the boundary values $0$ (left) and $1$ (right) gives $\int P_x(t)dt=x$.

\emph{Fourier transform of the exponential.} For real $\omega\neq0$, consider
\begin{align}
v(x,t):=e^{it\omega}\frac{\sinh(x\omega)}{\sinh\omega}. \notag
\end{align}
Since $(\partial_x^2+\partial_t^2)v=(\omega^2-\omega^2)v=0$, the function $v$ is harmonic, and $|v|\le1$ on $0\le x\le1$ by $|\sinh(x\omega)|\le|\sinh\omega|$. The boundary values of $v$ are $0$ on the left and $e^{it\omega}$ on the right, so that, by the uniqueness, $v$ is given by Eq.~\eqref{S:poissonint} with $f_0=0$ and $f_1(y)=e^{iy\omega}$. Setting $t=0$ and using that $P_x$ is even, we obtain Eq.~\eqref{S:Fourier}. The case $\omega=0$ corresponds to $\int P_x(t)dt=x$ shown above.

\emph{Proof of the logarithmic Poisson estimate.} We now prove Proposition~\ref{Sprop:logP}. The function $\log|F|$ is singular at the zeros of $F$, which we do not locate. For $\delta>0$, we consider instead
\begin{align}
u_\delta(x,t):=\frac12\log\frac{|F(x+it)|^2+\delta}{1+\delta}, \label{S:udelta}
\end{align}
where the denominator is chosen such that $u_\delta(1,0)=0$. Since $F$ is entire and bounded on $\bar{\mathcal{S}}$ by Eq.~\eqref{S:spec}, $u_\delta$ is smooth and bounded on $\bar{\mathcal{S}}$. Since $F$ is holomorphic, $\Delta|F|^2=4|F'|^2$ and $|\nabla|F|^2|^2=4|F|^2|F'|^2$, and hence
\begin{align}
\Delta u_\delta=\frac12\brr{\frac{\Delta|F|^2}{|F|^2+\delta}-\frac{|\nabla|F|^2|^2}{(|F|^2+\delta)^2}}=\frac{2\delta|F'(x+it)|^2}{(|F(x+it)|^2+\delta)^2}\ge0, \label{S:subh}
\end{align}
i.e., $u_\delta$ is subharmonic, whatever the zeros of $F$ are.

\begin{proof}[Proof of Proposition~\ref{Sprop:logP}]
By $|F(it)|\le1$ (Lemma~\ref{Slem:realtime}), $|F(1+it)|\le e^{m(t)}$, and $e^{2m(t)}\ge1$, the boundary values satisfy
\begin{align}
u_\delta(0,t)\le0,\qquad u_\delta(1,t)\le\frac12\log\frac{e^{2m(t)}+\delta}{1+\delta}\le m(t). \notag
\end{align}
Lemma~\ref{Slem:subh} at $(x,t)=(1-\epsilon,0)$, applied to $u=u_\delta$, where the nonpositive term of the left boundary in Eq.~\eqref{S:poissonint} is dropped and $P_{1-\epsilon}$ is even, gives $u_\delta(1-\epsilon,0)\le\int P_{1-\epsilon}(t)m(t)dt$. For the left-hand side, Eq.~\eqref{S:Feps} yields $|F(1-\epsilon)|^2=1+2\epsilon\,\cI_\rho(A:C|B)+\orderof{\epsilon^2}$ and
\begin{align}
\lim_{\epsilon\to+0}\frac{u_\delta(1-\epsilon,0)}{\epsilon}=\frac{\cI_\rho(A:C|B)}{1+\delta}. \notag
\end{align}
On the right-hand side, $P_{1-\epsilon}(t)/\epsilon$ converges to $\pi/[4\sinh^2(\pi t/2)]$ for $t\neq0$ and is bounded by this limit, since $\sin(\pi\epsilon)\le\pi\epsilon$ and $\cos(\pi\epsilon)\le1$. As $m(t)$ vanishes quadratically at the origin and is bounded, the dominated convergence theorem gives $\cI_\rho(A:C|B)/(1+\delta)\le(\pi/4)\int m(t)\sinh^{-2}(\pi t/2)dt$, and $\delta\to+0$ proves Eq.~\eqref{S:logP}.
\end{proof}


\begin{thebibliography}{99}%
\makeatletter
\providecommand \@ifxundefined [1]{%
 \@ifx{#1\undefined}
}%
\providecommand \@ifnum [1]{%
 \ifnum #1\expandafter \@firstoftwo
 \else \expandafter \@secondoftwo
 \fi
}%
\providecommand \@ifx [1]{%
 \ifx #1\expandafter \@firstoftwo
 \else \expandafter \@secondoftwo
 \fi
}%
\providecommand \natexlab [1]{#1}%
\providecommand \enquote  [1]{``#1''}%
\providecommand \bibnamefont  [1]{#1}%
\providecommand \bibfnamefont [1]{#1}%
\providecommand \citenamefont [1]{#1}%
\providecommand \href@noop [0]{\@secondoftwo}%
\providecommand \href [0]{\begingroup \@sanitize@url \@href}%
\providecommand \@href[1]{\@@startlink{#1}\@@href}%
\providecommand \@@href[1]{\endgroup#1\@@endlink}%
\providecommand \@sanitize@url [0]{\catcode `\\12\catcode `\$12\catcode
  `\&12\catcode `\#12\catcode `\^12\catcode `\_12\catcode `\%12\relax}%
\providecommand \@@startlink[1]{}%
\providecommand \@@endlink[0]{}%
\providecommand \url  [0]{\begingroup\@sanitize@url \@url }%
\providecommand \@url [1]{\endgroup\@href {#1}{\urlprefix }}%
\providecommand \urlprefix  [0]{URL }%
\providecommand \Eprint [0]{\href }%
\providecommand \doibase [0]{https://doi.org/}%
\providecommand \selectlanguage [0]{\@gobble}%
\providecommand \bibinfo  [0]{\@secondoftwo}%
\providecommand \bibfield  [0]{\@secondoftwo}%
\providecommand \translation [1]{[#1]}%
\providecommand \BibitemOpen [0]{}%
\providecommand \bibitemStop [0]{}%
\providecommand \bibitemNoStop [0]{.\EOS\space}%
\providecommand \EOS [0]{\spacefactor3000\relax}%
\providecommand \BibitemShut  [1]{\csname bibitem#1\endcsname}%
\let\auto@bib@innerbib\@empty
\bibitem [{\citenamefont {Eisert}\ \emph {et~al.}(2010)\citenamefont {Eisert},
  \citenamefont {Cramer},\ and\ \citenamefont {Plenio}}]{Eisert2010}%
  \BibitemOpen
  \bibfield  {author} {\bibinfo {author} {\bibfnamefont {J.}~\bibnamefont
  {Eisert}}, \bibinfo {author} {\bibfnamefont {M.}~\bibnamefont {Cramer}},\
  and\ \bibinfo {author} {\bibfnamefont {M.~B.}\ \bibnamefont {Plenio}},\
  }\bibfield  {title} {\bibinfo {title} {Colloquium: Area laws for the
  entanglement entropy},\ }\href {https://doi.org/10.1103/RevModPhys.82.277}
  {\bibfield  {journal} {\bibinfo  {journal} {Rev. Mod. Phys.}\ }\textbf
  {\bibinfo {volume} {82}},\ \bibinfo {pages} {277} (\bibinfo {year}
  {2010})}\BibitemShut {NoStop}%
\bibitem [{\citenamefont {Cirac}\ \emph {et~al.}(2021)\citenamefont {Cirac},
  \citenamefont {P{\'e}rez-Garc{\'i}a}, \citenamefont {Schuch},\ and\
  \citenamefont {Verstraete}}]{Cirac2021}%
  \BibitemOpen
  \bibfield  {author} {\bibinfo {author} {\bibfnamefont {J.~I.}\ \bibnamefont
  {Cirac}}, \bibinfo {author} {\bibfnamefont {D.}~\bibnamefont
  {P{\'e}rez-Garc{\'i}a}}, \bibinfo {author} {\bibfnamefont {N.}~\bibnamefont
  {Schuch}},\ and\ \bibinfo {author} {\bibfnamefont {F.}~\bibnamefont
  {Verstraete}},\ }\bibfield  {title} {\bibinfo {title} {Matrix product states
  and projected entangled pair states: Concepts, symmetries, theorems},\ }\href
  {https://doi.org/10.1103/RevModPhys.93.045003} {\bibfield  {journal}
  {\bibinfo  {journal} {Rev. Mod. Phys.}\ }\textbf {\bibinfo {volume} {93}},\
  \bibinfo {pages} {045003} (\bibinfo {year} {2021})}\BibitemShut {NoStop}%
\bibitem [{\citenamefont {Alhambra}(2023)}]{Alhambra2023}%
  \BibitemOpen
  \bibfield  {author} {\bibinfo {author} {\bibfnamefont {{\'A}.~M.}\
  \bibnamefont {Alhambra}},\ }\bibfield  {title} {\bibinfo {title} {Quantum
  many-body systems in thermal equilibrium},\ }\href
  {https://doi.org/10.1103/PRXQuantum.4.040201} {\bibfield  {journal} {\bibinfo
   {journal} {PRX Quantum}\ }\textbf {\bibinfo {volume} {4}},\ \bibinfo {pages}
  {040201} (\bibinfo {year} {2023})}\BibitemShut {NoStop}%
\bibitem [{\citenamefont {Hastings}(2006)}]{Hastings2006}%
  \BibitemOpen
  \bibfield  {author} {\bibinfo {author} {\bibfnamefont {M.~B.}\ \bibnamefont
  {Hastings}},\ }\bibfield  {title} {\bibinfo {title} {Solving gapped
  {H}amiltonians locally},\ }\href {https://doi.org/10.1103/PhysRevB.73.085115}
  {\bibfield  {journal} {\bibinfo  {journal} {Phys. Rev. B}\ }\textbf {\bibinfo
  {volume} {73}},\ \bibinfo {pages} {085115} (\bibinfo {year}
  {2006})}\BibitemShut {NoStop}%
\bibitem [{\citenamefont {Molnar}\ \emph {et~al.}(2015)\citenamefont {Molnar},
  \citenamefont {Schuch}, \citenamefont {Verstraete},\ and\ \citenamefont
  {Cirac}}]{Molnar2015}%
  \BibitemOpen
  \bibfield  {author} {\bibinfo {author} {\bibfnamefont {A.}~\bibnamefont
  {Molnar}}, \bibinfo {author} {\bibfnamefont {N.}~\bibnamefont {Schuch}},
  \bibinfo {author} {\bibfnamefont {F.}~\bibnamefont {Verstraete}},\ and\
  \bibinfo {author} {\bibfnamefont {J.~I.}\ \bibnamefont {Cirac}},\ }\bibfield
  {title} {\bibinfo {title} {Approximating {G}ibbs states of local
  {H}amiltonians efficiently with projected entangled pair states},\ }\href
  {https://doi.org/10.1103/PhysRevB.91.045138} {\bibfield  {journal} {\bibinfo
  {journal} {Phys. Rev. B}\ }\textbf {\bibinfo {volume} {91}},\ \bibinfo
  {pages} {045138} (\bibinfo {year} {2015})}\BibitemShut {NoStop}%
\bibitem [{\citenamefont {Kuwahara}\ \emph {et~al.}(2021)\citenamefont
  {Kuwahara}, \citenamefont {Alhambra},\ and\ \citenamefont
  {Anshu}}]{Kuwahara2021area}%
  \BibitemOpen
  \bibfield  {author} {\bibinfo {author} {\bibfnamefont {T.}~\bibnamefont
  {Kuwahara}}, \bibinfo {author} {\bibfnamefont {{\'A}.~M.}\ \bibnamefont
  {Alhambra}},\ and\ \bibinfo {author} {\bibfnamefont {A.}~\bibnamefont
  {Anshu}},\ }\bibfield  {title} {\bibinfo {title} {Improved thermal area law
  and quasilinear time algorithm for quantum {G}ibbs states},\ }\href
  {https://doi.org/10.1103/PhysRevX.11.011047} {\bibfield  {journal} {\bibinfo
  {journal} {Phys. Rev. X}\ }\textbf {\bibinfo {volume} {11}},\ \bibinfo
  {pages} {011047} (\bibinfo {year} {2021})}\BibitemShut {NoStop}%
\bibitem [{\citenamefont {Bakshi}\ \emph
  {et~al.}(2024{\natexlab{a}})\citenamefont {Bakshi}, \citenamefont {Liu},
  \citenamefont {Moitra},\ and\ \citenamefont {Tang}}]{BLMT2024}%
  \BibitemOpen
  \bibfield  {author} {\bibinfo {author} {\bibfnamefont {A.}~\bibnamefont
  {Bakshi}}, \bibinfo {author} {\bibfnamefont {A.}~\bibnamefont {Liu}},
  \bibinfo {author} {\bibfnamefont {A.}~\bibnamefont {Moitra}},\ and\ \bibinfo
  {author} {\bibfnamefont {E.}~\bibnamefont {Tang}},\ }\bibfield  {title}
  {\bibinfo {title} {High-temperature {G}ibbs states are unentangled and
  efficiently preparable},\ }\href@noop {} {\bibfield  {journal} {\bibinfo
  {journal} {Proceedings of the 65th IEEE Annual Symposium on Foundations of
  Computer Science (FOCS)}\ } (\bibinfo {year} {2024}{\natexlab{a}})},\ \Eprint
  {https://arxiv.org/abs/2403.16850} {arXiv:2403.16850} \BibitemShut {NoStop}%
\bibitem [{\citenamefont {Araki}(1969)}]{Araki1969}%
  \BibitemOpen
  \bibfield  {author} {\bibinfo {author} {\bibfnamefont {H.}~\bibnamefont
  {Araki}},\ }\bibfield  {title} {\bibinfo {title} {Gibbs states of a one
  dimensional quantum lattice},\ }\href {https://doi.org/10.1007/BF01645134}
  {\bibfield  {journal} {\bibinfo  {journal} {Commun. Math. Phys.}\ }\textbf
  {\bibinfo {volume} {14}},\ \bibinfo {pages} {120} (\bibinfo {year}
  {1969})}\BibitemShut {NoStop}%
\bibitem [{\citenamefont {P{\'e}rez-Garc{\'i}a}\ and\ \citenamefont
  {P{\'e}rez-Hern{\'a}ndez}(2023)}]{PerezGarcia2023}%
  \BibitemOpen
  \bibfield  {author} {\bibinfo {author} {\bibfnamefont {D.}~\bibnamefont
  {P{\'e}rez-Garc{\'i}a}}\ and\ \bibinfo {author} {\bibfnamefont
  {A.}~\bibnamefont {P{\'e}rez-Hern{\'a}ndez}},\ }\bibfield  {title} {\bibinfo
  {title} {Locality estimates for complex time evolution in {1D}},\ }\href
  {https://doi.org/10.1007/s00220-022-04573-w} {\bibfield  {journal} {\bibinfo
  {journal} {Commun. Math. Phys.}\ }\textbf {\bibinfo {volume} {399}},\
  \bibinfo {pages} {929} (\bibinfo {year} {2023})}\BibitemShut {NoStop}%
\bibitem [{\citenamefont {Bluhm}\ \emph {et~al.}(2022)\citenamefont {Bluhm},
  \citenamefont {Capel},\ and\ \citenamefont
  {P{\'e}rez-Hern{\'a}ndez}}]{BluhmCapel2022}%
  \BibitemOpen
  \bibfield  {author} {\bibinfo {author} {\bibfnamefont {A.}~\bibnamefont
  {Bluhm}}, \bibinfo {author} {\bibfnamefont {{\'A}.}~\bibnamefont {Capel}},\
  and\ \bibinfo {author} {\bibfnamefont {A.}~\bibnamefont
  {P{\'e}rez-Hern{\'a}ndez}},\ }\bibfield  {title} {\bibinfo {title}
  {Exponential decay of mutual information for {G}ibbs states of local
  {H}amiltonians},\ }\href {https://doi.org/10.22331/q-2022-02-10-650}
  {\bibfield  {journal} {\bibinfo  {journal} {Quantum}\ }\textbf {\bibinfo
  {volume} {6}},\ \bibinfo {pages} {650} (\bibinfo {year} {2022})}\BibitemShut
  {NoStop}%
\bibitem [{\citenamefont {Kimura}\ and\ \citenamefont
  {Kuwahara}(2025)}]{KimuraKuwahara2025}%
  \BibitemOpen
  \bibfield  {author} {\bibinfo {author} {\bibfnamefont {Y.}~\bibnamefont
  {Kimura}}\ and\ \bibinfo {author} {\bibfnamefont {T.}~\bibnamefont
  {Kuwahara}},\ }\bibfield  {title} {\bibinfo {title} {Clustering theorem in
  {1D} long-range interacting systems at arbitrary temperatures},\ }\href
  {https://doi.org/10.1007/s00220-025-05242-4} {\bibfield  {journal} {\bibinfo
  {journal} {Commun. Math. Phys.}\ }\textbf {\bibinfo {volume} {406}},\
  \bibinfo {pages} {65} (\bibinfo {year} {2025})}\BibitemShut {NoStop}%
\bibitem [{\citenamefont {Park}\ and\ \citenamefont {Yoo}(1995)}]{ParkYoo1995}%
  \BibitemOpen
  \bibfield  {author} {\bibinfo {author} {\bibfnamefont {Y.~M.}\ \bibnamefont
  {Park}}\ and\ \bibinfo {author} {\bibfnamefont {H.~J.}\ \bibnamefont {Yoo}},\
  }\bibfield  {title} {\bibinfo {title} {Uniqueness and clustering properties
  of {G}ibbs states for classical and quantum unbounded spin systems},\ }\href
  {https://doi.org/10.1007/BF02178359} {\bibfield  {journal} {\bibinfo
  {journal} {J. Stat. Phys.}\ }\textbf {\bibinfo {volume} {80}},\ \bibinfo
  {pages} {223} (\bibinfo {year} {1995})}\BibitemShut {NoStop}%
\bibitem [{\citenamefont {Ueltschi}(2004)}]{Ueltschi2004}%
  \BibitemOpen
  \bibfield  {author} {\bibinfo {author} {\bibfnamefont {D.}~\bibnamefont
  {Ueltschi}},\ }\bibfield  {title} {\bibinfo {title} {Cluster expansions and
  correlation functions},\ }\href
  {https://doi.org/10.17323/1609-4514-2004-4-2-511-522} {\bibfield  {journal}
  {\bibinfo  {journal} {Moscow Math. J.}\ }\textbf {\bibinfo {volume} {4}},\
  \bibinfo {pages} {511} (\bibinfo {year} {2004})}\BibitemShut {NoStop}%
\bibitem [{\citenamefont {Kliesch}\ \emph {et~al.}(2014)\citenamefont
  {Kliesch}, \citenamefont {Gogolin}, \citenamefont {Kastoryano}, \citenamefont
  {Riera},\ and\ \citenamefont {Eisert}}]{Kliesch2014}%
  \BibitemOpen
  \bibfield  {author} {\bibinfo {author} {\bibfnamefont {M.}~\bibnamefont
  {Kliesch}}, \bibinfo {author} {\bibfnamefont {C.}~\bibnamefont {Gogolin}},
  \bibinfo {author} {\bibfnamefont {M.~J.}\ \bibnamefont {Kastoryano}},
  \bibinfo {author} {\bibfnamefont {A.}~\bibnamefont {Riera}},\ and\ \bibinfo
  {author} {\bibfnamefont {J.}~\bibnamefont {Eisert}},\ }\bibfield  {title}
  {\bibinfo {title} {Locality of temperature},\ }\href
  {https://doi.org/10.1103/PhysRevX.4.031019} {\bibfield  {journal} {\bibinfo
  {journal} {Phys. Rev. X}\ }\textbf {\bibinfo {volume} {4}},\ \bibinfo {pages}
  {031019} (\bibinfo {year} {2014})}\BibitemShut {NoStop}%
\bibitem [{\citenamefont {Fr{\"o}hlich}\ and\ \citenamefont
  {Ueltschi}(2015)}]{FrohlichUeltschi2015}%
  \BibitemOpen
  \bibfield  {author} {\bibinfo {author} {\bibfnamefont {J.}~\bibnamefont
  {Fr{\"o}hlich}}\ and\ \bibinfo {author} {\bibfnamefont {D.}~\bibnamefont
  {Ueltschi}},\ }\bibfield  {title} {\bibinfo {title} {Some properties of
  correlations of quantum lattice systems in thermal equilibrium},\ }\href
  {https://doi.org/10.1063/1.4921305} {\bibfield  {journal} {\bibinfo
  {journal} {J. Math. Phys.}\ }\textbf {\bibinfo {volume} {56}},\ \bibinfo
  {pages} {053302} (\bibinfo {year} {2015})}\BibitemShut {NoStop}%
\bibitem [{\citenamefont {Harrow}\ \emph {et~al.}(2020)\citenamefont {Harrow},
  \citenamefont {Mehraban},\ and\ \citenamefont {Soleimanifar}}]{HMS2020}%
  \BibitemOpen
  \bibfield  {author} {\bibinfo {author} {\bibfnamefont {A.~W.}\ \bibnamefont
  {Harrow}}, \bibinfo {author} {\bibfnamefont {S.}~\bibnamefont {Mehraban}},\
  and\ \bibinfo {author} {\bibfnamefont {M.}~\bibnamefont {Soleimanifar}},\
  }\bibfield  {title} {\bibinfo {title} {Classical algorithms, correlation
  decay, and complex zeros of partition functions of quantum many-body
  systems},\ }in\ \href {https://doi.org/10.1145/3357713.3384322} {\emph
  {\bibinfo {booktitle} {Proceedings of the 52nd Annual ACM SIGACT Symposium on
  Theory of Computing (STOC 2020)}}}\ (\bibinfo  {publisher} {Association for
  Computing Machinery},\ \bibinfo {address} {New York},\ \bibinfo {year}
  {2020})\ pp.\ \bibinfo {pages} {378--386}\BibitemShut {NoStop}%
\bibitem [{\citenamefont {Bluhm}\ \emph {et~al.}(2025)\citenamefont {Bluhm},
  \citenamefont {Capel},\ and\ \citenamefont
  {P{\'e}rez-Hern{\'a}ndez}}]{BluhmCapel2025strong}%
  \BibitemOpen
  \bibfield  {author} {\bibinfo {author} {\bibfnamefont {A.}~\bibnamefont
  {Bluhm}}, \bibinfo {author} {\bibfnamefont {{\'A}.}~\bibnamefont {Capel}},\
  and\ \bibinfo {author} {\bibfnamefont {A.}~\bibnamefont
  {P{\'e}rez-Hern{\'a}ndez}},\ }\bibfield  {title} {\bibinfo {title} {Strong
  decay of correlations for {G}ibbs states in any dimension},\ }\href
  {https://doi.org/10.1007/s10955-025-03512-y} {\bibfield  {journal} {\bibinfo
  {journal} {J. Stat. Phys.}\ }\textbf {\bibinfo {volume} {192}},\ \bibinfo
  {pages} {134} (\bibinfo {year} {2025})}\BibitemShut {NoStop}%
\bibitem [{\citenamefont {Wolf}\ \emph {et~al.}(2008)\citenamefont {Wolf},
  \citenamefont {Verstraete}, \citenamefont {Hastings},\ and\ \citenamefont
  {Cirac}}]{Wolf2008}%
  \BibitemOpen
  \bibfield  {author} {\bibinfo {author} {\bibfnamefont {M.~M.}\ \bibnamefont
  {Wolf}}, \bibinfo {author} {\bibfnamefont {F.}~\bibnamefont {Verstraete}},
  \bibinfo {author} {\bibfnamefont {M.~B.}\ \bibnamefont {Hastings}},\ and\
  \bibinfo {author} {\bibfnamefont {J.~I.}\ \bibnamefont {Cirac}},\ }\bibfield
  {title} {\bibinfo {title} {Area laws in quantum systems: Mutual information
  and correlations},\ }\href {https://doi.org/10.1103/PhysRevLett.100.070502}
  {\bibfield  {journal} {\bibinfo  {journal} {Phys. Rev. Lett.}\ }\textbf
  {\bibinfo {volume} {100}},\ \bibinfo {pages} {070502} (\bibinfo {year}
  {2008})}\BibitemShut {NoStop}%
\bibitem [{\citenamefont {Bernigau}\ \emph {et~al.}(2015)\citenamefont
  {Bernigau}, \citenamefont {Kastoryano},\ and\ \citenamefont
  {Eisert}}]{Bernigau2015}%
  \BibitemOpen
  \bibfield  {author} {\bibinfo {author} {\bibfnamefont {H.}~\bibnamefont
  {Bernigau}}, \bibinfo {author} {\bibfnamefont {M.~J.}\ \bibnamefont
  {Kastoryano}},\ and\ \bibinfo {author} {\bibfnamefont {J.}~\bibnamefont
  {Eisert}},\ }\bibfield  {title} {\bibinfo {title} {Mutual information area
  laws for thermal free fermions},\ }\href
  {https://doi.org/10.1088/1742-5468/2015/02/P02008} {\bibfield  {journal}
  {\bibinfo  {journal} {J. Stat. Mech.}\ }\textbf {\bibinfo {volume} {2015}},\
  \bibinfo {pages} {P02008} (\bibinfo {year} {2015})}\BibitemShut {NoStop}%
\bibitem [{\citenamefont {Scalet}\ \emph {et~al.}(2021)\citenamefont {Scalet},
  \citenamefont {Alhambra}, \citenamefont {Styliaris},\ and\ \citenamefont
  {Cirac}}]{Scalet2021}%
  \BibitemOpen
  \bibfield  {author} {\bibinfo {author} {\bibfnamefont {S.~O.}\ \bibnamefont
  {Scalet}}, \bibinfo {author} {\bibfnamefont {{\'A}.~M.}\ \bibnamefont
  {Alhambra}}, \bibinfo {author} {\bibfnamefont {G.}~\bibnamefont
  {Styliaris}},\ and\ \bibinfo {author} {\bibfnamefont {J.~I.}\ \bibnamefont
  {Cirac}},\ }\bibfield  {title} {\bibinfo {title} {Computable {R}{\'e}nyi
  mutual information: Area laws and correlations},\ }\href
  {https://doi.org/10.22331/q-2021-09-14-541} {\bibfield  {journal} {\bibinfo
  {journal} {Quantum}\ }\textbf {\bibinfo {volume} {5}},\ \bibinfo {pages}
  {541} (\bibinfo {year} {2021})}\BibitemShut {NoStop}%
\bibitem [{\citenamefont {Lemm}\ and\ \citenamefont
  {Siebert}(2023)}]{Lemm2023}%
  \BibitemOpen
  \bibfield  {author} {\bibinfo {author} {\bibfnamefont {M.}~\bibnamefont
  {Lemm}}\ and\ \bibinfo {author} {\bibfnamefont {O.}~\bibnamefont {Siebert}},\
  }\bibfield  {title} {\bibinfo {title} {Thermal area law for lattice bosons},\
  }\href {https://doi.org/10.22331/q-2023-08-16-1083} {\bibfield  {journal}
  {\bibinfo  {journal} {Quantum}\ }\textbf {\bibinfo {volume} {7}},\ \bibinfo
  {pages} {1083} (\bibinfo {year} {2023})}\BibitemShut {NoStop}%
\bibitem [{\citenamefont {Kim}\ \emph {et~al.}(2025)\citenamefont {Kim},
  \citenamefont {Kuwahara},\ and\ \citenamefont {Saito}}]{Kim2025thermal}%
  \BibitemOpen
  \bibfield  {author} {\bibinfo {author} {\bibfnamefont {D.}~\bibnamefont
  {Kim}}, \bibinfo {author} {\bibfnamefont {T.}~\bibnamefont {Kuwahara}},\ and\
  \bibinfo {author} {\bibfnamefont {K.}~\bibnamefont {Saito}},\ }\bibfield
  {title} {\bibinfo {title} {Thermal area law in long-range interacting
  systems},\ }\href {https://doi.org/10.1103/PhysRevLett.134.020402} {\bibfield
   {journal} {\bibinfo  {journal} {Phys. Rev. Lett.}\ }\textbf {\bibinfo
  {volume} {134}},\ \bibinfo {pages} {020402} (\bibinfo {year}
  {2025})}\BibitemShut {NoStop}%
\bibitem [{\citenamefont {Kuwahara}\ and\ \citenamefont
  {Saito}(2022)}]{KuwaharaSaito2022}%
  \BibitemOpen
  \bibfield  {author} {\bibinfo {author} {\bibfnamefont {T.}~\bibnamefont
  {Kuwahara}}\ and\ \bibinfo {author} {\bibfnamefont {K.}~\bibnamefont
  {Saito}},\ }\bibfield  {title} {\bibinfo {title} {Exponential clustering of
  bipartite quantum entanglement at arbitrary temperatures},\ }\href
  {https://doi.org/10.1103/PhysRevX.12.021022} {\bibfield  {journal} {\bibinfo
  {journal} {Phys. Rev. X}\ }\textbf {\bibinfo {volume} {12}},\ \bibinfo
  {pages} {021022} (\bibinfo {year} {2022})}\BibitemShut {NoStop}%
\bibitem [{\citenamefont {Sherman}\ \emph {et~al.}(2016)\citenamefont
  {Sherman}, \citenamefont {Devakul}, \citenamefont {Hastings},\ and\
  \citenamefont {Singh}}]{Sherman2016}%
  \BibitemOpen
  \bibfield  {author} {\bibinfo {author} {\bibfnamefont {N.~E.}\ \bibnamefont
  {Sherman}}, \bibinfo {author} {\bibfnamefont {T.}~\bibnamefont {Devakul}},
  \bibinfo {author} {\bibfnamefont {M.~B.}\ \bibnamefont {Hastings}},\ and\
  \bibinfo {author} {\bibfnamefont {R.~R.~P.}\ \bibnamefont {Singh}},\
  }\bibfield  {title} {\bibinfo {title} {Nonzero-temperature entanglement
  negativity of quantum spin models: Area law, linked cluster expansions, and
  sudden death},\ }\href {https://doi.org/10.1103/PhysRevE.93.022128}
  {\bibfield  {journal} {\bibinfo  {journal} {Phys. Rev. E}\ }\textbf {\bibinfo
  {volume} {93}},\ \bibinfo {pages} {022128} (\bibinfo {year}
  {2016})}\BibitemShut {NoStop}%
\bibitem [{\citenamefont {Hammersley}\ and\ \citenamefont
  {Clifford}()}]{HammersleyClifford}%
  \BibitemOpen
  \bibfield  {author} {\bibinfo {author} {\bibfnamefont {J.~M.}\ \bibnamefont
  {Hammersley}}\ and\ \bibinfo {author} {\bibfnamefont {P.}~\bibnamefont
  {Clifford}},\ }\bibfield  {title} {\bibinfo {title} {Markov fields on finite
  graphs and lattices},\ }\bibinfo {note} {unpublished (1971)}\BibitemShut
  {NoStop}%
\bibitem [{\citenamefont {Leifer}\ and\ \citenamefont
  {Poulin}(2008)}]{LeiferPoulin2008}%
  \BibitemOpen
  \bibfield  {author} {\bibinfo {author} {\bibfnamefont {M.~S.}\ \bibnamefont
  {Leifer}}\ and\ \bibinfo {author} {\bibfnamefont {D.}~\bibnamefont
  {Poulin}},\ }\bibfield  {title} {\bibinfo {title} {Quantum graphical models
  and belief propagation},\ }\href {https://doi.org/10.1016/j.aop.2007.10.001}
  {\bibfield  {journal} {\bibinfo  {journal} {Ann. Phys. (Amsterdam)}\ }\textbf
  {\bibinfo {volume} {323}},\ \bibinfo {pages} {1899} (\bibinfo {year}
  {2008})}\BibitemShut {NoStop}%
\bibitem [{\citenamefont {Brown}\ and\ \citenamefont
  {Poulin}(2012)}]{BrownPoulin2012}%
  \BibitemOpen
  \bibfield  {author} {\bibinfo {author} {\bibfnamefont {W.}~\bibnamefont
  {Brown}}\ and\ \bibinfo {author} {\bibfnamefont {D.}~\bibnamefont {Poulin}},\
  }\href@noop {} {\bibinfo {title} {Quantum {M}arkov networks and commuting
  {H}amiltonians}} (\bibinfo {year} {2012}),\ \Eprint
  {https://arxiv.org/abs/1206.0755} {arXiv:1206.0755} \BibitemShut {NoStop}%
\bibitem [{\citenamefont {Kato}\ and\ \citenamefont
  {Brand{\~a}o}(2019)}]{KatoBrandao2019}%
  \BibitemOpen
  \bibfield  {author} {\bibinfo {author} {\bibfnamefont {K.}~\bibnamefont
  {Kato}}\ and\ \bibinfo {author} {\bibfnamefont {F.~G. S.~L.}\ \bibnamefont
  {Brand{\~a}o}},\ }\bibfield  {title} {\bibinfo {title} {Quantum approximate
  {M}arkov chains are thermal},\ }\href
  {https://doi.org/10.1007/s00220-019-03485-6} {\bibfield  {journal} {\bibinfo
  {journal} {Commun. Math. Phys.}\ }\textbf {\bibinfo {volume} {370}},\
  \bibinfo {pages} {117} (\bibinfo {year} {2019})}\BibitemShut {NoStop}%
\bibitem [{\citenamefont {Sutter}(2018)}]{Sutter2018}%
  \BibitemOpen
  \bibfield  {author} {\bibinfo {author} {\bibfnamefont {D.}~\bibnamefont
  {Sutter}},\ }\href {https://doi.org/10.1007/978-3-319-78732-9} {\emph
  {\bibinfo {title} {Approximate Quantum {M}arkov Chains}}}\ (\bibinfo
  {publisher} {Springer},\ \bibinfo {address} {Cham},\ \bibinfo {year}
  {2018})\BibitemShut {NoStop}%
\bibitem [{\citenamefont {Chen}\ \emph {et~al.}(2020)\citenamefont {Chen},
  \citenamefont {Kato},\ and\ \citenamefont
  {Brand{\~a}o}}]{ChenKatoBrandao2020}%
  \BibitemOpen
  \bibfield  {author} {\bibinfo {author} {\bibfnamefont {C.-F.}\ \bibnamefont
  {Chen}}, \bibinfo {author} {\bibfnamefont {K.}~\bibnamefont {Kato}},\ and\
  \bibinfo {author} {\bibfnamefont {F.~G. S.~L.}\ \bibnamefont {Brand{\~a}o}},\
  }\href@noop {} {\bibinfo {title} {Matrix product density operators: When do
  they have a local parent {H}amiltonian?}} (\bibinfo {year} {2020}),\ \Eprint
  {https://arxiv.org/abs/2010.14682} {arXiv:2010.14682} \BibitemShut {NoStop}%
\bibitem [{\citenamefont {Kuwahara}\ \emph {et~al.}(2020)\citenamefont
  {Kuwahara}, \citenamefont {Kato},\ and\ \citenamefont
  {Brand{\~a}o}}]{KKB2020}%
  \BibitemOpen
  \bibfield  {author} {\bibinfo {author} {\bibfnamefont {T.}~\bibnamefont
  {Kuwahara}}, \bibinfo {author} {\bibfnamefont {K.}~\bibnamefont {Kato}},\
  and\ \bibinfo {author} {\bibfnamefont {F.~G. S.~L.}\ \bibnamefont
  {Brand{\~a}o}},\ }\bibfield  {title} {\bibinfo {title} {Clustering of
  conditional mutual information for quantum {G}ibbs states above a threshold
  temperature},\ }\href {https://doi.org/10.1103/PhysRevLett.124.220601}
  {\bibfield  {journal} {\bibinfo  {journal} {Phys. Rev. Lett.}\ }\textbf
  {\bibinfo {volume} {124}},\ \bibinfo {pages} {220601} (\bibinfo {year}
  {2020})},\ \bibinfo {note}
  {\href{https://doi.org/10.1103/PhysRevLett.134.199901}{\textbf{134},
  199901(E) (2025)}}\BibitemShut {NoStop}%
\bibitem [{\citenamefont {Kuwahara}(2025)}]{Kuwahara2025}%
  \BibitemOpen
  \bibfield  {author} {\bibinfo {author} {\bibfnamefont {T.}~\bibnamefont
  {Kuwahara}},\ }\bibfield  {title} {\bibinfo {title} {Clustering of
  conditional mutual information and quantum {M}arkov structure at arbitrary
  temperatures},\ }\href {https://doi.org/10.1103/9hx7-pzxw} {\bibfield
  {journal} {\bibinfo  {journal} {Phys. Rev. X}\ }\textbf {\bibinfo {volume}
  {15}},\ \bibinfo {pages} {041010} (\bibinfo {year} {2025})}\BibitemShut
  {NoStop}%
\bibitem [{\citenamefont {Petz}(1986)}]{Petz1986}%
  \BibitemOpen
  \bibfield  {author} {\bibinfo {author} {\bibfnamefont {D.}~\bibnamefont
  {Petz}},\ }\bibfield  {title} {\bibinfo {title} {Sufficient subalgebras and
  the relative entropy of states of a von {N}eumann algebra},\ }\href
  {https://doi.org/10.1007/BF01212345} {\bibfield  {journal} {\bibinfo
  {journal} {Commun. Math. Phys.}\ }\textbf {\bibinfo {volume} {105}},\
  \bibinfo {pages} {123} (\bibinfo {year} {1986})}\BibitemShut {NoStop}%
\bibitem [{\citenamefont {Hayden}\ \emph {et~al.}(2004)\citenamefont {Hayden},
  \citenamefont {Jozsa}, \citenamefont {Petz},\ and\ \citenamefont
  {Winter}}]{Hayden2004}%
  \BibitemOpen
  \bibfield  {author} {\bibinfo {author} {\bibfnamefont {P.}~\bibnamefont
  {Hayden}}, \bibinfo {author} {\bibfnamefont {R.}~\bibnamefont {Jozsa}},
  \bibinfo {author} {\bibfnamefont {D.}~\bibnamefont {Petz}},\ and\ \bibinfo
  {author} {\bibfnamefont {A.}~\bibnamefont {Winter}},\ }\bibfield  {title}
  {\bibinfo {title} {Structure of states which satisfy strong subadditivity of
  quantum entropy with equality},\ }\href
  {https://doi.org/10.1007/s00220-004-1049-z} {\bibfield  {journal} {\bibinfo
  {journal} {Commun. Math. Phys.}\ }\textbf {\bibinfo {volume} {246}},\
  \bibinfo {pages} {359} (\bibinfo {year} {2004})}\BibitemShut {NoStop}%
\bibitem [{\citenamefont {Fawzi}\ and\ \citenamefont
  {Renner}(2015)}]{FawziRenner2015}%
  \BibitemOpen
  \bibfield  {author} {\bibinfo {author} {\bibfnamefont {O.}~\bibnamefont
  {Fawzi}}\ and\ \bibinfo {author} {\bibfnamefont {R.}~\bibnamefont {Renner}},\
  }\bibfield  {title} {\bibinfo {title} {Quantum conditional mutual information
  and approximate {M}arkov chains},\ }\href
  {https://doi.org/10.1007/s00220-015-2466-x} {\bibfield  {journal} {\bibinfo
  {journal} {Commun. Math. Phys.}\ }\textbf {\bibinfo {volume} {340}},\
  \bibinfo {pages} {575} (\bibinfo {year} {2015})}\BibitemShut {NoStop}%
\bibitem [{\citenamefont {Brand{\~a}o}\ \emph {et~al.}(2015)\citenamefont
  {Brand{\~a}o}, \citenamefont {Harrow}, \citenamefont {Oppenheim},\ and\
  \citenamefont {Strelchuk}}]{Brandao2015recon}%
  \BibitemOpen
  \bibfield  {author} {\bibinfo {author} {\bibfnamefont {F.~G. S.~L.}\
  \bibnamefont {Brand{\~a}o}}, \bibinfo {author} {\bibfnamefont {A.~W.}\
  \bibnamefont {Harrow}}, \bibinfo {author} {\bibfnamefont {J.}~\bibnamefont
  {Oppenheim}},\ and\ \bibinfo {author} {\bibfnamefont {S.}~\bibnamefont
  {Strelchuk}},\ }\bibfield  {title} {\bibinfo {title} {Quantum conditional
  mutual information, reconstructed states, and state redistribution},\ }\href
  {https://doi.org/10.1103/PhysRevLett.115.050501} {\bibfield  {journal}
  {\bibinfo  {journal} {Phys. Rev. Lett.}\ }\textbf {\bibinfo {volume} {115}},\
  \bibinfo {pages} {050501} (\bibinfo {year} {2015})}\BibitemShut {NoStop}%
\bibitem [{\citenamefont {Wilde}(2015)}]{Wilde2015}%
  \BibitemOpen
  \bibfield  {author} {\bibinfo {author} {\bibfnamefont {M.~M.}\ \bibnamefont
  {Wilde}},\ }\bibfield  {title} {\bibinfo {title} {Recoverability in quantum
  information theory},\ }\href {https://doi.org/10.1098/rspa.2015.0338}
  {\bibfield  {journal} {\bibinfo  {journal} {Proc. R. Soc. A}\ }\textbf
  {\bibinfo {volume} {471}},\ \bibinfo {pages} {20150338} (\bibinfo {year}
  {2015})}\BibitemShut {NoStop}%
\bibitem [{\citenamefont {Sutter}\ \emph {et~al.}(2016)\citenamefont {Sutter},
  \citenamefont {Fawzi},\ and\ \citenamefont {Renner}}]{SutterFawziRenner2016}%
  \BibitemOpen
  \bibfield  {author} {\bibinfo {author} {\bibfnamefont {D.}~\bibnamefont
  {Sutter}}, \bibinfo {author} {\bibfnamefont {O.}~\bibnamefont {Fawzi}},\ and\
  \bibinfo {author} {\bibfnamefont {R.}~\bibnamefont {Renner}},\ }\bibfield
  {title} {\bibinfo {title} {Universal recovery map for approximate {M}arkov
  chains},\ }\href {https://doi.org/10.1098/rspa.2015.0623} {\bibfield
  {journal} {\bibinfo  {journal} {Proc. R. Soc. A}\ }\textbf {\bibinfo {volume}
  {472}},\ \bibinfo {pages} {20150623} (\bibinfo {year} {2016})}\BibitemShut
  {NoStop}%
\bibitem [{\citenamefont {Junge}\ \emph {et~al.}(2018)\citenamefont {Junge},
  \citenamefont {Renner}, \citenamefont {Sutter}, \citenamefont {Wilde},\ and\
  \citenamefont {Winter}}]{Junge2018}%
  \BibitemOpen
  \bibfield  {author} {\bibinfo {author} {\bibfnamefont {M.}~\bibnamefont
  {Junge}}, \bibinfo {author} {\bibfnamefont {R.}~\bibnamefont {Renner}},
  \bibinfo {author} {\bibfnamefont {D.}~\bibnamefont {Sutter}}, \bibinfo
  {author} {\bibfnamefont {M.~M.}\ \bibnamefont {Wilde}},\ and\ \bibinfo
  {author} {\bibfnamefont {A.}~\bibnamefont {Winter}},\ }\bibfield  {title}
  {\bibinfo {title} {Universal recovery maps and approximate sufficiency of
  quantum relative entropy},\ }\href
  {https://doi.org/10.1007/s00023-018-0716-0} {\bibfield  {journal} {\bibinfo
  {journal} {Ann. Henri Poincar{\'e}}\ }\textbf {\bibinfo {volume} {19}},\
  \bibinfo {pages} {2955} (\bibinfo {year} {2018})}\BibitemShut {NoStop}%
\bibitem [{\citenamefont {Kastoryano}\ and\ \citenamefont
  {Brand{\~a}o}(2016)}]{KastoryanoBrandao2016}%
  \BibitemOpen
  \bibfield  {author} {\bibinfo {author} {\bibfnamefont {M.~J.}\ \bibnamefont
  {Kastoryano}}\ and\ \bibinfo {author} {\bibfnamefont {F.~G. S.~L.}\
  \bibnamefont {Brand{\~a}o}},\ }\bibfield  {title} {\bibinfo {title} {Quantum
  {G}ibbs samplers: The commuting case},\ }\href
  {https://doi.org/10.1007/s00220-016-2641-8} {\bibfield  {journal} {\bibinfo
  {journal} {Commun. Math. Phys.}\ }\textbf {\bibinfo {volume} {344}},\
  \bibinfo {pages} {915} (\bibinfo {year} {2016})}\BibitemShut {NoStop}%
\bibitem [{\citenamefont {Brand{\~a}o}\ and\ \citenamefont
  {Kastoryano}(2019)}]{BrandaoKastoryano2019}%
  \BibitemOpen
  \bibfield  {author} {\bibinfo {author} {\bibfnamefont {F.~G. S.~L.}\
  \bibnamefont {Brand{\~a}o}}\ and\ \bibinfo {author} {\bibfnamefont {M.~J.}\
  \bibnamefont {Kastoryano}},\ }\bibfield  {title} {\bibinfo {title} {Finite
  correlation length implies efficient preparation of quantum thermal states},\
  }\href {https://doi.org/10.1007/s00220-018-3150-8} {\bibfield  {journal}
  {\bibinfo  {journal} {Commun. Math. Phys.}\ }\textbf {\bibinfo {volume}
  {365}},\ \bibinfo {pages} {1} (\bibinfo {year} {2019})}\BibitemShut {NoStop}%
\bibitem [{\citenamefont {Chen}\ \emph
  {et~al.}(2025{\natexlab{a}})\citenamefont {Chen}, \citenamefont {Kastoryano},
  \citenamefont {Brand{\~a}o},\ and\ \citenamefont {Gily{\'e}n}}]{CKBG2023}%
  \BibitemOpen
  \bibfield  {author} {\bibinfo {author} {\bibfnamefont {C.-F.}\ \bibnamefont
  {Chen}}, \bibinfo {author} {\bibfnamefont {M.}~\bibnamefont {Kastoryano}},
  \bibinfo {author} {\bibfnamefont {F.~G. S.~L.}\ \bibnamefont {Brand{\~a}o}},\
  and\ \bibinfo {author} {\bibfnamefont {A.}~\bibnamefont {Gily{\'e}n}},\
  }\bibfield  {title} {\bibinfo {title} {Efficient quantum thermal
  simulation},\ }\href {https://doi.org/10.1038/s41586-025-09583-x} {\bibfield
  {journal} {\bibinfo  {journal} {Nature (London)}\ }\textbf {\bibinfo {volume}
  {646}},\ \bibinfo {pages} {561} (\bibinfo {year}
  {2025}{\natexlab{a}})}\BibitemShut {NoStop}%
\bibitem [{\citenamefont {Chen}\ and\ \citenamefont
  {Rouz{\'e}}(2025)}]{ChenRouze2025}%
  \BibitemOpen
  \bibfield  {author} {\bibinfo {author} {\bibfnamefont {C.-F.}\ \bibnamefont
  {Chen}}\ and\ \bibinfo {author} {\bibfnamefont {C.}~\bibnamefont
  {Rouz{\'e}}},\ }\href@noop {} {\bibinfo {title} {Quantum {G}ibbs states are
  locally {M}arkovian}} (\bibinfo {year} {2025}),\ \Eprint
  {https://arxiv.org/abs/2504.02208} {arXiv:2504.02208} \BibitemShut {NoStop}%
\bibitem [{\citenamefont {Anshu}\ \emph {et~al.}(2021)\citenamefont {Anshu},
  \citenamefont {Arunachalam}, \citenamefont {Kuwahara},\ and\ \citenamefont
  {Soleimanifar}}]{Anshu2021}%
  \BibitemOpen
  \bibfield  {author} {\bibinfo {author} {\bibfnamefont {A.}~\bibnamefont
  {Anshu}}, \bibinfo {author} {\bibfnamefont {S.}~\bibnamefont {Arunachalam}},
  \bibinfo {author} {\bibfnamefont {T.}~\bibnamefont {Kuwahara}},\ and\
  \bibinfo {author} {\bibfnamefont {M.}~\bibnamefont {Soleimanifar}},\
  }\bibfield  {title} {\bibinfo {title} {Sample-efficient learning of
  interacting quantum systems},\ }\href
  {https://doi.org/10.1038/s41567-021-01232-0} {\bibfield  {journal} {\bibinfo
  {journal} {Nat. Phys.}\ }\textbf {\bibinfo {volume} {17}},\ \bibinfo {pages}
  {931} (\bibinfo {year} {2021})}\BibitemShut {NoStop}%
\bibitem [{\citenamefont {Haah}\ \emph {et~al.}(2024)\citenamefont {Haah},
  \citenamefont {Kothari},\ and\ \citenamefont {Tang}}]{HaahKothariTang2024}%
  \BibitemOpen
  \bibfield  {author} {\bibinfo {author} {\bibfnamefont {J.}~\bibnamefont
  {Haah}}, \bibinfo {author} {\bibfnamefont {R.}~\bibnamefont {Kothari}},\ and\
  \bibinfo {author} {\bibfnamefont {E.}~\bibnamefont {Tang}},\ }\bibfield
  {title} {\bibinfo {title} {Learning quantum {H}amiltonians from
  high-temperature {G}ibbs states and real-time evolutions},\ }\href
  {https://doi.org/10.1038/s41567-023-02376-x} {\bibfield  {journal} {\bibinfo
  {journal} {Nat. Phys.}\ }\textbf {\bibinfo {volume} {20}},\ \bibinfo {pages}
  {1027} (\bibinfo {year} {2024})}\BibitemShut {NoStop}%
\bibitem [{\citenamefont {Bakshi}\ \emph
  {et~al.}(2024{\natexlab{b}})\citenamefont {Bakshi}, \citenamefont {Liu},
  \citenamefont {Moitra},\ and\ \citenamefont {Tang}}]{Bakshi2024learning}%
  \BibitemOpen
  \bibfield  {author} {\bibinfo {author} {\bibfnamefont {A.}~\bibnamefont
  {Bakshi}}, \bibinfo {author} {\bibfnamefont {A.}~\bibnamefont {Liu}},
  \bibinfo {author} {\bibfnamefont {A.}~\bibnamefont {Moitra}},\ and\ \bibinfo
  {author} {\bibfnamefont {E.}~\bibnamefont {Tang}},\ }\bibfield  {title}
  {\bibinfo {title} {Learning quantum {H}amiltonians at any temperature in
  polynomial time},\ }in\ \href {https://doi.org/10.1145/3618260.3649619}
  {\emph {\bibinfo {booktitle} {Proceedings of the 56th Annual ACM Symposium on
  Theory of Computing (STOC 2024)}}}\ (\bibinfo  {publisher} {Association for
  Computing Machinery},\ \bibinfo {address} {New York},\ \bibinfo {year}
  {2024})\ pp.\ \bibinfo {pages} {1470--1477}\BibitemShut {NoStop}%
\bibitem [{\citenamefont {Chen}\ \emph
  {et~al.}(2025{\natexlab{b}})\citenamefont {Chen}, \citenamefont {Anshu},\
  and\ \citenamefont {Nguyen}}]{ChenAnshuNguyen2025}%
  \BibitemOpen
  \bibfield  {author} {\bibinfo {author} {\bibfnamefont {C.-F.}\ \bibnamefont
  {Chen}}, \bibinfo {author} {\bibfnamefont {A.}~\bibnamefont {Anshu}},\ and\
  \bibinfo {author} {\bibfnamefont {Q.~T.}\ \bibnamefont {Nguyen}},\ }\bibfield
   {title} {\bibinfo {title} {Learning quantum {G}ibbs states locally and
  efficiently},\ }\href@noop {} {\bibfield  {journal} {\bibinfo  {journal}
  {Proceedings of the 66th IEEE Annual Symposium on Foundations of Computer
  Science (FOCS)}\ } (\bibinfo {year} {2025}{\natexlab{b}})},\ \Eprint
  {https://arxiv.org/abs/2504.02706} {arXiv:2504.02706} \BibitemShut {NoStop}%
\bibitem [{\citenamefont {Christandl}\ and\ \citenamefont
  {Winter}(2004)}]{ChristandlWinter2004}%
  \BibitemOpen
  \bibfield  {author} {\bibinfo {author} {\bibfnamefont {M.}~\bibnamefont
  {Christandl}}\ and\ \bibinfo {author} {\bibfnamefont {A.}~\bibnamefont
  {Winter}},\ }\bibfield  {title} {\bibinfo {title} {``{S}quashed
  entanglement'': An additive entanglement measure},\ }\href
  {https://doi.org/10.1063/1.1643788} {\bibfield  {journal} {\bibinfo
  {journal} {J. Math. Phys.}\ }\textbf {\bibinfo {volume} {45}},\ \bibinfo
  {pages} {829} (\bibinfo {year} {2004})}\BibitemShut {NoStop}%
\bibitem [{\citenamefont {Brand{\~a}o}\ \emph {et~al.}(2011)\citenamefont
  {Brand{\~a}o}, \citenamefont {Christandl},\ and\ \citenamefont
  {Yard}}]{BCY2011}%
  \BibitemOpen
  \bibfield  {author} {\bibinfo {author} {\bibfnamefont {F.~G. S.~L.}\
  \bibnamefont {Brand{\~a}o}}, \bibinfo {author} {\bibfnamefont
  {M.}~\bibnamefont {Christandl}},\ and\ \bibinfo {author} {\bibfnamefont
  {J.}~\bibnamefont {Yard}},\ }\bibfield  {title} {\bibinfo {title} {Faithful
  squashed entanglement},\ }\href {https://doi.org/10.1007/s00220-011-1302-1}
  {\bibfield  {journal} {\bibinfo  {journal} {Commun. Math. Phys.}\ }\textbf
  {\bibinfo {volume} {306}},\ \bibinfo {pages} {805} (\bibinfo {year}
  {2011})}\BibitemShut {NoStop}%
\bibitem [{\citenamefont {Kitaev}\ and\ \citenamefont
  {Preskill}(2006)}]{KitaevPreskill2006}%
  \BibitemOpen
  \bibfield  {author} {\bibinfo {author} {\bibfnamefont {A.}~\bibnamefont
  {Kitaev}}\ and\ \bibinfo {author} {\bibfnamefont {J.}~\bibnamefont
  {Preskill}},\ }\bibfield  {title} {\bibinfo {title} {Topological entanglement
  entropy},\ }\href {https://doi.org/10.1103/PhysRevLett.96.110404} {\bibfield
  {journal} {\bibinfo  {journal} {Phys. Rev. Lett.}\ }\textbf {\bibinfo
  {volume} {96}},\ \bibinfo {pages} {110404} (\bibinfo {year}
  {2006})}\BibitemShut {NoStop}%
\bibitem [{\citenamefont {Levin}\ and\ \citenamefont
  {Wen}(2006)}]{LevinWen2006}%
  \BibitemOpen
  \bibfield  {author} {\bibinfo {author} {\bibfnamefont {M.}~\bibnamefont
  {Levin}}\ and\ \bibinfo {author} {\bibfnamefont {X.-G.}\ \bibnamefont
  {Wen}},\ }\bibfield  {title} {\bibinfo {title} {Detecting topological order
  in a ground state wave function},\ }\href
  {https://doi.org/10.1103/PhysRevLett.96.110405} {\bibfield  {journal}
  {\bibinfo  {journal} {Phys. Rev. Lett.}\ }\textbf {\bibinfo {volume} {96}},\
  \bibinfo {pages} {110405} (\bibinfo {year} {2006})}\BibitemShut {NoStop}%
\bibitem [{\citenamefont {Kim}(2012)}]{Kim2012}%
  \BibitemOpen
  \bibfield  {author} {\bibinfo {author} {\bibfnamefont {I.~H.}\ \bibnamefont
  {Kim}},\ }\bibfield  {title} {\bibinfo {title} {Perturbative analysis of
  topological entanglement entropy from conditional independence},\ }\href
  {https://doi.org/10.1103/PhysRevB.86.245116} {\bibfield  {journal} {\bibinfo
  {journal} {Phys. Rev. B}\ }\textbf {\bibinfo {volume} {86}},\ \bibinfo
  {pages} {245116} (\bibinfo {year} {2012})}\BibitemShut {NoStop}%
\bibitem [{\citenamefont {Lu}\ \emph {et~al.}(2020)\citenamefont {Lu},
  \citenamefont {Hsieh},\ and\ \citenamefont {Grover}}]{LuHsiehGrover2020}%
  \BibitemOpen
  \bibfield  {author} {\bibinfo {author} {\bibfnamefont {T.-C.}\ \bibnamefont
  {Lu}}, \bibinfo {author} {\bibfnamefont {T.~H.}\ \bibnamefont {Hsieh}},\ and\
  \bibinfo {author} {\bibfnamefont {T.}~\bibnamefont {Grover}},\ }\bibfield
  {title} {\bibinfo {title} {Detecting topological order at finite temperature
  using entanglement negativity},\ }\href
  {https://doi.org/10.1103/PhysRevLett.125.116801} {\bibfield  {journal}
  {\bibinfo  {journal} {Phys. Rev. Lett.}\ }\textbf {\bibinfo {volume} {125}},\
  \bibinfo {pages} {116801} (\bibinfo {year} {2020})}\BibitemShut {NoStop}%
\bibitem [{\citenamefont {Sang}\ and\ \citenamefont
  {Hsieh}(2025)}]{SangHsieh2025}%
  \BibitemOpen
  \bibfield  {author} {\bibinfo {author} {\bibfnamefont {S.}~\bibnamefont
  {Sang}}\ and\ \bibinfo {author} {\bibfnamefont {T.~H.}\ \bibnamefont
  {Hsieh}},\ }\bibfield  {title} {\bibinfo {title} {Stability of mixed-state
  quantum phases via finite {M}arkov length},\ }\href
  {https://doi.org/10.1103/PhysRevLett.134.070403} {\bibfield  {journal}
  {\bibinfo  {journal} {Phys. Rev. Lett.}\ }\textbf {\bibinfo {volume} {134}},\
  \bibinfo {pages} {070403} (\bibinfo {year} {2025})}\BibitemShut {NoStop}%
\bibitem [{\citenamefont {Lee}\ \emph {et~al.}(2024)\citenamefont {Lee},
  \citenamefont {Oh}, \citenamefont {Wong}, \citenamefont {Chen},\ and\
  \citenamefont {Jiang}}]{Lee2024}%
  \BibitemOpen
  \bibfield  {author} {\bibinfo {author} {\bibfnamefont {S.-u.}\ \bibnamefont
  {Lee}}, \bibinfo {author} {\bibfnamefont {C.}~\bibnamefont {Oh}}, \bibinfo
  {author} {\bibfnamefont {Y.}~\bibnamefont {Wong}}, \bibinfo {author}
  {\bibfnamefont {S.}~\bibnamefont {Chen}},\ and\ \bibinfo {author}
  {\bibfnamefont {L.}~\bibnamefont {Jiang}},\ }\bibfield  {title} {\bibinfo
  {title} {Universal spreading of conditional mutual information in noisy
  random circuits},\ }\href {https://doi.org/10.1103/PhysRevLett.133.200402}
  {\bibfield  {journal} {\bibinfo  {journal} {Phys. Rev. Lett.}\ }\textbf
  {\bibinfo {volume} {133}},\ \bibinfo {pages} {200402} (\bibinfo {year}
  {2024})}\BibitemShut {NoStop}%
\bibitem [{\citenamefont {Zhang}\ and\ \citenamefont
  {Gopalakrishnan}(2024)}]{ZhangGopalakrishnan2024}%
  \BibitemOpen
  \bibfield  {author} {\bibinfo {author} {\bibfnamefont {Y.}~\bibnamefont
  {Zhang}}\ and\ \bibinfo {author} {\bibfnamefont {S.}~\bibnamefont
  {Gopalakrishnan}},\ }\bibfield  {title} {\bibinfo {title} {Nonlocal growth of
  quantum conditional mutual information under decoherence},\ }\href
  {https://doi.org/10.1103/PhysRevA.110.032426} {\bibfield  {journal} {\bibinfo
   {journal} {Phys. Rev. A}\ }\textbf {\bibinfo {volume} {110}},\ \bibinfo
  {pages} {032426} (\bibinfo {year} {2024})}\BibitemShut {NoStop}%
\bibitem [{\citenamefont {Yang}\ \emph {et~al.}(2026)\citenamefont {Yang},
  \citenamefont {Shi},\ and\ \citenamefont {Lee}}]{YangShiLee2025}%
  \BibitemOpen
  \bibfield  {author} {\bibinfo {author} {\bibfnamefont {T.-H.}\ \bibnamefont
  {Yang}}, \bibinfo {author} {\bibfnamefont {B.}~\bibnamefont {Shi}},\ and\
  \bibinfo {author} {\bibfnamefont {J.~Y.}\ \bibnamefont {Lee}},\ }\bibfield
  {title} {\bibinfo {title} {Topological mixed states: Phases of matter from
  axiomatic approaches},\ }\href {https://doi.org/10.1103/3bpt-f9pd} {\bibfield
   {journal} {\bibinfo  {journal} {Phys. Rev. X}\ }\textbf {\bibinfo {volume}
  {16}},\ \bibinfo {pages} {041002} (\bibinfo {year} {2026})}\BibitemShut
  {NoStop}%
\bibitem [{\citenamefont {Kim}\ \emph {et~al.}(2026)\citenamefont {Kim},
  \citenamefont {Yang},\ and\ \citenamefont {Lee}}]{KimYangLee2026}%
  \BibitemOpen
  \bibfield  {author} {\bibinfo {author} {\bibfnamefont {A.~D.}\ \bibnamefont
  {Kim}}, \bibinfo {author} {\bibfnamefont {T.~H.}\ \bibnamefont {Yang}},\ and\
  \bibinfo {author} {\bibfnamefont {J.~Y.}\ \bibnamefont {Lee}},\ }\href@noop
  {} {\bibinfo {title} {High-temperature {G}ibbs states are uniformly
  {M}arkovian and trivial}} (\bibinfo {year} {2026}),\ \Eprint
  {https://arxiv.org/abs/2611.26626} {arXiv:2611.26626} \BibitemShut {NoStop}%
\bibitem [{\citenamefont {Lauritzen}(1996)}]{Lauritzen1996}%
  \BibitemOpen
  \bibfield  {author} {\bibinfo {author} {\bibfnamefont {S.~L.}\ \bibnamefont
  {Lauritzen}},\ }\href@noop {} {\emph {\bibinfo {title} {Graphical Models}}}\
  (\bibinfo  {publisher} {Clarendon Press},\ \bibinfo {address} {Oxford},\
  \bibinfo {year} {1996})\BibitemShut {NoStop}%
\bibitem [{\citenamefont {Svetlichnyy}\ and\ \citenamefont
  {Kennedy}(2022)}]{SvetlichnyyKennedy2022}%
  \BibitemOpen
  \bibfield  {author} {\bibinfo {author} {\bibfnamefont {P.}~\bibnamefont
  {Svetlichnyy}}\ and\ \bibinfo {author} {\bibfnamefont {T.~A.~B.}\
  \bibnamefont {Kennedy}},\ }\bibfield  {title} {\bibinfo {title} {Decay of
  quantum conditional mutual information for purely generated finitely
  correlated states},\ }\href {https://doi.org/10.1063/5.0085358} {\bibfield
  {journal} {\bibinfo  {journal} {J. Math. Phys.}\ }\textbf {\bibinfo {volume}
  {63}},\ \bibinfo {pages} {072201} (\bibinfo {year} {2022})}\BibitemShut
  {NoStop}%
\bibitem [{\citenamefont {Alhambra}\ \emph {et~al.}(2026)\citenamefont
  {Alhambra}, \citenamefont {Capel}, \citenamefont {Gondolf}, \citenamefont
  {{Ruiz-de-Alarc{\'o}n}},\ and\ \citenamefont {Scalet}}]{Gondolf2024}%
  \BibitemOpen
  \bibfield  {author} {\bibinfo {author} {\bibfnamefont {{\'A}.~M.}\
  \bibnamefont {Alhambra}}, \bibinfo {author} {\bibfnamefont
  {{\'A}.}~\bibnamefont {Capel}}, \bibinfo {author} {\bibfnamefont
  {P.}~\bibnamefont {Gondolf}}, \bibinfo {author} {\bibfnamefont
  {A.}~\bibnamefont {{Ruiz-de-Alarc{\'o}n}}},\ and\ \bibinfo {author}
  {\bibfnamefont {S.~O.}\ \bibnamefont {Scalet}},\ }\bibfield  {title}
  {\bibinfo {title} {Conditional independence of {1D} {G}ibbs states with
  applications to efficient learning},\ }\bibfield  {journal} {\bibinfo
  {journal} {Ann. Henri Poincar{\'e}}\ }\href
  {https://doi.org/10.1007/s00023-026-01655-6} {10.1007/s00023-026-01655-6}
  (\bibinfo {year} {2026}),\ \Eprint {https://arxiv.org/abs/2402.18500}
  {arXiv:2402.18500} \BibitemShut {NoStop}%
\bibitem [{\citenamefont {Yang}(2026)}]{Yang2026}%
  \BibitemOpen
  \bibfield  {author} {\bibinfo {author} {\bibfnamefont {T.~H.}\ \bibnamefont
  {Yang}},\ }\href@noop {} {\bibinfo {title} {Improved estimate of local
  {M}arkovianity for quantum {G}ibbs states}} (\bibinfo {year} {2026}),\
  \Eprint {https://arxiv.org/abs/2609.38007} {arXiv:2609.38007} \BibitemShut
  {NoStop}%
\bibitem [{\citenamefont {Chen}(2026)}]{Chen2026strong}%
  \BibitemOpen
  \bibfield  {author} {\bibinfo {author} {\bibfnamefont {C.-F.}\ \bibnamefont
  {Chen}},\ }\href@noop {} {\bibinfo {title} {Note on strong quantum {M}arkov
  properties}} (\bibinfo {year} {2026}),\ \Eprint
  {https://arxiv.org/abs/2605.02877} {arXiv:2605.02877} \BibitemShut {NoStop}%
\bibitem [{\citenamefont {Bakshi}\ \emph {et~al.}(2025)\citenamefont {Bakshi},
  \citenamefont {Liu}, \citenamefont {Moitra},\ and\ \citenamefont
  {Tang}}]{BLMT2025dobrushin}%
  \BibitemOpen
  \bibfield  {author} {\bibinfo {author} {\bibfnamefont {A.}~\bibnamefont
  {Bakshi}}, \bibinfo {author} {\bibfnamefont {A.}~\bibnamefont {Liu}},
  \bibinfo {author} {\bibfnamefont {A.}~\bibnamefont {Moitra}},\ and\ \bibinfo
  {author} {\bibfnamefont {E.}~\bibnamefont {Tang}},\ }\href@noop {} {\bibinfo
  {title} {A {D}obrushin condition for quantum {M}arkov chains: Rapid mixing
  and conditional mutual information at high temperature}} (\bibinfo {year}
  {2025}),\ \Eprint {https://arxiv.org/abs/2510.08542} {arXiv:2510.08542}
  \BibitemShut {NoStop}%
\bibitem [{\citenamefont {Kato}\ and\ \citenamefont
  {Kuwahara}(2025)}]{KatoKuwahara2025}%
  \BibitemOpen
  \bibfield  {author} {\bibinfo {author} {\bibfnamefont {K.}~\bibnamefont
  {Kato}}\ and\ \bibinfo {author} {\bibfnamefont {T.}~\bibnamefont
  {Kuwahara}},\ }\href@noop {} {\bibinfo {title} {Clustering of conditional
  mutual information via quantum belief-propagation channels}} (\bibinfo {year}
  {2025}),\ \Eprint {https://arxiv.org/abs/2504.02235} {arXiv:2504.02235}
  \BibitemShut {NoStop}%
\bibitem [{\citenamefont {Rosa-Ruiz}\ \emph {et~al.}(2026)\citenamefont
  {Rosa-Ruiz}, \citenamefont {Scandi}, \citenamefont {Capel},\ and\
  \citenamefont {Alhambra}}]{RosaRuiz2026}%
  \BibitemOpen
  \bibfield  {author} {\bibinfo {author} {\bibfnamefont {P.}~\bibnamefont
  {Rosa-Ruiz}}, \bibinfo {author} {\bibfnamefont {M.}~\bibnamefont {Scandi}},
  \bibinfo {author} {\bibfnamefont {{\'A}.}~\bibnamefont {Capel}},\ and\
  \bibinfo {author} {\bibfnamefont {{\'A}.~M.}\ \bibnamefont {Alhambra}},\
  }\href@noop {} {\bibinfo {title} {Static features from mixing in short- and
  long-range {L}indbladians: {M}arkov property and correlations}} (\bibinfo
  {year} {2026}),\ \Eprint {https://arxiv.org/abs/2606.28054}
  {arXiv:2606.28054} \BibitemShut {NoStop}%
\bibitem [{\citenamefont {Nishikawa}\ and\ \citenamefont
  {Kuwahara}(2026)}]{QBP2D}%
  \BibitemOpen
  \bibfield  {author} {\bibinfo {author} {\bibfnamefont {H.}~\bibnamefont
  {Nishikawa}}\ and\ \bibinfo {author} {\bibfnamefont {T.}~\bibnamefont
  {Kuwahara}},\ }\href@noop {} {\bibinfo {title} {Global {M}arkovianity of
  two-dimensional quantum {G}ibbs states: {Q}uasi-locality of quantum belief
  propagation and its limitations}} (\bibinfo {year} {2026}),\ \Eprint
  {https://arxiv.org/abs/2612.25936} {arXiv:2612.25936} \BibitemShut {NoStop}%
\bibitem [{\citenamefont {Hastings}(2007)}]{HastingsQBP2007}%
  \BibitemOpen
  \bibfield  {author} {\bibinfo {author} {\bibfnamefont {M.~B.}\ \bibnamefont
  {Hastings}},\ }\bibfield  {title} {\bibinfo {title} {Quantum belief
  propagation: An algorithm for thermal quantum systems},\ }\href
  {https://doi.org/10.1103/PhysRevB.76.201102} {\bibfield  {journal} {\bibinfo
  {journal} {Phys. Rev. B}\ }\textbf {\bibinfo {volume} {76}},\ \bibinfo
  {pages} {201102(R)} (\bibinfo {year} {2007})}\BibitemShut {NoStop}%
\bibitem [{\citenamefont {Bouch}(2015)}]{Bouch2015}%
  \BibitemOpen
  \bibfield  {author} {\bibinfo {author} {\bibfnamefont {G.}~\bibnamefont
  {Bouch}},\ }\bibfield  {title} {\bibinfo {title} {Complex-time singularity
  and locality estimates for quantum lattice systems},\ }\href
  {https://doi.org/10.1063/1.4936209} {\bibfield  {journal} {\bibinfo
  {journal} {J. Math. Phys.}\ }\textbf {\bibinfo {volume} {56}},\ \bibinfo
  {pages} {123303} (\bibinfo {year} {2015})}\BibitemShut {NoStop}%
\bibitem [{\citenamefont {Lieb}\ and\ \citenamefont
  {Robinson}(1972)}]{LiebRobinson1972}%
  \BibitemOpen
  \bibfield  {author} {\bibinfo {author} {\bibfnamefont {E.~H.}\ \bibnamefont
  {Lieb}}\ and\ \bibinfo {author} {\bibfnamefont {D.~W.}\ \bibnamefont
  {Robinson}},\ }\bibfield  {title} {\bibinfo {title} {The finite group
  velocity of quantum spin systems},\ }\href
  {https://doi.org/10.1007/BF01645779} {\bibfield  {journal} {\bibinfo
  {journal} {Commun. Math. Phys.}\ }\textbf {\bibinfo {volume} {28}},\ \bibinfo
  {pages} {251} (\bibinfo {year} {1972})}\BibitemShut {NoStop}%
\bibitem [{\citenamefont {Bravyi}\ \emph {et~al.}(2006)\citenamefont {Bravyi},
  \citenamefont {Hastings},\ and\ \citenamefont {Verstraete}}]{BHV2006}%
  \BibitemOpen
  \bibfield  {author} {\bibinfo {author} {\bibfnamefont {S.}~\bibnamefont
  {Bravyi}}, \bibinfo {author} {\bibfnamefont {M.~B.}\ \bibnamefont
  {Hastings}},\ and\ \bibinfo {author} {\bibfnamefont {F.}~\bibnamefont
  {Verstraete}},\ }\bibfield  {title} {\bibinfo {title} {Lieb-{R}obinson bounds
  and the generation of correlations and topological quantum order},\ }\href
  {https://doi.org/10.1103/PhysRevLett.97.050401} {\bibfield  {journal}
  {\bibinfo  {journal} {Phys. Rev. Lett.}\ }\textbf {\bibinfo {volume} {97}},\
  \bibinfo {pages} {050401} (\bibinfo {year} {2006})}\BibitemShut {NoStop}%
\bibitem [{\citenamefont {Nachtergaele}\ and\ \citenamefont
  {Sims}(2006)}]{NachtergaeleSims2006}%
  \BibitemOpen
  \bibfield  {author} {\bibinfo {author} {\bibfnamefont {B.}~\bibnamefont
  {Nachtergaele}}\ and\ \bibinfo {author} {\bibfnamefont {R.}~\bibnamefont
  {Sims}},\ }\bibfield  {title} {\bibinfo {title} {Lieb-{R}obinson bounds and
  the exponential clustering theorem},\ }\href
  {https://doi.org/10.1007/s00220-006-1556-1} {\bibfield  {journal} {\bibinfo
  {journal} {Commun. Math. Phys.}\ }\textbf {\bibinfo {volume} {265}},\
  \bibinfo {pages} {119} (\bibinfo {year} {2006})}\BibitemShut {NoStop}%
\bibitem [{\citenamefont {Hastings}\ and\ \citenamefont
  {Koma}(2006)}]{HastingsKoma2006}%
  \BibitemOpen
  \bibfield  {author} {\bibinfo {author} {\bibfnamefont {M.~B.}\ \bibnamefont
  {Hastings}}\ and\ \bibinfo {author} {\bibfnamefont {T.}~\bibnamefont
  {Koma}},\ }\bibfield  {title} {\bibinfo {title} {Spectral gap and exponential
  decay of correlations},\ }\href {https://doi.org/10.1007/s00220-006-0030-4}
  {\bibfield  {journal} {\bibinfo  {journal} {Commun. Math. Phys.}\ }\textbf
  {\bibinfo {volume} {265}},\ \bibinfo {pages} {781} (\bibinfo {year}
  {2006})}\BibitemShut {NoStop}%
\bibitem [{\citenamefont {Chen}\ \emph {et~al.}(2023)\citenamefont {Chen},
  \citenamefont {Lucas},\ and\ \citenamefont {Yin}}]{ChenLucasYin2023}%
  \BibitemOpen
  \bibfield  {author} {\bibinfo {author} {\bibfnamefont {C.-F.~A.}\
  \bibnamefont {Chen}}, \bibinfo {author} {\bibfnamefont {A.}~\bibnamefont
  {Lucas}},\ and\ \bibinfo {author} {\bibfnamefont {C.}~\bibnamefont {Yin}},\
  }\bibfield  {title} {\bibinfo {title} {Speed limits and locality in many-body
  quantum dynamics},\ }\href {https://doi.org/10.1088/1361-6633/acfaae}
  {\bibfield  {journal} {\bibinfo  {journal} {Rep. Prog. Phys.}\ }\textbf
  {\bibinfo {volume} {86}},\ \bibinfo {pages} {116001} (\bibinfo {year}
  {2023})}\BibitemShut {NoStop}%
\bibitem [{\citenamefont {Hastings}(2004{\natexlab{a}})}]{Hastings2004LSM}%
  \BibitemOpen
  \bibfield  {author} {\bibinfo {author} {\bibfnamefont {M.~B.}\ \bibnamefont
  {Hastings}},\ }\bibfield  {title} {\bibinfo {title}
  {{L}ieb-{S}chultz-{M}attis in higher dimensions},\ }\href
  {https://doi.org/10.1103/PhysRevB.69.104431} {\bibfield  {journal} {\bibinfo
  {journal} {Phys. Rev. B}\ }\textbf {\bibinfo {volume} {69}},\ \bibinfo
  {pages} {104431} (\bibinfo {year} {2004}{\natexlab{a}})}\BibitemShut
  {NoStop}%
\bibitem [{\citenamefont
  {Hastings}(2004{\natexlab{b}})}]{Hastings2004locality}%
  \BibitemOpen
  \bibfield  {author} {\bibinfo {author} {\bibfnamefont {M.~B.}\ \bibnamefont
  {Hastings}},\ }\bibfield  {title} {\bibinfo {title} {Locality in quantum and
  {M}arkov dynamics on lattices and networks},\ }\href
  {https://doi.org/10.1103/PhysRevLett.93.140402} {\bibfield  {journal}
  {\bibinfo  {journal} {Phys. Rev. Lett.}\ }\textbf {\bibinfo {volume} {93}},\
  \bibinfo {pages} {140402} (\bibinfo {year} {2004}{\natexlab{b}})}\BibitemShut
  {NoStop}%
\bibitem [{\citenamefont {Hastings}\ and\ \citenamefont
  {Wen}(2005)}]{HastingsWen2005}%
  \BibitemOpen
  \bibfield  {author} {\bibinfo {author} {\bibfnamefont {M.~B.}\ \bibnamefont
  {Hastings}}\ and\ \bibinfo {author} {\bibfnamefont {X.-G.}\ \bibnamefont
  {Wen}},\ }\bibfield  {title} {\bibinfo {title} {Quasiadiabatic continuation
  of quantum states: The stability of topological ground-state degeneracy and
  emergent gauge invariance},\ }\href
  {https://doi.org/10.1103/PhysRevB.72.045141} {\bibfield  {journal} {\bibinfo
  {journal} {Phys. Rev. B}\ }\textbf {\bibinfo {volume} {72}},\ \bibinfo
  {pages} {045141} (\bibinfo {year} {2005})}\BibitemShut {NoStop}%
\bibitem [{\citenamefont {Osborne}(2007)}]{Osborne2007}%
  \BibitemOpen
  \bibfield  {author} {\bibinfo {author} {\bibfnamefont {T.~J.}\ \bibnamefont
  {Osborne}},\ }\bibfield  {title} {\bibinfo {title} {Simulating adiabatic
  evolution of gapped spin systems},\ }\href
  {https://doi.org/10.1103/PhysRevA.75.032321} {\bibfield  {journal} {\bibinfo
  {journal} {Phys. Rev. A}\ }\textbf {\bibinfo {volume} {75}},\ \bibinfo
  {pages} {032321} (\bibinfo {year} {2007})}\BibitemShut {NoStop}%
\bibitem [{\citenamefont {Bachmann}\ \emph {et~al.}(2012)\citenamefont
  {Bachmann}, \citenamefont {Michalakis}, \citenamefont {Nachtergaele},\ and\
  \citenamefont {Sims}}]{BMNS2012}%
  \BibitemOpen
  \bibfield  {author} {\bibinfo {author} {\bibfnamefont {S.}~\bibnamefont
  {Bachmann}}, \bibinfo {author} {\bibfnamefont {S.}~\bibnamefont
  {Michalakis}}, \bibinfo {author} {\bibfnamefont {B.}~\bibnamefont
  {Nachtergaele}},\ and\ \bibinfo {author} {\bibfnamefont {R.}~\bibnamefont
  {Sims}},\ }\bibfield  {title} {\bibinfo {title} {Automorphic equivalence
  within gapped phases of quantum lattice systems},\ }\href
  {https://doi.org/10.1007/s00220-011-1380-0} {\bibfield  {journal} {\bibinfo
  {journal} {Commun. Math. Phys.}\ }\textbf {\bibinfo {volume} {309}},\
  \bibinfo {pages} {835} (\bibinfo {year} {2012})}\BibitemShut {NoStop}%
\bibitem [{\citenamefont {Hastings}(2004{\natexlab{c}})}]{Hastings2004Fermi}%
  \BibitemOpen
  \bibfield  {author} {\bibinfo {author} {\bibfnamefont {M.~B.}\ \bibnamefont
  {Hastings}},\ }\bibfield  {title} {\bibinfo {title} {Decay of correlations in
  {F}ermi systems at nonzero temperature},\ }\href
  {https://doi.org/10.1103/PhysRevLett.93.126402} {\bibfield  {journal}
  {\bibinfo  {journal} {Phys. Rev. Lett.}\ }\textbf {\bibinfo {volume} {93}},\
  \bibinfo {pages} {126402} (\bibinfo {year} {2004}{\natexlab{c}})}\BibitemShut
  {NoStop}%
\bibitem [{\citenamefont {Haah}\ \emph {et~al.}(2023)\citenamefont {Haah},
  \citenamefont {Hastings}, \citenamefont {Kothari},\ and\ \citenamefont
  {Low}}]{HHKL2021}%
  \BibitemOpen
  \bibfield  {author} {\bibinfo {author} {\bibfnamefont {J.}~\bibnamefont
  {Haah}}, \bibinfo {author} {\bibfnamefont {M.~B.}\ \bibnamefont {Hastings}},
  \bibinfo {author} {\bibfnamefont {R.}~\bibnamefont {Kothari}},\ and\ \bibinfo
  {author} {\bibfnamefont {G.~H.}\ \bibnamefont {Low}},\ }\bibfield  {title}
  {\bibinfo {title} {Quantum algorithm for simulating real time evolution of
  lattice {H}amiltonians},\ }\href {https://doi.org/10.1137/18M1231511}
  {\bibfield  {journal} {\bibinfo  {journal} {SIAM J. Comput.}\ }\textbf
  {\bibinfo {volume} {52}},\ \bibinfo {eid} {FOCS18-250} (\bibinfo {year}
  {2023})}\BibitemShut {NoStop}%
\bibitem [{\citenamefont {Schuch}\ \emph {et~al.}(2011)\citenamefont {Schuch},
  \citenamefont {Harrison}, \citenamefont {Osborne},\ and\ \citenamefont
  {Eisert}}]{SHOE2011}%
  \BibitemOpen
  \bibfield  {author} {\bibinfo {author} {\bibfnamefont {N.}~\bibnamefont
  {Schuch}}, \bibinfo {author} {\bibfnamefont {S.~K.}\ \bibnamefont
  {Harrison}}, \bibinfo {author} {\bibfnamefont {T.~J.}\ \bibnamefont
  {Osborne}},\ and\ \bibinfo {author} {\bibfnamefont {J.}~\bibnamefont
  {Eisert}},\ }\bibfield  {title} {\bibinfo {title} {Information propagation
  for interacting-particle systems},\ }\href
  {https://doi.org/10.1103/PhysRevA.84.032309} {\bibfield  {journal} {\bibinfo
  {journal} {Phys. Rev. A}\ }\textbf {\bibinfo {volume} {84}},\ \bibinfo
  {pages} {032309} (\bibinfo {year} {2011})}\BibitemShut {NoStop}%
\bibitem [{\citenamefont {Castelnovo}\ and\ \citenamefont
  {Chamon}(2008)}]{Castelnovo2008}%
  \BibitemOpen
  \bibfield  {author} {\bibinfo {author} {\bibfnamefont {C.}~\bibnamefont
  {Castelnovo}}\ and\ \bibinfo {author} {\bibfnamefont {C.}~\bibnamefont
  {Chamon}},\ }\bibfield  {title} {\bibinfo {title} {Topological order in a
  three-dimensional toric code at finite temperature},\ }\href
  {https://doi.org/10.1103/PhysRevB.78.155120} {\bibfield  {journal} {\bibinfo
  {journal} {Phys. Rev. B}\ }\textbf {\bibinfo {volume} {78}},\ \bibinfo
  {pages} {155120} (\bibinfo {year} {2008})}\BibitemShut {NoStop}%
\bibitem [{\citenamefont {Hastings}(2011)}]{Hastings2011}%
  \BibitemOpen
  \bibfield  {author} {\bibinfo {author} {\bibfnamefont {M.~B.}\ \bibnamefont
  {Hastings}},\ }\bibfield  {title} {\bibinfo {title} {Topological order at
  nonzero temperature},\ }\href
  {https://doi.org/10.1103/PhysRevLett.107.210501} {\bibfield  {journal}
  {\bibinfo  {journal} {Phys. Rev. Lett.}\ }\textbf {\bibinfo {volume} {107}},\
  \bibinfo {pages} {210501} (\bibinfo {year} {2011})}\BibitemShut {NoStop}%
\bibitem [{\citenamefont {Calabrese}\ and\ \citenamefont
  {Cardy}(2004)}]{CalabreseCardy2004}%
  \BibitemOpen
  \bibfield  {author} {\bibinfo {author} {\bibfnamefont {P.}~\bibnamefont
  {Calabrese}}\ and\ \bibinfo {author} {\bibfnamefont {J.}~\bibnamefont
  {Cardy}},\ }\bibfield  {title} {\bibinfo {title} {Entanglement entropy and
  quantum field theory},\ }\href
  {https://doi.org/10.1088/1742-5468/2004/06/P06002} {\bibfield  {journal}
  {\bibinfo  {journal} {J. Stat. Mech.}\ }\textbf {\bibinfo {volume} {2004}},\
  \bibinfo {pages} {P06002} (\bibinfo {year} {2004})}\BibitemShut {NoStop}%
\bibitem [{\citenamefont {Calabrese}\ and\ \citenamefont
  {Cardy}(2009)}]{CalabreseCardy2009}%
  \BibitemOpen
  \bibfield  {author} {\bibinfo {author} {\bibfnamefont {P.}~\bibnamefont
  {Calabrese}}\ and\ \bibinfo {author} {\bibfnamefont {J.}~\bibnamefont
  {Cardy}},\ }\bibfield  {title} {\bibinfo {title} {Entanglement entropy and
  conformal field theory},\ }\href
  {https://doi.org/10.1088/1751-8113/42/50/504005} {\bibfield  {journal}
  {\bibinfo  {journal} {J. Phys. A}\ }\textbf {\bibinfo {volume} {42}},\
  \bibinfo {pages} {504005} (\bibinfo {year} {2009})}\BibitemShut {NoStop}%
\bibitem [{\citenamefont {Li}\ and\ \citenamefont
  {Winter}(2014)}]{LiWinter2014}%
  \BibitemOpen
  \bibfield  {author} {\bibinfo {author} {\bibfnamefont {K.}~\bibnamefont
  {Li}}\ and\ \bibinfo {author} {\bibfnamefont {A.}~\bibnamefont {Winter}},\
  }\bibfield  {title} {\bibinfo {title} {Relative entropy and squashed
  entanglement},\ }\href {https://doi.org/10.1007/s00220-013-1871-2} {\bibfield
   {journal} {\bibinfo  {journal} {Commun. Math. Phys.}\ }\textbf {\bibinfo
  {volume} {326}},\ \bibinfo {pages} {63} (\bibinfo {year} {2014})}\BibitemShut
  {NoStop}%
\bibitem [{SM()}]{SM}%
  \BibitemOpen
  \href@noop {} {}\bibinfo {note} {See Supplemental Material for the complete proofs of all statements and the
  explicit constants, which includes
  Refs.~\cite{Hirschman1952,SBT2017,KuwaharaSaito2020,Tran2021}}\BibitemShut
  {NoStop}%
\bibitem [{\citenamefont {Hirschman}(1952)}]{Hirschman1952}%
  \BibitemOpen
  \bibfield  {author} {\bibinfo {author} {\bibfnamefont {I.~I.}\ \bibnamefont
  {Hirschman}},\ }\bibfield  {title} {\bibinfo {title} {A convexity theorem for
  certain groups of transformations},\ }\href@noop {} {\bibfield  {journal}
  {\bibinfo  {journal} {J. Anal. Math.}\ }\textbf {\bibinfo {volume} {2}},\
  \bibinfo {pages} {209} (\bibinfo {year} {1952})}\BibitemShut {NoStop}%
\bibitem [{\citenamefont {Sutter}\ \emph {et~al.}(2017)\citenamefont {Sutter},
  \citenamefont {Berta},\ and\ \citenamefont {Tomamichel}}]{SBT2017}%
  \BibitemOpen
  \bibfield  {author} {\bibinfo {author} {\bibfnamefont {D.}~\bibnamefont
  {Sutter}}, \bibinfo {author} {\bibfnamefont {M.}~\bibnamefont {Berta}},\ and\
  \bibinfo {author} {\bibfnamefont {M.}~\bibnamefont {Tomamichel}},\ }\bibfield
   {title} {\bibinfo {title} {Multivariate trace inequalities},\ }\href
  {https://doi.org/10.1007/s00220-016-2778-5} {\bibfield  {journal} {\bibinfo
  {journal} {Commun. Math. Phys.}\ }\textbf {\bibinfo {volume} {352}},\
  \bibinfo {pages} {37} (\bibinfo {year} {2017})}\BibitemShut {NoStop}%
\bibitem [{\citenamefont {Kuwahara}\ and\ \citenamefont
  {Saito}(2020)}]{KuwaharaSaito2020}%
  \BibitemOpen
  \bibfield  {author} {\bibinfo {author} {\bibfnamefont {T.}~\bibnamefont
  {Kuwahara}}\ and\ \bibinfo {author} {\bibfnamefont {K.}~\bibnamefont
  {Saito}},\ }\bibfield  {title} {\bibinfo {title} {Strictly linear light cones
  in long-range interacting systems of arbitrary dimensions},\ }\href
  {https://doi.org/10.1103/PhysRevX.10.031010} {\bibfield  {journal} {\bibinfo
  {journal} {Phys. Rev. X}\ }\textbf {\bibinfo {volume} {10}},\ \bibinfo
  {pages} {031010} (\bibinfo {year} {2020})}\BibitemShut {NoStop}%
\bibitem [{\citenamefont {Tran}\ \emph {et~al.}(2021)\citenamefont {Tran},
  \citenamefont {Guo}, \citenamefont {Baldwin}, \citenamefont {Ehrenberg},
  \citenamefont {Gorshkov},\ and\ \citenamefont {Lucas}}]{Tran2021}%
  \BibitemOpen
  \bibfield  {author} {\bibinfo {author} {\bibfnamefont {M.~C.}\ \bibnamefont
  {Tran}}, \bibinfo {author} {\bibfnamefont {A.~Y.}\ \bibnamefont {Guo}},
  \bibinfo {author} {\bibfnamefont {C.~L.}\ \bibnamefont {Baldwin}}, \bibinfo
  {author} {\bibfnamefont {A.}~\bibnamefont {Ehrenberg}}, \bibinfo {author}
  {\bibfnamefont {A.~V.}\ \bibnamefont {Gorshkov}},\ and\ \bibinfo {author}
  {\bibfnamefont {A.}~\bibnamefont {Lucas}},\ }\bibfield  {title} {\bibinfo
  {title} {Lieb-{R}obinson light cone for power-law interactions},\ }\href
  {https://doi.org/10.1103/PhysRevLett.127.160401} {\bibfield  {journal}
  {\bibinfo  {journal} {Phys. Rev. Lett.}\ }\textbf {\bibinfo {volume} {127}},\
  \bibinfo {pages} {160401} (\bibinfo {year} {2021})}\BibitemShut {NoStop}%
\bibitem [{\citenamefont {Lieb}\ and\ \citenamefont
  {Ruskai}(1973)}]{LiebRuskai1973}%
  \BibitemOpen
  \bibfield  {author} {\bibinfo {author} {\bibfnamefont {E.~H.}\ \bibnamefont
  {Lieb}}\ and\ \bibinfo {author} {\bibfnamefont {M.~B.}\ \bibnamefont
  {Ruskai}},\ }\bibfield  {title} {\bibinfo {title} {Proof of the strong
  subadditivity of quantum-mechanical entropy},\ }\href
  {https://doi.org/10.1063/1.1666274} {\bibfield  {journal} {\bibinfo
  {journal} {J. Math. Phys.}\ }\textbf {\bibinfo {volume} {14}},\ \bibinfo
  {pages} {1938} (\bibinfo {year} {1973})}\BibitemShut {NoStop}%
\bibitem [{\citenamefont {Poulin}\ and\ \citenamefont
  {Hastings}(2011)}]{PoulinHastings2011}%
  \BibitemOpen
  \bibfield  {author} {\bibinfo {author} {\bibfnamefont {D.}~\bibnamefont
  {Poulin}}\ and\ \bibinfo {author} {\bibfnamefont {M.~B.}\ \bibnamefont
  {Hastings}},\ }\bibfield  {title} {\bibinfo {title} {Markov entropy
  decomposition: A variational dual for quantum belief propagation},\ }\href
  {https://doi.org/10.1103/PhysRevLett.106.080403} {\bibfield  {journal}
  {\bibinfo  {journal} {Phys. Rev. Lett.}\ }\textbf {\bibinfo {volume} {106}},\
  \bibinfo {pages} {080403} (\bibinfo {year} {2011})}\BibitemShut {NoStop}%
\bibitem [{\citenamefont {Talkner}\ and\ \citenamefont
  {H{\"a}nggi}(2020)}]{TalknerHanggi2020}%
  \BibitemOpen
  \bibfield  {author} {\bibinfo {author} {\bibfnamefont {P.}~\bibnamefont
  {Talkner}}\ and\ \bibinfo {author} {\bibfnamefont {P.}~\bibnamefont
  {H{\"a}nggi}},\ }\bibfield  {title} {\bibinfo {title} {Colloquium:
  Statistical mechanics and thermodynamics at strong coupling: Quantum and
  classical},\ }\href {https://doi.org/10.1103/RevModPhys.92.041002} {\bibfield
   {journal} {\bibinfo  {journal} {Rev. Mod. Phys.}\ }\textbf {\bibinfo
  {volume} {92}},\ \bibinfo {pages} {041002} (\bibinfo {year}
  {2020})}\BibitemShut {NoStop}%
\bibitem [{\citenamefont {Zhang}\ and\ \citenamefont
  {Gopalakrishnan}(2025)}]{ZhangGopalakrishnan2025stab}%
  \BibitemOpen
  \bibfield  {author} {\bibinfo {author} {\bibfnamefont {Y.~F.}\ \bibnamefont
  {Zhang}}\ and\ \bibinfo {author} {\bibfnamefont {S.}~\bibnamefont
  {Gopalakrishnan}},\ }\href@noop {} {\bibinfo {title} {Stability of
  mixed-state phases under weak decoherence}} (\bibinfo {year} {2025}),\
  \Eprint {https://arxiv.org/abs/2511.01976} {arXiv:2511.01976} \BibitemShut
  {NoStop}%
\bibitem [{\citenamefont {Li}\ and\ \citenamefont
  {Haldane}(2008)}]{LiHaldane2008}%
  \BibitemOpen
  \bibfield  {author} {\bibinfo {author} {\bibfnamefont {H.}~\bibnamefont
  {Li}}\ and\ \bibinfo {author} {\bibfnamefont {F.~D.~M.}\ \bibnamefont
  {Haldane}},\ }\bibfield  {title} {\bibinfo {title} {Entanglement spectrum as
  a generalization of entanglement entropy: Identification of topological order
  in non-{A}belian fractional quantum {H}all effect states},\ }\href
  {https://doi.org/10.1103/PhysRevLett.101.010504} {\bibfield  {journal}
  {\bibinfo  {journal} {Phys. Rev. Lett.}\ }\textbf {\bibinfo {volume} {101}},\
  \bibinfo {pages} {010504} (\bibinfo {year} {2008})}\BibitemShut {NoStop}%
\bibitem [{\citenamefont {Kim}()}]{IKim2026}%
  \BibitemOpen
  \bibfield  {author} {\bibinfo {author} {\bibfnamefont {I.~H.}\ \bibnamefont
  {Kim}},\ }\href@noop {} {\bibinfo {title} {Global {M}arkov property of
  quantum {G}ibbs states}},\ \bibinfo {note} {to appear simultaneously on
  {H}exagon}\BibitemShut {NoStop}%
\bibitem [{\citenamefont {Yang}()}]{THYang2026}%
  \BibitemOpen
  \bibfield  {author} {\bibinfo {author} {\bibfnamefont {T.~H.}\ \bibnamefont
  {Yang}},\ }\href@noop {} {}\bibinfo {note} {{t}o appear simultaneously on
  {H}exagon}\BibitemShut {NoStop}%
\end{thebibliography}

\begin{thebibliography}{21}%
\makeatletter
\providecommand \@ifxundefined [1]{%
 \@ifx{#1\undefined}
}%
\providecommand \@ifnum [1]{%
 \ifnum #1\expandafter \@firstoftwo
 \else \expandafter \@secondoftwo
 \fi
}%
\providecommand \@ifx [1]{%
 \ifx #1\expandafter \@firstoftwo
 \else \expandafter \@secondoftwo
 \fi
}%
\providecommand \natexlab [1]{#1}%
\providecommand \enquote  [1]{``#1''}%
\providecommand \bibnamefont  [1]{#1}%
\providecommand \bibfnamefont [1]{#1}%
\providecommand \citenamefont [1]{#1}%
\providecommand \href@noop [0]{\@secondoftwo}%
\providecommand \href [0]{\begingroup \@sanitize@url \@href}%
\providecommand \@href[1]{\@@startlink{#1}\@@href}%
\providecommand \@@href[1]{\endgroup#1\@@endlink}%
\providecommand \@sanitize@url [0]{\catcode `\\12\catcode `\$12\catcode
  `\&12\catcode `\#12\catcode `\^12\catcode `\_12\catcode `\%12\relax}%
\providecommand \@@startlink[1]{}%
\providecommand \@@endlink[0]{}%
\providecommand \url  [0]{\begingroup\@sanitize@url \@url }%
\providecommand \@url [1]{\endgroup\@href {#1}{\urlprefix }}%
\providecommand \urlprefix  [0]{URL }%
\providecommand \Eprint [0]{\href }%
\providecommand \doibase [0]{https://doi.org/}%
\providecommand \selectlanguage [0]{\@gobble}%
\providecommand \bibinfo  [0]{\@secondoftwo}%
\providecommand \bibfield  [0]{\@secondoftwo}%
\providecommand \translation [1]{[#1]}%
\providecommand \BibitemOpen [0]{}%
\providecommand \bibitemStop [0]{}%
\providecommand \bibitemNoStop [0]{.\EOS\space}%
\providecommand \EOS [0]{\spacefactor3000\relax}%
\providecommand \BibitemShut  [1]{\csname bibitem#1\endcsname}%
\let\auto@bib@innerbib\@empty
\bibitem [{\citenamefont {Bakshi}\ \emph {et~al.}(2025)\citenamefont {Bakshi},
  \citenamefont {Liu}, \citenamefont {Moitra},\ and\ \citenamefont
  {Tang}}]{Sref:BLMT2025dobrushin}%
  \BibitemOpen
  \bibfield  {author} {\bibinfo {author} {\bibfnamefont {A.}~\bibnamefont
  {Bakshi}}, \bibinfo {author} {\bibfnamefont {A.}~\bibnamefont {Liu}},
  \bibinfo {author} {\bibfnamefont {A.}~\bibnamefont {Moitra}},\ and\ \bibinfo
  {author} {\bibfnamefont {E.}~\bibnamefont {Tang}},\ }\href@noop {} {\bibinfo
  {title} {A {D}obrushin condition for quantum {M}arkov chains: Rapid mixing
  and conditional mutual information at high temperature}} (\bibinfo {year}
  {2025}),\ \Eprint {https://arxiv.org/abs/2510.08542} {arXiv:2510.08542}
  \BibitemShut {NoStop}%
\bibitem [{\citenamefont {Kim}\ \emph {et~al.}(2026)\citenamefont {Kim},
  \citenamefont {Yang},\ and\ \citenamefont {Lee}}]{Sref:KimYangLee2026}%
  \BibitemOpen
  \bibfield  {author} {\bibinfo {author} {\bibfnamefont {A.~D.}\ \bibnamefont
  {Kim}}, \bibinfo {author} {\bibfnamefont {T.~H.}\ \bibnamefont {Yang}},\ and\
  \bibinfo {author} {\bibfnamefont {J.~Y.}\ \bibnamefont {Lee}},\ }\href@noop
  {} {\bibinfo {title} {High-temperature {G}ibbs states are uniformly
  {M}arkovian and trivial}} (\bibinfo {year} {2026}),\ \Eprint
  {https://arxiv.org/abs/2611.26626} {arXiv:2611.26626} \BibitemShut {NoStop}%
\bibitem [{\citenamefont {Kuwahara}\ \emph {et~al.}(2020)\citenamefont
  {Kuwahara}, \citenamefont {Kato},\ and\ \citenamefont
  {Brand{\~a}o}}]{Sref:KKB2020}%
  \BibitemOpen
  \bibfield  {author} {\bibinfo {author} {\bibfnamefont {T.}~\bibnamefont
  {Kuwahara}}, \bibinfo {author} {\bibfnamefont {K.}~\bibnamefont {Kato}},\
  and\ \bibinfo {author} {\bibfnamefont {F.~G. S.~L.}\ \bibnamefont
  {Brand{\~a}o}},\ }\bibfield  {title} {\bibinfo {title} {Clustering of
  conditional mutual information for quantum {G}ibbs states above a threshold
  temperature},\ }\href {https://doi.org/10.1103/PhysRevLett.124.220601}
  {\bibfield  {journal} {\bibinfo  {journal} {Phys. Rev. Lett.}\ }\textbf
  {\bibinfo {volume} {124}},\ \bibinfo {pages} {220601} (\bibinfo {year}
  {2020})},\ \bibinfo {note}
  {\href{https://doi.org/10.1103/PhysRevLett.134.199901}{\textbf{134},
  199901(E) (2025)}}\BibitemShut {NoStop}%
\bibitem [{\citenamefont {Kuwahara}(2025)}]{Sref:Kuwahara2025}%
  \BibitemOpen
  \bibfield  {author} {\bibinfo {author} {\bibfnamefont {T.}~\bibnamefont
  {Kuwahara}},\ }\bibfield  {title} {\bibinfo {title} {Clustering of
  conditional mutual information and quantum {M}arkov structure at arbitrary
  temperatures},\ }\href {https://doi.org/10.1103/9hx7-pzxw} {\bibfield
  {journal} {\bibinfo  {journal} {Phys. Rev. X}\ }\textbf {\bibinfo {volume}
  {15}},\ \bibinfo {pages} {041010} (\bibinfo {year} {2025})}\BibitemShut
  {NoStop}%
\bibitem [{\citenamefont {Chen}\ and\ \citenamefont
  {Rouz{\'e}}(2025)}]{Sref:ChenRouze2025}%
  \BibitemOpen
  \bibfield  {author} {\bibinfo {author} {\bibfnamefont {C.-F.}\ \bibnamefont
  {Chen}}\ and\ \bibinfo {author} {\bibfnamefont {C.}~\bibnamefont
  {Rouz{\'e}}},\ }\href@noop {} {\bibinfo {title} {Quantum {G}ibbs states are
  locally {M}arkovian}} (\bibinfo {year} {2025}),\ \Eprint
  {https://arxiv.org/abs/2504.02208} {arXiv:2504.02208} \BibitemShut {NoStop}%
\bibitem [{\citenamefont {Yang}(2026)}]{Sref:Yang2026}%
  \BibitemOpen
  \bibfield  {author} {\bibinfo {author} {\bibfnamefont {T.~H.}\ \bibnamefont
  {Yang}},\ }\href@noop {} {\bibinfo {title} {Improved estimate of local
  {M}arkovianity for quantum {G}ibbs states}} (\bibinfo {year} {2026}),\
  \Eprint {https://arxiv.org/abs/2609.38007} {arXiv:2609.38007} \BibitemShut
  {NoStop}%
\bibitem [{\citenamefont {Wolf}\ \emph {et~al.}(2008)\citenamefont {Wolf},
  \citenamefont {Verstraete}, \citenamefont {Hastings},\ and\ \citenamefont
  {Cirac}}]{Sref:Wolf2008}%
  \BibitemOpen
  \bibfield  {author} {\bibinfo {author} {\bibfnamefont {M.~M.}\ \bibnamefont
  {Wolf}}, \bibinfo {author} {\bibfnamefont {F.}~\bibnamefont {Verstraete}},
  \bibinfo {author} {\bibfnamefont {M.~B.}\ \bibnamefont {Hastings}},\ and\
  \bibinfo {author} {\bibfnamefont {J.~I.}\ \bibnamefont {Cirac}},\ }\bibfield
  {title} {\bibinfo {title} {Area laws in quantum systems: Mutual information
  and correlations},\ }\href {https://doi.org/10.1103/PhysRevLett.100.070502}
  {\bibfield  {journal} {\bibinfo  {journal} {Phys. Rev. Lett.}\ }\textbf
  {\bibinfo {volume} {100}},\ \bibinfo {pages} {070502} (\bibinfo {year}
  {2008})}\BibitemShut {NoStop}%
\bibitem [{\citenamefont {Leifer}\ and\ \citenamefont
  {Poulin}(2008)}]{Sref:LeiferPoulin2008}%
  \BibitemOpen
  \bibfield  {author} {\bibinfo {author} {\bibfnamefont {M.~S.}\ \bibnamefont
  {Leifer}}\ and\ \bibinfo {author} {\bibfnamefont {D.}~\bibnamefont
  {Poulin}},\ }\bibfield  {title} {\bibinfo {title} {Quantum graphical models
  and belief propagation},\ }\href {https://doi.org/10.1016/j.aop.2007.10.001}
  {\bibfield  {journal} {\bibinfo  {journal} {Ann. Phys. (Amsterdam)}\ }\textbf
  {\bibinfo {volume} {323}},\ \bibinfo {pages} {1899} (\bibinfo {year}
  {2008})}\BibitemShut {NoStop}%
\bibitem [{\citenamefont {Brown}\ and\ \citenamefont
  {Poulin}(2012)}]{Sref:BrownPoulin2012}%
  \BibitemOpen
  \bibfield  {author} {\bibinfo {author} {\bibfnamefont {W.}~\bibnamefont
  {Brown}}\ and\ \bibinfo {author} {\bibfnamefont {D.}~\bibnamefont {Poulin}},\
  }\href@noop {} {\bibinfo {title} {Quantum {M}arkov networks and commuting
  {H}amiltonians}} (\bibinfo {year} {2012}),\ \Eprint
  {https://arxiv.org/abs/1206.0755} {arXiv:1206.0755} \BibitemShut {NoStop}%
\bibitem [{\citenamefont {Haah}\ \emph {et~al.}(2023)\citenamefont {Haah},
  \citenamefont {Hastings}, \citenamefont {Kothari},\ and\ \citenamefont
  {Low}}]{Sref:HHKL2021}%
  \BibitemOpen
  \bibfield  {author} {\bibinfo {author} {\bibfnamefont {J.}~\bibnamefont
  {Haah}}, \bibinfo {author} {\bibfnamefont {M.~B.}\ \bibnamefont {Hastings}},
  \bibinfo {author} {\bibfnamefont {R.}~\bibnamefont {Kothari}},\ and\ \bibinfo
  {author} {\bibfnamefont {G.~H.}\ \bibnamefont {Low}},\ }\bibfield  {title}
  {\bibinfo {title} {Quantum algorithm for simulating real time evolution of
  lattice {H}amiltonians},\ }\href {https://doi.org/10.1137/18M1231511}
  {\bibfield  {journal} {\bibinfo  {journal} {SIAM J. Comput.}\ }\textbf
  {\bibinfo {volume} {52}},\ \bibinfo {eid} {FOCS18-250} (\bibinfo {year}
  {2023})}\BibitemShut {NoStop}%
\bibitem [{\citenamefont {Schuch}\ \emph {et~al.}(2011)\citenamefont {Schuch},
  \citenamefont {Harrison}, \citenamefont {Osborne},\ and\ \citenamefont
  {Eisert}}]{Sref:SHOE2011}%
  \BibitemOpen
  \bibfield  {author} {\bibinfo {author} {\bibfnamefont {N.}~\bibnamefont
  {Schuch}}, \bibinfo {author} {\bibfnamefont {S.~K.}\ \bibnamefont
  {Harrison}}, \bibinfo {author} {\bibfnamefont {T.~J.}\ \bibnamefont
  {Osborne}},\ and\ \bibinfo {author} {\bibfnamefont {J.}~\bibnamefont
  {Eisert}},\ }\bibfield  {title} {\bibinfo {title} {Information propagation
  for interacting-particle systems},\ }\href
  {https://doi.org/10.1103/PhysRevA.84.032309} {\bibfield  {journal} {\bibinfo
  {journal} {Phys. Rev. A}\ }\textbf {\bibinfo {volume} {84}},\ \bibinfo
  {pages} {032309} (\bibinfo {year} {2011})}\BibitemShut {NoStop}%
\bibitem [{\citenamefont {Lieb}\ and\ \citenamefont
  {Ruskai}(1973)}]{Sref:LiebRuskai1973}%
  \BibitemOpen
  \bibfield  {author} {\bibinfo {author} {\bibfnamefont {E.~H.}\ \bibnamefont
  {Lieb}}\ and\ \bibinfo {author} {\bibfnamefont {M.~B.}\ \bibnamefont
  {Ruskai}},\ }\bibfield  {title} {\bibinfo {title} {Proof of the strong
  subadditivity of quantum-mechanical entropy},\ }\href
  {https://doi.org/10.1063/1.1666274} {\bibfield  {journal} {\bibinfo
  {journal} {J. Math. Phys.}\ }\textbf {\bibinfo {volume} {14}},\ \bibinfo
  {pages} {1938} (\bibinfo {year} {1973})}\BibitemShut {NoStop}%
\bibitem [{\citenamefont {Poulin}\ and\ \citenamefont
  {Hastings}(2011)}]{Sref:PoulinHastings2011}%
  \BibitemOpen
  \bibfield  {author} {\bibinfo {author} {\bibfnamefont {D.}~\bibnamefont
  {Poulin}}\ and\ \bibinfo {author} {\bibfnamefont {M.~B.}\ \bibnamefont
  {Hastings}},\ }\bibfield  {title} {\bibinfo {title} {Markov entropy
  decomposition: A variational dual for quantum belief propagation},\ }\href
  {https://doi.org/10.1103/PhysRevLett.106.080403} {\bibfield  {journal}
  {\bibinfo  {journal} {Phys. Rev. Lett.}\ }\textbf {\bibinfo {volume} {106}},\
  \bibinfo {pages} {080403} (\bibinfo {year} {2011})}\BibitemShut {NoStop}%
\bibitem [{\citenamefont {Hirschman}(1952)}]{Sref:Hirschman1952}%
  \BibitemOpen
  \bibfield  {author} {\bibinfo {author} {\bibfnamefont {I.~I.}\ \bibnamefont
  {Hirschman}},\ }\bibfield  {title} {\bibinfo {title} {A convexity theorem for
  certain groups of transformations},\ }\href@noop {} {\bibfield  {journal}
  {\bibinfo  {journal} {J. Anal. Math.}\ }\textbf {\bibinfo {volume} {2}},\
  \bibinfo {pages} {209} (\bibinfo {year} {1952})}\BibitemShut {NoStop}%
\bibitem [{\citenamefont {Sutter}\ \emph {et~al.}(2017)\citenamefont {Sutter},
  \citenamefont {Berta},\ and\ \citenamefont {Tomamichel}}]{Sref:SBT2017}%
  \BibitemOpen
  \bibfield  {author} {\bibinfo {author} {\bibfnamefont {D.}~\bibnamefont
  {Sutter}}, \bibinfo {author} {\bibfnamefont {M.}~\bibnamefont {Berta}},\ and\
  \bibinfo {author} {\bibfnamefont {M.}~\bibnamefont {Tomamichel}},\ }\bibfield
   {title} {\bibinfo {title} {Multivariate trace inequalities},\ }\href
  {https://doi.org/10.1007/s00220-016-2778-5} {\bibfield  {journal} {\bibinfo
  {journal} {Commun. Math. Phys.}\ }\textbf {\bibinfo {volume} {352}},\
  \bibinfo {pages} {37} (\bibinfo {year} {2017})}\BibitemShut {NoStop}%
\bibitem [{\citenamefont {Junge}\ \emph {et~al.}(2018)\citenamefont {Junge},
  \citenamefont {Renner}, \citenamefont {Sutter}, \citenamefont {Wilde},\ and\
  \citenamefont {Winter}}]{Sref:Junge2018}%
  \BibitemOpen
  \bibfield  {author} {\bibinfo {author} {\bibfnamefont {M.}~\bibnamefont
  {Junge}}, \bibinfo {author} {\bibfnamefont {R.}~\bibnamefont {Renner}},
  \bibinfo {author} {\bibfnamefont {D.}~\bibnamefont {Sutter}}, \bibinfo
  {author} {\bibfnamefont {M.~M.}\ \bibnamefont {Wilde}},\ and\ \bibinfo
  {author} {\bibfnamefont {A.}~\bibnamefont {Winter}},\ }\bibfield  {title}
  {\bibinfo {title} {Universal recovery maps and approximate sufficiency of
  quantum relative entropy},\ }\href
  {https://doi.org/10.1007/s00023-018-0716-0} {\bibfield  {journal} {\bibinfo
  {journal} {Ann. Henri Poincar{\'e}}\ }\textbf {\bibinfo {volume} {19}},\
  \bibinfo {pages} {2955} (\bibinfo {year} {2018})}\BibitemShut {NoStop}%
\bibitem [{\citenamefont {Lieb}\ and\ \citenamefont
  {Robinson}(1972)}]{Sref:LiebRobinson1972}%
  \BibitemOpen
  \bibfield  {author} {\bibinfo {author} {\bibfnamefont {E.~H.}\ \bibnamefont
  {Lieb}}\ and\ \bibinfo {author} {\bibfnamefont {D.~W.}\ \bibnamefont
  {Robinson}},\ }\bibfield  {title} {\bibinfo {title} {The finite group
  velocity of quantum spin systems},\ }\href
  {https://doi.org/10.1007/BF01645779} {\bibfield  {journal} {\bibinfo
  {journal} {Commun. Math. Phys.}\ }\textbf {\bibinfo {volume} {28}},\ \bibinfo
  {pages} {251} (\bibinfo {year} {1972})}\BibitemShut {NoStop}%
\bibitem [{\citenamefont {Nachtergaele}\ and\ \citenamefont
  {Sims}(2006)}]{Sref:NachtergaeleSims2006}%
  \BibitemOpen
  \bibfield  {author} {\bibinfo {author} {\bibfnamefont {B.}~\bibnamefont
  {Nachtergaele}}\ and\ \bibinfo {author} {\bibfnamefont {R.}~\bibnamefont
  {Sims}},\ }\bibfield  {title} {\bibinfo {title} {Lieb-{R}obinson bounds and
  the exponential clustering theorem},\ }\href
  {https://doi.org/10.1007/s00220-006-1556-1} {\bibfield  {journal} {\bibinfo
  {journal} {Commun. Math. Phys.}\ }\textbf {\bibinfo {volume} {265}},\
  \bibinfo {pages} {119} (\bibinfo {year} {2006})}\BibitemShut {NoStop}%
\bibitem [{\citenamefont {Hastings}\ and\ \citenamefont
  {Koma}(2006)}]{Sref:HastingsKoma2006}%
  \BibitemOpen
  \bibfield  {author} {\bibinfo {author} {\bibfnamefont {M.~B.}\ \bibnamefont
  {Hastings}}\ and\ \bibinfo {author} {\bibfnamefont {T.}~\bibnamefont
  {Koma}},\ }\bibfield  {title} {\bibinfo {title} {Spectral gap and exponential
  decay of correlations},\ }\href {https://doi.org/10.1007/s00220-006-0030-4}
  {\bibfield  {journal} {\bibinfo  {journal} {Commun. Math. Phys.}\ }\textbf
  {\bibinfo {volume} {265}},\ \bibinfo {pages} {781} (\bibinfo {year}
  {2006})}\BibitemShut {NoStop}%
\bibitem [{\citenamefont {Kuwahara}\ and\ \citenamefont
  {Saito}(2020)}]{Sref:KuwaharaSaito2020}%
  \BibitemOpen
  \bibfield  {author} {\bibinfo {author} {\bibfnamefont {T.}~\bibnamefont
  {Kuwahara}}\ and\ \bibinfo {author} {\bibfnamefont {K.}~\bibnamefont
  {Saito}},\ }\bibfield  {title} {\bibinfo {title} {Strictly linear light cones
  in long-range interacting systems of arbitrary dimensions},\ }\href
  {https://doi.org/10.1103/PhysRevX.10.031010} {\bibfield  {journal} {\bibinfo
  {journal} {Phys. Rev. X}\ }\textbf {\bibinfo {volume} {10}},\ \bibinfo
  {pages} {031010} (\bibinfo {year} {2020})}\BibitemShut {NoStop}%
\bibitem [{\citenamefont {Tran}\ \emph {et~al.}(2021)\citenamefont {Tran},
  \citenamefont {Guo}, \citenamefont {Baldwin}, \citenamefont {Ehrenberg},
  \citenamefont {Gorshkov},\ and\ \citenamefont {Lucas}}]{Sref:Tran2021}%
  \BibitemOpen
  \bibfield  {author} {\bibinfo {author} {\bibfnamefont {M.~C.}\ \bibnamefont
  {Tran}}, \bibinfo {author} {\bibfnamefont {A.~Y.}\ \bibnamefont {Guo}},
  \bibinfo {author} {\bibfnamefont {C.~L.}\ \bibnamefont {Baldwin}}, \bibinfo
  {author} {\bibfnamefont {A.}~\bibnamefont {Ehrenberg}}, \bibinfo {author}
  {\bibfnamefont {A.~V.}\ \bibnamefont {Gorshkov}},\ and\ \bibinfo {author}
  {\bibfnamefont {A.}~\bibnamefont {Lucas}},\ }\bibfield  {title} {\bibinfo
  {title} {Lieb-{R}obinson light cone for power-law interactions},\ }\href
  {https://doi.org/10.1103/PhysRevLett.127.160401} {\bibfield  {journal}
  {\bibinfo  {journal} {Phys. Rev. Lett.}\ }\textbf {\bibinfo {volume} {127}},\
  \bibinfo {pages} {160401} (\bibinfo {year} {2021})}\BibitemShut {NoStop}%
\end{thebibliography}
\end{document}